\documentclass[aps,pre,twocolumn,amsmath,amssymb,nofootinbib,floatfix,superscriptaddress]{revtex4-2}

\usepackage{amsmath,braket}
\usepackage{amssymb}
\usepackage{amsthm}
\usepackage[dvipdf]{color}
\usepackage{graphicx}
\usepackage{dcolumn}
\usepackage{bm,subfigure} 
\usepackage{xcolor,colortbl}
\usepackage[normalem]{ulem}
\usepackage{circuitikz}
\usepackage[T1]{fontenc}

\usepackage{enumerate}
\usepackage{enumitem}
\usepackage{xr}

\begin{document}

\title{Entropy-enabled topological boundary states in mechanical lattices}

  \author{Jiadong Liu}
   \affiliation{
 Department of Physics,
  University of Michigan, Ann Arbor, 
 MI 48109-1040, USA
 }

\author{Kai Sun}
 \affiliation{
 Department of Physics,
  University of Michigan, Ann Arbor, 
 MI 48109-1040, USA
 }

 \author{Xiaoming Mao}
 \affiliation{
 Department of Physics,
  University of Michigan, Ann Arbor, 
 MI 48109-1040, USA
 }

\begin{abstract} 
Thermal fluctuations can destroy or stabilize ordered phases, but it remains elusive whether they can generate topological bands and boundary modes. 
A central obstacle is that the same anharmonic fluctuations that renormalize excitation spectra also broaden them, obscuring topological gaps and boundary modes. 
Here we demonstrate an entropic mechanism for band topology in anharmonic mechanical lattices, an unusually clean, programmable platform where the bare bandgaps can be tuned independently of anharmonicity. As temperature increases, thermal fluctuations renormalize lattice interactions via entropic rigidity, closing and reopening the bandgap with switched topological winding numbers while outpacing thermal broadening. Through agreement between analytic theory and molecular dynamics simulations, we demonstrate unambiguous equilibrium and driven dynamical signatures of emergent topological boundary states. These results connect entropic rigidity with topological band theory and establish a controllable route to topological excitations that emerge upon heating.
\end{abstract}
\maketitle

\noindent{\it Introduction.}---
Mechanical lattices have become remarkably clean, tunable realizations of topological states, offering precise control over geometry, couplings, and boundary modes~\cite{Prodan2009,KaneLubensky2014,Chen2014,SusstrunkHuber2015,Nash2015,Rocklin2017,MaoLubensky2018}. Miniaturizing these lattices to the micro- and nanoscale---through self assembly or fabrication~\cite{mao2013entropy,Qian2025,Stassi2021,chen2025observation}---not only provides an exciting platform for compact topological devices, but also creates a unique opportunity to investigate a fundamental question: \emph{can thermal fluctuations generate topological bands and boundary states}? While thermal fluctuations play a foundational role in condensed matter~\cite{Mermin1966,Wilson1972,Villain1980,cowley1963lattice,allen1976theory,Balkanski1983}, cleanly isolating fluctuation-induced band topology has remained  difficult in atomic solids. There, thermal band shifts are routinely entangled with lattice expansion or structural phase transitions, while competing thermal broadening threatens to wash out narrow topological gaps~\cite{Garate2013,viyuela2014uhlmann,budich2015topology,AntoniusLouie2016,MonserratVanderbilt2016,Bardyn2018,Nagai2020,querales2020towards,KoziiFu2024,huang2025interaction}. Tailorable geometries and interactions make micro- and nanoscale mechanical lattices an ideal arena to test whether thermal fluctuations alone can enable topological band structures and boundary modes.

Here we report a series of mechanical lattice models---two one-dimensional (1D) chains and a honeycomb lattice---where topological phases are enabled by thermal fluctuations. Here, as $T$ increases, gaps first close and then reopen with a different topological index, and \emph{topological boundary modes emerge in the high-$T$ phase}.  
The phenomena we report have roots in entropic rigidity~\cite{treloar1975physics,de1979scaling}, where thermal fluctuations can stiffen or soften vibrational modes via anharmonicity, which strongly tunes phonon bands~\cite{Maradudin1962,plischke1998entropic,mao2013entropy,dennison2013fluctuation,mao2015mechanical,zhang2016finite,rocklin2018folding,lanigan2020extended,lee2024generic,pedro2019topological}.  
We demonstrate the topological bandgap and emergent boundary modes by measuring correlations and response in molecular dynamics (MD) simulations. We also show that two of our lattice models, one 1D chain and the honeycomb lattice, 
can be well approximated using analytic solutions of single-particle fluctuation corrections near the Dirac cone. 
The third model, a zigzag 1D chain, demonstrates that this phenomenon can generally arise in mechanical lattices, and a full diagrammatic expansion of fluctuation corrections correctly predicts the topological transition and resulting boundary modes.
These results open a fundamentally new class of phenomena where band topological states can emerge from entropic instead of energetic effects. 

\begin{figure*}[t]
    \centering
    \includegraphics[width=1.0\linewidth]{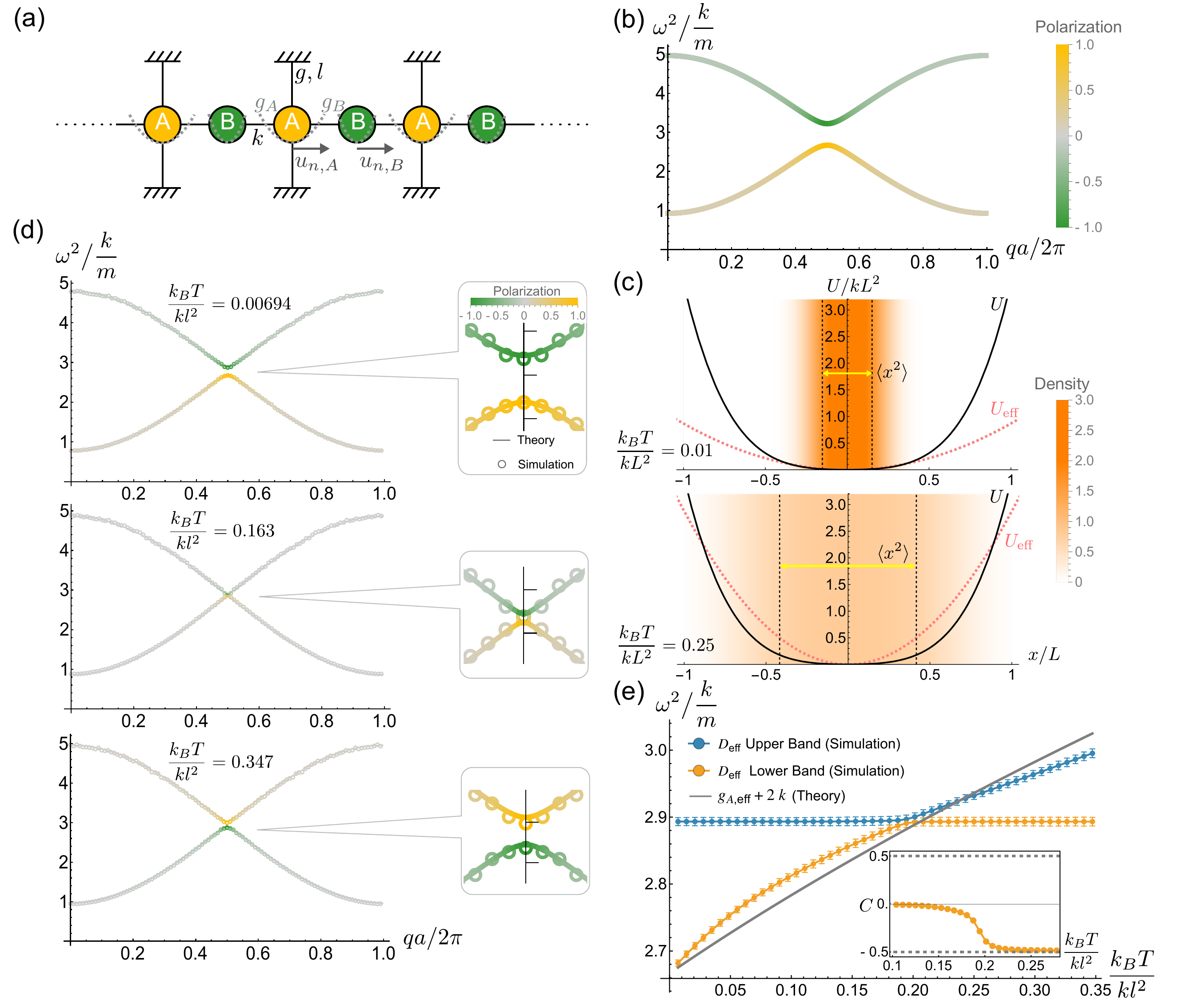}
    \caption{Entropy-driven topological transition in mechanical 1D chain with staggered pinning potentials. 
    (a) System illustration. (b) Theoretical band structure at $k_BT=0$, with mode polarization $\langle \nu(q)|\sigma_z|\nu(q) \rangle$ shown as color. 
    (c) Single particle Brownian motion simulation in anharmonic potential $U=\frac{1}{2}kx^2+\frac{1}{4}gx^4$. Color shows the probability density of the particle location. Under the same potential $U$, the particle is excited to explore a wider region at higher $T$ where $U$ sharply rising due to the quartic term. The effective harmonic potential $U_\textrm{eff}=\frac{1}{2} k_{\textrm{eff}}(T)x^2$ that produces the same $\langle x^2\rangle$  (determined by $\frac{1}{2}k_{\textrm{eff}}(T)\langle x^2\rangle=\frac{1}{2}k_B T$, pink dashed line) is therefore stiffened by entropy. 
    (d) Finite-$T$ band structure and polarization obtained from MD simulations via Eq.~\eqref{EQ:uuDeff}. (e) Band gap closing and reopening as $T$ increases. Inset shows the change of the Zak phase (simulation).}
    \label{fig:fig1}
\end{figure*}

\noindent{\it 1D chain with staggered pinning.}---We start from a simple 1D chain where each unit cell consists of two sites, A and B, with different pinning potentials $g_A, g_B$,  neighboring sites are connected by springs $k$, and all motions are confined to $x$, the direction along the chain  (Fig.~\ref{fig:fig1}a). To introduce anharmonicity which is necessary for fluctuation corrections, we put vertical pinning springs of spring constant $g$ on all the A sites. 
These vertical springs contribute to the potential energy from the \emph{quartic order}, as they are perpendicular to the direction of motion. (See Supplemental Material Sec. IA \cite{si} for the derivation.)

At $T=0$, 
we have the bare dynamical matrix at momentum $q$,
\begin{equation}
    D_0(q)  = 
    \begin{pmatrix}
    2k+g_A & -k(1+e^{-iqa})\\
    -k(1+e^{iqa}) & 2k+g_B
\end{pmatrix}\label{EQ:DSSH}
\end{equation}
where $a$ is the lattice constant. 
This model displays opposite topological phases at $g_A > g_B$ and $g_A < g_B$~\cite{Zak1989}. 

Importantly,  at $q=\pi/a$, the gap $|g_A-g_B|$ is controlled only by the pinning potentials. 
The two eigenvectors,
\(\bigl(\begin{smallmatrix}1\\0\end{smallmatrix}\bigr)\)
and
\(\bigl(\begin{smallmatrix}0\\1\end{smallmatrix}\bigr)\),
separately probe only site A potential, corresponding to eigenvalue $2k+g_A$, and only site B potential, corresponding to eigenvalue $2k+g_B$ (Fig.~\ref{fig:fig1}b). This separation of degrees of freedom permits convenient control of the gap via controlling pinning potentials.

At $T>0$, the vertical springs \emph{stiffen} the pinning of the A sites, as the quartic potential is explored by thermal motion (Fig.~\ref{fig:fig1}c).  For an isolated A site, this gives an effective stiffness~\cite{zhang2016finite},
\begin{equation}
        g_{A,\text{eff}}(T) 
        = \frac{2g \cdot k_BT }{(2k+g_A)l^2}\left\lbrack\frac{K_{3/4}(s/k_BT)}{K_{1/4}(s/k_BT)}-1\right\rbrack^{-1}-2k
    \label{eq:ssh gA}
\end{equation}
with $s =(2k+g_A)^2l^2/(8g)$, and $K$ is the modified Bessel function of the second kind. $g_{A,\text{eff}}(T)$ monotonically increases from $g_{A,\text{eff}}(0)=g_A$ as a function of $T$, and the increase is linear in $T$ at small $T$. 
Assuming $g_A<g_B$ at $T=0$, this thermal stiffening  
can raise $g_A$ above $g_B$. 
Using this single-site approximation for thermal fluctuations and Eq.~\eqref{EQ:DSSH}, we obtain an effective dynamical matrix $D_{\textrm{eff}}(T,q)$ by replacing $g_A$ with $g_{A,\text{eff}}(T) $ in $D_0(q)$. This predicts that the gap will close and reopen as   $g_{A,\text{eff}}(T) $ crosses $g_B$ (Fig.~\ref{fig:fig1}e). 

To verify this analytic result, we run MD simulations using Langevin dynamics (Supplemental Material Sec. IV \cite{si}) and the full vertical pinning spring potentials, and measure correlation functions of particles to probe the effective theory through the relation
\begin{equation}\label{EQ:uuDeff}
 \langle u(q)u(-q) \rangle = Nk_B T D_{\textrm{eff}}(T,q)^{-1}
\end{equation}
a method that has been utilized to find effective interactions and band structures experimentally in assembled  structures~\cite{keim2004harmonic,henkes2012extracting,mao2013entropy,Qian2025} ($N$ is the number of unit cells). In Fig.~1de we show that the phonon bands  measured from the simulation agrees well with the single-site approximation. Crucially,  the $q=\pi/a$ band gap closes and reopens at $T_c$, displaying an entropy driven topological transition, verified by the switch of the Zak phase.

\begin{figure*}[t]
    \centering
    \includegraphics[width=1.0\linewidth]{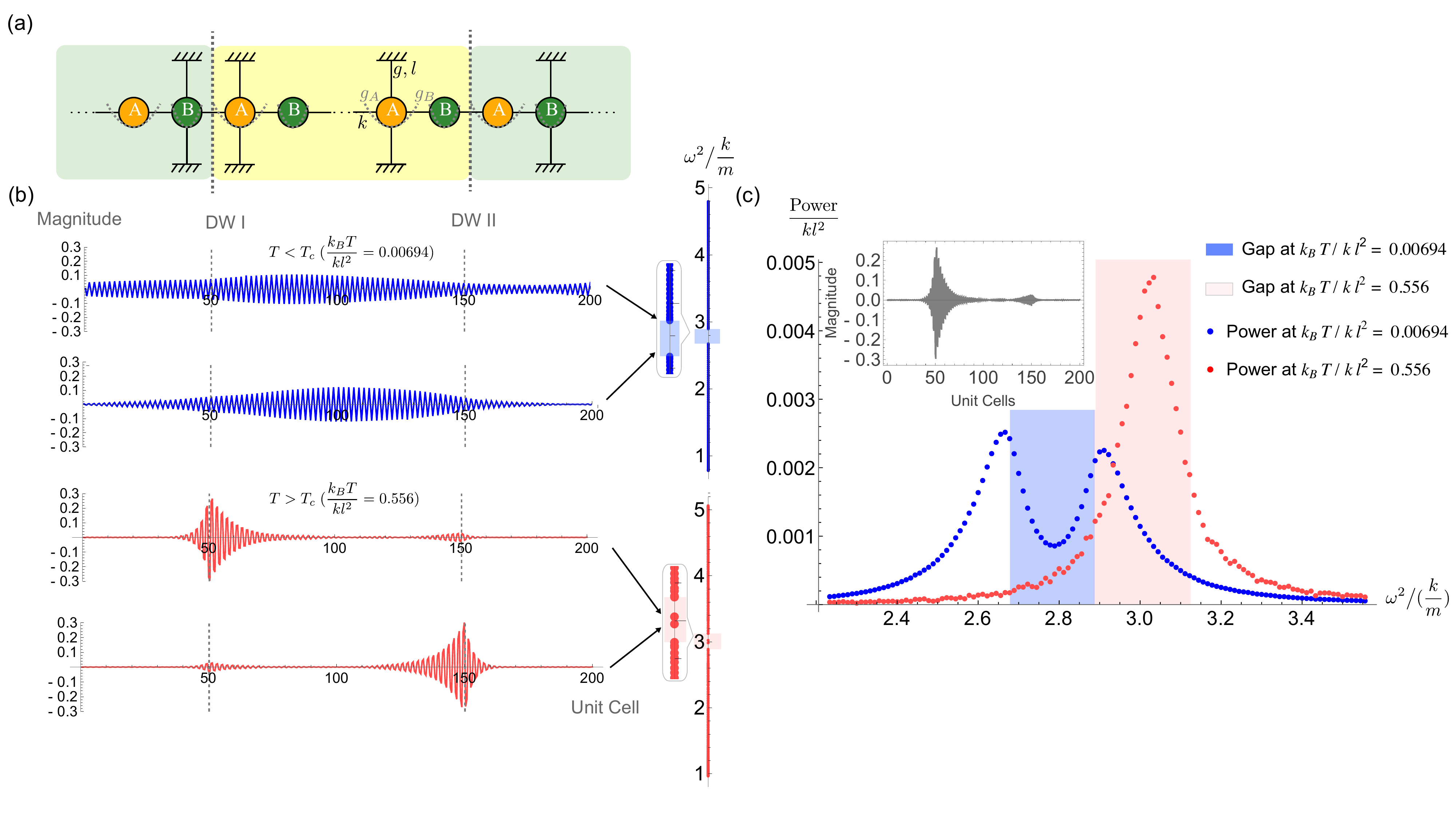}
    \caption{Two-domain 1D chain with entropy-enabled topological interface modes.  The system in the simulation has 200 unit cells.
    (a) Illustration of the two-domain structure with two DWs. (b) 
    Two in-gap interface modes at $T>T_c$ and two modes right next to the gap at $T<T_c$, with the mode eigenvalues shown on the right, obtained by analyzing $D_{\textrm{eff}}(T)$ measured through MD simulations using 
    Eq.~\eqref{EQ:uuDeff} on the real space domained lattice. 
    (c) Absorption power as a function of frequency measured in MD simulations using a driving force with the spatial profile of the simulation measurement of an in-gap boundary mode at $k_BT/(kl^2)=0.556$ (inset). }
    \label{fig:fig2}
\end{figure*}

We then design a 2-domain structure to demonstrate that topological interface modes can emerge at $T>T_c$ (Fig.~2). The two domains have vertical pinning springs on A or B sites respectively. 
The entire chain has homogeneous bare quadratic potential $g_A<g_B$, so at $T=0$ there are no domain walls.  As $T$ increases, the domain with vertical pinning springs on A sites goes through the topological transition as we discussed above,  
whereas the other domain remains in the same topological state with gap widening due to the increase of $g_{B,\text{eff}}(T)$. 

As a result, when $T>T_c$, we have two domain walls (DWs) with different topology. Two in-gap interface modes  can be observed at the two DWs from our simulation at $T>T_c$ with clear thermodynamic signatures including a sharp bandgap absorption peak near the DWs, suggesting a potential route for experimental verification. 
(Fig.~\ref{fig:fig2}). This shows that a low-$T$ homogeneous chain can develop topological domain walls due to fluctuation corrections.

\begin{figure*}
    \centering
    \includegraphics[width=1.0\linewidth]{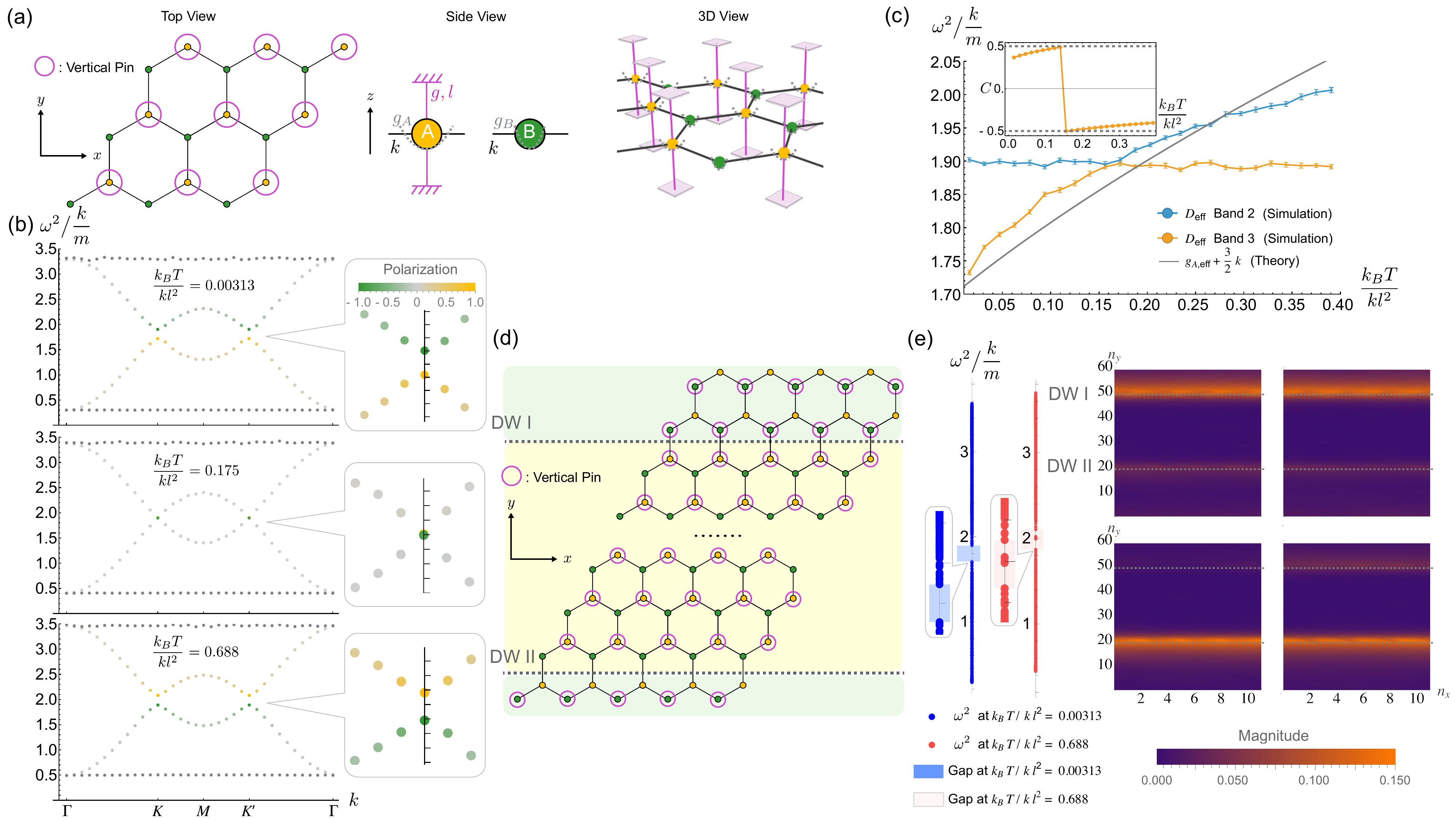}
    \caption{Entropy induced topological transition in a honeycomb lattice. 
    (a) System illustration. 
    (b) Band structure at $T<T_c$, $T\approx T_c$  and $T>T_c$ obtained through MD simulations (Eq.~\eqref{EQ:uuDeff}), with mode polarization $\langle \nu(q)|\sigma_z|\nu(q) \rangle$ shown as color. 
    (c) Bandgap closing and reopenning as $T$ increases, with the Chern number shown in the inset. 
    (d) Two domain wall illustration. (e) Left: MD simulation of the band structure in the two domain wall setup. Right: Four in-gap boundary modes measured in MD simulation at $T>T_c$. The magnitude is calculated by $\sqrt{u_{A,x}^2+u_{A,y}^2+u_{B,x}^2+u_{B,y}^2}$ in each unit cell. The system has 12 unit cells in $x$ direction and 60 unit cells in $y$ direction. }
    \label{fig:fig3}
\end{figure*}

\noindent{\it Topological 2D honeycomb lattice model.}---We next demonstrate that the same principle can also be used to create entropy-enabled topological valley Hall states in 2D honeycomb lattices.  To do this we first consider a homogeneous honeycomb lattice, where sites are confined to move in the 2D plane (Fig.~3a).  We set $g_A<g_B$ and place vertical pinning springs on A sites, similar to the 1D chain model.  

At $T=0$ the phonon bands are determined by the $4\times 4$ dynamical matrix, with Dirac cones at $K,K'$ points. Again, the gap at these points, $|g_A-g_B|$, is controlled only by the pinning potentials, where the modes right next to the gap only move either A or B sites.

This separation allows us to effectively drive the topological transition by thermal fluctuations through quartic potentials from vertical springs. A similar derivation of the effective stiffness of an isolated $A$ site gives
\begin{equation}
        g_{A,\text{eff}}(T) 
         =\frac{2g\cdot k_BT}{(\frac{3}{2}k+g_A)l^2}\left(\frac{\sqrt{\frac{k_BT}{s}}e^{-\frac{s}{k_BT}}}{\sqrt{\pi}\operatorname{erfc}(\sqrt{\frac{s}{k_BT}})}-1\right)^{-1}-\frac{3}{2}k
    \label{eq:honeycomb gA}
\end{equation}
with $s=(\frac{3}{2}k+g_A)^2l^2/(4g)$.

This induces gap closing and reopening at $T=T_c$, changing the topological state (Fig.~3c).  We verify these results via  $D_{\textrm{eff}}$ measured in the MD simulations (Eq.~\eqref{EQ:uuDeff}) and demonstrate the Chern number switch. 

We then observe entropy-enabled topological boundary modes using a 2-domained structure, with A (B) sites having vertical springs in two domains (Fig. 3d). As shown in Fig.~3e, the measured eigenmodes clearly show the emergence of topological boundary modes at $T>T_c$.

\noindent{\it General anharmonicity.}---The phenomena we describe here---the entropy-enabled topological gap and boundary modes---are not limited to vertical pinning springs or single-site approximations.  Here we introduce a general perturbation theory  to compute topological transitions in phonon bands due to thermal fluctuations. We also introduce a 1D chain model with more general  anharmonicity from geometric nonlinearity, and demonstrate entropy-enabled topological states
using this perturbation theory, with MD simulations supporting the results.

\begin{figure*}
    \centering
    \includegraphics[width=1.0\linewidth]{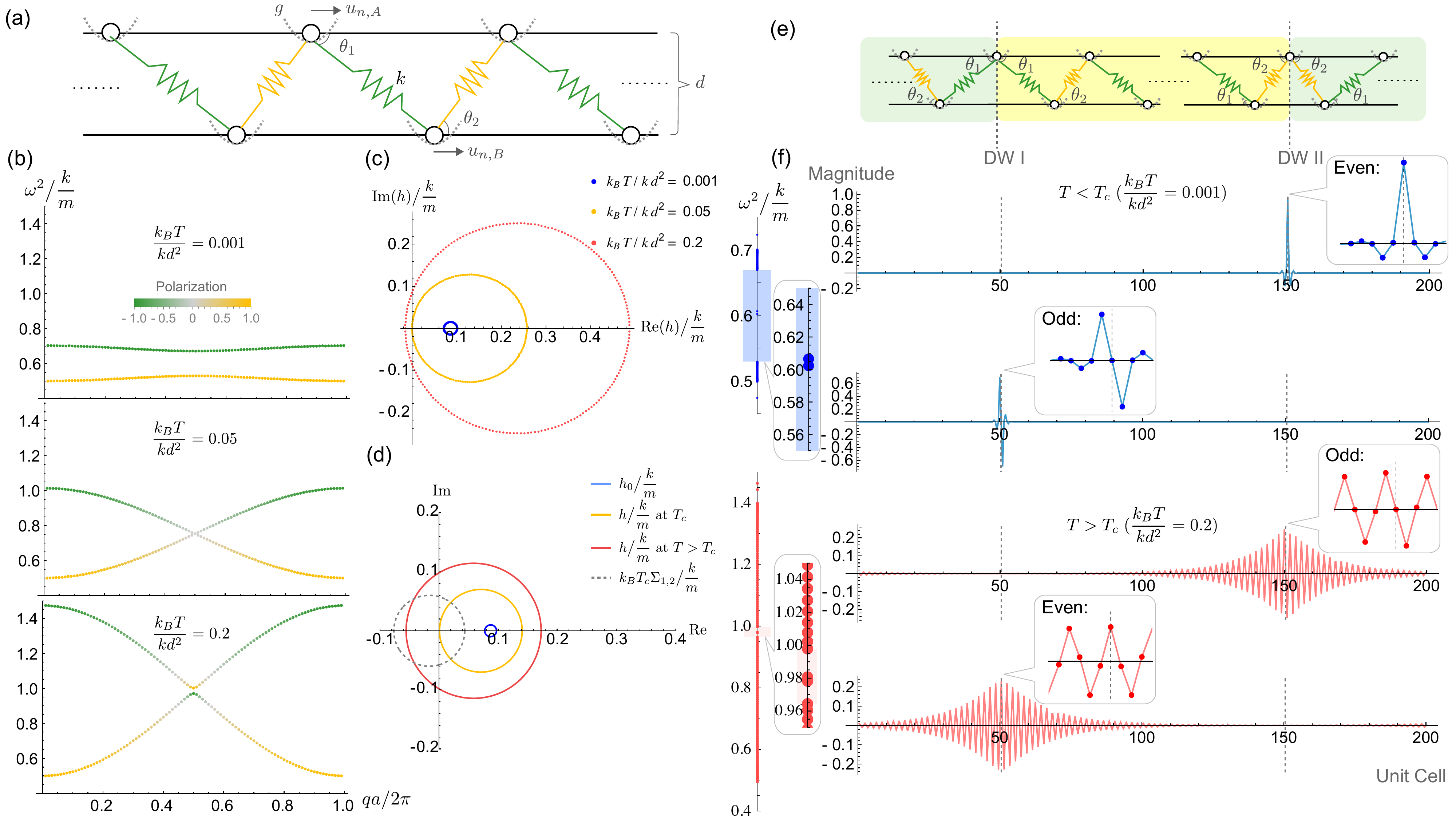}
    \caption{Entropy induced topological transition in a zigzag SSH chain as a general anharmonic lattice. (a) System illustration. (b) Band structures measured in MD simulation. The polarization is the expectation value of $\sigma_x$. (c) Off-diagonal term $h(q)$ in $D_{\textrm{eff}}(q)$ measured in MD simulation, showing the change of winding number as $T_c$ is crossed. (d) 
    $h_0(q)$ and its correction $Nk_BT\Sigma_{1,2}$ calculated from theory. As $T$ increases, the change of winding number agrees with the simulation although  $T_c$ takes a different value, given that the theory is a leading order expansion.
(e) Illustration of two domain walls of zigzag chain. 
    (f) Band structure and boundary modes measured in MD simulation at $T<T_c$ and $T>T_c$. The zoomed-in figures show the parity of the boundary modes change as we increase temperature. The simulation uses 200 unit cells.}
    \label{fig:fig4}
\end{figure*}

Our general perturbation theory utilizes Dyson's equation for renormalized correlation functions (Supplemental Material Sec. VA \cite{si})
\begin{equation}\label{EQ:Delta}
\tilde{\Delta} =\tilde{\Delta}^{(0)}+\tilde{\Delta}^{(0)}\Sigma \tilde{\Delta}, 
\end{equation}
where $\tilde{\Delta}(q)\equiv \langle u(q)u(-q) \rangle $ is the correlation function, and $\tilde{\Delta}^{(0)}$ is the quadratic theory correlation. Here $\Sigma$ is the phonon self-energy term, including fluctuation corrections from the anharmonic terms.

This perturbation theory conveniently gives us the effective dynamical matrix, essential for extracting the topological transition, 
\begin{equation}\label{EQ:DeffZ}
D_{\text{eff}}(T,q)\equiv Nk_B T\tilde{\Delta} ^{-1} = D_0(q)-Nk_BT\Sigma (q)
\end{equation}
from Eq.~\eqref{EQ:Delta}, where $D_0(q)=Nk_B T(\tilde{\Delta} ^{(0)})^{-1}$ is the quadratic theory (or $T=0$) dynamical matrix.  This follows the same equilibrium-statistical-mechanics relation we used to extract the effective dynamical matrix from MD simulations, Eq.~\eqref{EQ:uuDeff}. 
Thus, all we need to do to find the 
phonon self-energy matrix $\Sigma(q)$, following the standard diagrammatic expansion.  

As an illustrative example, we consider one more lattice model which has more generic anharmonicity from geometric nonlinearity instead of simple pinning springs, as shown in Fig.~4a.  Each unit cell has two sites, A and B, both confined to move along their own tracks along $x$. They are connected by springs of spring constant $k$ and angle $\theta_A,\theta_B$ to the $x$ axis. Although the springs are harmonic, their tilted geometry creates geometric nonlinearity, as detailed in the Supplemental Material Sec. VB \cite{si}. We additionally put harmonic pinning potentials of strength $g$ on all sites. 

At $T=0$, defining the projection of the springs $K_i = k \cos^2 \theta_i$ in $x$ direction, the chain has a dynamical matrix
\begin{equation}
    D_0(q)  = (K_A+K_B+g)I - 
    \begin{pmatrix}
    0 & h_0(q)\\
    h_0^*(q) & 0
\end{pmatrix},\label{EQ:DZ}
\end{equation}
with $h_0(q)\equiv K_A+K_B \, e^{-iqa}$ controlling the topological winding number, $n_C=0$ for $K_B<K_A$ and $n_C=-1$ for $K_B>K_A$, following the Su–Schrieffer–Heeger (SSH) model~\cite{su1979solitons}. 

At $T>0$, we compute fluctuation corrections to $D_{\text{eff}}(T,q)$ following Eq.~\eqref{EQ:DeffZ}. At one-loop level, the self-energy consists of three diagrams
\begin{equation}
 \Sigma(q) = 
 \hbox{\begin{tikzpicture} 
\draw[thick](-1,0) circle (0.25);
\draw (-1.5,-0.25) -- (-0.5,-0.25);
\end{tikzpicture}}
+
\hbox{\begin{tikzpicture} 
\draw[thick](-1,0) circle (0.25);
\draw (-1.5,0) -- (-1.25,0);
\draw (-0.75,0) -- (-0.5,0);
\end{tikzpicture}} 
+
\hbox{\begin{tikzpicture} 
\draw[thick](-1,-0.125) circle (0.25);
\draw (-1,-0.375) -- (-1,-0.5);
\draw (-1.25,-0.5) -- (-0.75,-0.5);
\end{tikzpicture}}
\end{equation}
 This corrects the off-diagonal term $h(q)$ which controls the topological winding number, causing the gap to close and reopen at $T_c$, in a geometry-dependent way (Fig.~\ref{fig:fig4}).

To demonstrate the consequence of this entropy-enabled topological transition, we construct a 2-domained structure with $K_A<K_B$ and $K_A>K_B$ respectively (Fig.~\ref{fig:fig4}e). 
At $T=0$, the band topology determines that we have an even (odd) interface mode at DW I (II).  At $T>T_c$ due to the switch of the band topology, our theory predicts that the even-odd parity at the two DWs will flip. Our MD simulations verified this (Fig. 4f).  


\noindent{\it Conclusion and Discussion.}---
We show that entropy can create nontrivial band topology through phonon anharmonicity in mechanical lattices, giving rise to the surprising phenomenon of boundary modes emerging upon heating. This theory establishes fundamental principles of characterizing topological modes at finite temperature and controlling vibrational topology in thermal systems, and can be tested in micro- and nanoscale assemblies and printed metamaterials.  

\noindent{\it Acknowledgments.}-- We acknowledge support from the Office of Naval Research (MURI N00014-20-1-2479), and National Science Foundation
through the Materials Research Science and Engineering Center at the University of Michigan, Award No. DMR-2309029.

\bibliographystyle{unsrt}
\bibliography{draft}
\end{document}


\preprint{APS/123-QED}

\title{Supplemental Material for \\ ``Entropy-enabled topological boundary states in mechanical lattices''}

  \author{Jiadong Liu}
   \affiliation{
 Department of Physics,
  University of Michigan, Ann Arbor, 
 MI 48109-1040, USA
 }

\author{Kai Sun}
 \affiliation{
 Department of Physics,
  University of Michigan, Ann Arbor, 
 MI 48109-1040, USA
 }

 \author{Xiaoming Mao}
 \affiliation{
 Department of Physics,
  University of Michigan, Ann Arbor, 
 MI 48109-1040, USA
 }

\date{\today}
             
\maketitle

\onecolumngrid

\tableofcontents

\section{Effective Stiffness of Vertical Pinning Springs}\label{sec:level1}
In mechanical systems where the system Hamiltonian has anharmonic terms, thermal fluctuations provide corrections to the interaction. As a result, at different temperatures, the same potential can have different effective stiffness. We are interested in anharmonic potentials whose effective stiffness is useful to tune system topology. We find that vertical pinning springs can provide an anharmonic potential to achieve this goal, followed by a simple theoretical derivation, and such a system has easy experimental implementation. This section introduces how the effective stiffness of vertical pinning springs changes as a function of temperature. Its implication on system topology when equipped on a mechanical lattice will be shown in Sec. \ref{sec:level3}.
 
\subsection{Theory for Horizontal Entropic Rigidity of a Vertically Pinned Particle in 1D}\label{sec:1d vertical theory}
\begin{figure}[h]
    \centering
    \includegraphics[width=0.15\linewidth]{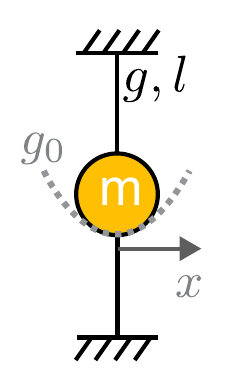}
    \caption{One particle with local harmonic potential and vertical pinning springs}
    \label{fig:verticalspring}
\end{figure}

Consider a 1D model for a point mass $m$ in a harmonic potential $H_0(x) = \frac{1}{2}g_0x^2$. We then add a pair of harmonic springs that are connected to $m$ from the top and bottom (Fig. \ref{fig:verticalspring}). The vertical springs give anharmonic terms to the system Hamiltonian. 

Suppose the vertical springs have stiffness $g$ and rest length $l$. Expanding the elongation of one spring leads to 

\begin{equation}
    \begin{aligned}
        \Delta l &= \sqrt{x^2+l^2}-l\\
        &=l\sqrt{1+\left(\frac{x}{l}\right)^2}-l\\
        &=\frac{1}{2l}x^2+O(x^3)
    \end{aligned}
\end{equation}

When $x$ is small, the system Hamiltonian that include the two vertical springs is approximately 

\begin{equation}
    H=\frac{1}{2}g_0x^2+\frac{1}{4}\frac{g}{l^2}x^4
    \label{eq:si_1dverticalpotential}
\end{equation}

Under canonical ensemble, the partition function of this Hamiltonian can be calculated by 

\begin{equation}
    \begin{aligned}
        Z &= \int dx \, e^{-\frac{H}{k_BT}}\\
        &= \sqrt{\frac{4s}{g_0}} e^{\beta s}K_{1/2}(\beta s)
    \end{aligned}
    \label{eq:si_1d_parition}
\end{equation}
with $s = \frac{g_0^2l^2}{8g}$ and $K_{1/2}$ is the modified Bessel function of the second kind \cite{zhang2016finite}.

The correlation function is related to the partial derivative of the partition function by
\begin{equation}
    \begin{aligned}
        \partial_{g_0} \log Z &= \frac{\partial \log Z}{ \partial Z} \partial_{g_0} Z\\
        &= \frac{1}{Z} \int dx \left(-\beta\frac{1}{2}x^2\right)e^{-\beta H}\\
        &=-\beta\frac{1}{2}\langle x^2 \rangle
    \end{aligned}
    \label{eq:si_1d_derivative}
\end{equation}
Rearrange Eq. \ref{eq:si_1d_derivative} and plug in Eq. \ref{eq:si_1d_parition}.
\begin{equation}
    \begin{aligned}
        \langle x^2 \rangle &= -\frac{2}{\beta}\partial_{g_0} \log Z\\
        &= \frac{4s}{g_0}\left(\frac{K_{3/4}(\beta s)}{K_{1/4}(\beta s)}-1\right)
    \end{aligned}
    \label{eq:si_1d_vertical_theory}
\end{equation}
This gives the effective stiffness at $T$
\begin{equation}
	\begin{aligned}
		k_{\text{eff}}(T)&=k_BT \langle x^2 \rangle ^{-1}\\
		&=\frac{2g\cdot k_BT}{g_0l^2}\left(\frac{K_{3/4}(\beta s)}{K_{1/4}(\beta s)}-1\right)^{-1}
		\label{eq:si_1d_keff}
	\end{aligned}
\end{equation}
To the leading order in $T$, 
\begin{equation}
	k_{\text{eff}}(T) \approx g_0+k_BT \cdot \frac{3g}{g_0l^2}
    \label{eq:si_1d_keff_approx}
\end{equation}
With the vertical pinning springs, $k_{\text{eff}}$ increases as a function of $T$ with a rate of $\frac{3g}{g_0l^2}$ when the temperature is low.

\subsection{Horizontal Entropic Rigidity in 2D}\label{sec:2d vertical theory}
If we allow $m$ to move in the plane that is perpendicular to the vertical springs, the Hamiltonian is approximately
\begin{equation}
    H\approx\frac{1}{2}g_0r^2+\frac{1}{4}\frac{g}{l^2}r^4
\end{equation}
with $r=\sqrt{x^2+y^2}$. 

Using polar coordinate, we can calculate the correlation function by
\begin{equation}
    \begin{aligned}
        \langle x^2 \rangle &= \frac{1}{2} \langle r^2 \rangle\\
        &=\frac{1}{2}\frac{\int dr\,r^3e^{-\beta H(r)}}{\int dr\,r\,e^{-\beta H(r)}}\\
        &=\frac{2s}{g}\left(\frac{\sqrt{\frac{1}{\beta s}}e^{-\beta s}}{\sqrt{\pi}\,\text{erfc}(\sqrt{\beta s})}-1\right)
    \end{aligned}
\end{equation}
where $s = \frac{g_0^2l^2}{4g}$ and erfc is the complementary error function. 

This leads the effective stiffness at $T$ to be 
\begin{equation}
	\begin{aligned}
		k_{\text{eff}}(T)&=k_BT \langle x^2 \rangle ^{-1}\\
		&=\frac{2g\cdot k_BT}{g_0l^2}\left(\frac{\sqrt{\frac{1}{\beta s}}e^{-\beta s}}{\sqrt{\pi}\,\text{erfc}(\sqrt{\beta s})}-1\right)^{-1}
	\end{aligned}
	\label{eq:si_2d_keff}
\end{equation}
To get the leading order approximation, let $z=\sqrt{\beta s}$. The complementary error function has the expansion  (Poincaré expansion)
\begin{equation}
	\sqrt{\pi} z e^{z^2} \text{erfc}(z)  = \sum_{n=0}^{\infty}(-1)^n \frac{(2n-1)!!}{(2z^2)^n}
\end{equation}
Let $u=1/z^2$. The reciprocal is expanded by 
\begin{equation}
\begin{aligned}
	\frac{\sqrt{\frac{1}{\beta s}}e^{-\beta s}}{\sqrt{\pi}\,\text{erfc}(\sqrt{\beta s})}&=\left(\sum_{n=0}^{\infty}(-1)^n \frac{(2n-1)!!}{2^n}u^n\right)^{-1}\\
	&=1+\frac{1}{2}u-\frac{1}{2}u^2+O(u^3)
\end{aligned}
\end{equation}
Therefore, the low temperature limit of $k_{\text{eff}}$ is 
\begin{equation}
	\begin{aligned}
		k_{\text{eff}}(T)&\approx\frac{2g\cdot k_BT}{g_0l^2}\left(\frac{1}{2}u-\frac{1}{2}u^2\right)^{-1}\\
		&\approx g_0+k_BT\cdot \frac{4g}{g_0l^2}
	\end{aligned}
    \label{eq:si_2d_keff_approx}
\end{equation}

\subsection{Rescaling of Theory}
The theory rescales with the rest length of the vertical spring $l$ in the following way. In $k_{\text{eff}}(T)$, $T$ always appears as $\frac{k_BT}{l^2}$. In 1D theory (Eq. \ref{eq:si_1d_keff}), $T$ shows as 
\begin{equation}
	k_{\text{eff}}(T)=\frac{2g}{g_0}\cdot \frac{k_BT}{l^2}\left(\frac{K_{3/4}\left(\frac{g_0^2}{8g}\cdot \frac{l^2}{k_BT}\right)}{K_{1/4}\left(\frac{g_0^2}{8g}\cdot \frac{l^2}{k_BT}\right)}-1\right)^{-1}
\end{equation}
In 2D theory (Eq. \ref{eq:si_2d_keff}), it is 
\begin{equation}
	k_{\text{eff}}(T)=\frac{2g}{g_0}\cdot \frac{k_BT}{l^2}\left(\frac{\sqrt{\frac{4g}{g_0^2}\cdot \frac{k_BT}{l^2}}e^{-\frac{g_0^2}{4g}\cdot \frac{l^2}{k_BT}}}{\sqrt{\pi}\,\text{erfc}\left(\sqrt{\frac{g_0^2}{4g}\cdot \frac{l^2}{k_BT}}\right)}-1\right)^{-1}
\end{equation}
Hence, the ratio $\frac{k_BT}{l^2}$ is the factor to consider when computing the correction from temperature. 

On the other hand, if we take the particle mass $m$ in to account, the partition function can be written as 
\begin{equation}
	Z=\int dx\, e^{-\frac{H/m}{k_BT/m}}
\end{equation}
This rescales the Hamiltonian into 
\begin{equation}
	\frac{H}{m}=\frac{1}{2}\frac{g_0}{m}x^2+\frac{1}{4}\frac{g}{m}\frac{1}{l^2}x^4
\end{equation} 
From the calculation of the correlation function, we get $\frac{k_{\text{eff}}(T)}{m}$ in the form of Eq. \ref{eq:si_1d_keff} and Eq. \ref{eq:si_2d_keff} with $q_0$ replaced by $\frac{q_0}{m}$, $q$ replaced by $\frac{q}{m}$, and $\frac{k_BT}{l^2}$ replaced by $\frac{k_BT}{ml^2}$.
In 1D theory, 
\begin{equation}
	\frac{k_{\text{eff}}(T)}{m}=\frac{2(g/m)}{(g_0/m)}\cdot \frac{k_BT}{ml^2}\left(\frac{K_{3/4}\left(\frac{(g_0/m)^2}{8(g/m)}\cdot \frac{ml^2}{k_BT}\right)}{K_{1/4}\left(\frac{(g_0/m)^2}{8(g/m)}\cdot \frac{ml^2}{k_BT}\right)}-1\right)^{-1}
\end{equation}
In 2D theory,
\begin{equation}
	\frac{k_{\text{eff}}(T)}{m}=\frac{2(g/m)}{(g_0/m)}\cdot \frac{k_BT}{ml^2}\left(\frac{\sqrt{\frac{4(g/m)}{(g_0/m)^2}\cdot \frac{k_BT}{ml^2}}e^{-\frac{(g_0/m)^2}{4(g/m)}\cdot \frac{ml^2}{k_BT}}}{\sqrt{\pi}\,\text{erfc}\left(\sqrt{\frac{(g_0/m)^2}{4(g/m)}\cdot \frac{ml^2}{k_BT}}\right)}-1\right)^{-1}
\end{equation}

This rescale convention is used when numerical results are needed from the theory. Taking $\frac{\text{spring constant}}{m}$ makes the numerical result have a reasonable magnitude and be comparable with eigenfrequencies since our model typically applies to particles at small length scales. In addition, temperature is considered as the ratio $\frac{k_BT}{ml^2}$, which is convenient at low temperature. When temperature is needed to be compared to spring energy, then the convention $\frac{k_BT}{kl^2}$ from $\frac{k_BT}{ml^2}/(\frac{k}{m})$ is used, where $k$ is some spring constant.

\section{Band Structure and Topology of Lattice Model 1 and 2 at $T=0$}\label{sec:level2}

We first discuss the results on the band structure and topology for the 1D chain and honeycomb lattice at $T=0$. These results tell us what determines the band gap and system topology in these lattice models. Later, in our finite temperature model (Sec. \ref{sec:level3}), we build an effective theory that map the finite temperature model to an effective zero temperature model. Hence, the results at $T=0$ provide the guideline to design our finite temperature systems. 

\subsection{1D Chain in Lattice Model 1}\label{sec:sshband}

\begin{figure}[h]
    \centering
    \includegraphics[width=0.75\linewidth]{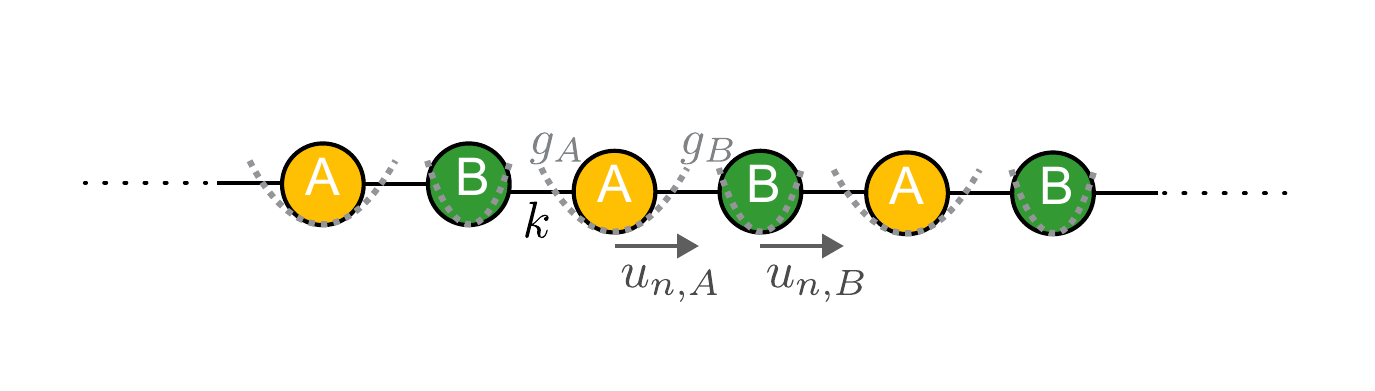}
    \caption{1D  chain with staggered local harmonic potential.}
    \label{fig:si_1dssh}
\end{figure}

We start with a 1D diatomic spring-mass chain. All mass points have the same mass $m$ and are connected by springs with the same stiffness $k$. In addition, we have the mass point type A pinned by a harmonic potential with stiffness $g_A$ and the mass point type B pinned by a harmonic $g_B$ (Fig. \ref{fig:si_1dssh}).

This is a classical diatomic chain with staggered pinning potential setup, and the system Hamiltonian is 
\begin{equation}
    H=\sum_n\left(\frac{1}{2}k(u_{n,A}-u_{n,B})^2+\frac{1}{2}k(u_{n,B}-u_{n+1,A})^2+\frac{1}{2}g_Au_{n,A}^2+\frac{1}{2}g_Bu_{n,B}^2\right)
\end{equation}
Using periodic boundary conditions with the Fourier convention $u_n=\frac{1}{N}\sum_q u(q)e^{iqna}$, the dynamical matrix in momentum space is 
\begin{equation}
    D(q)  = 
    \begin{pmatrix}
    2k+g_A & -k(1+e^{-iqa})\\
    -k(1+e^{iqa}) & 2k+g_B
\end{pmatrix}
\label{eq:si_sshzerodynamicalmatrix}
\end{equation}
where $a$ is the lattice constant.

The eigenvalues of $D(q)$ have two branches. 
\begin{equation}
	\omega^2=\frac{g_A+g_B}{2}+2k\pm \sqrt{\left(\frac{g_A-g_B}{2}\right)^2+2k^2(1+\cos{qa})}
\end{equation}

\begin{figure}[h]
    \centering
    \includegraphics[width=0.55\linewidth]{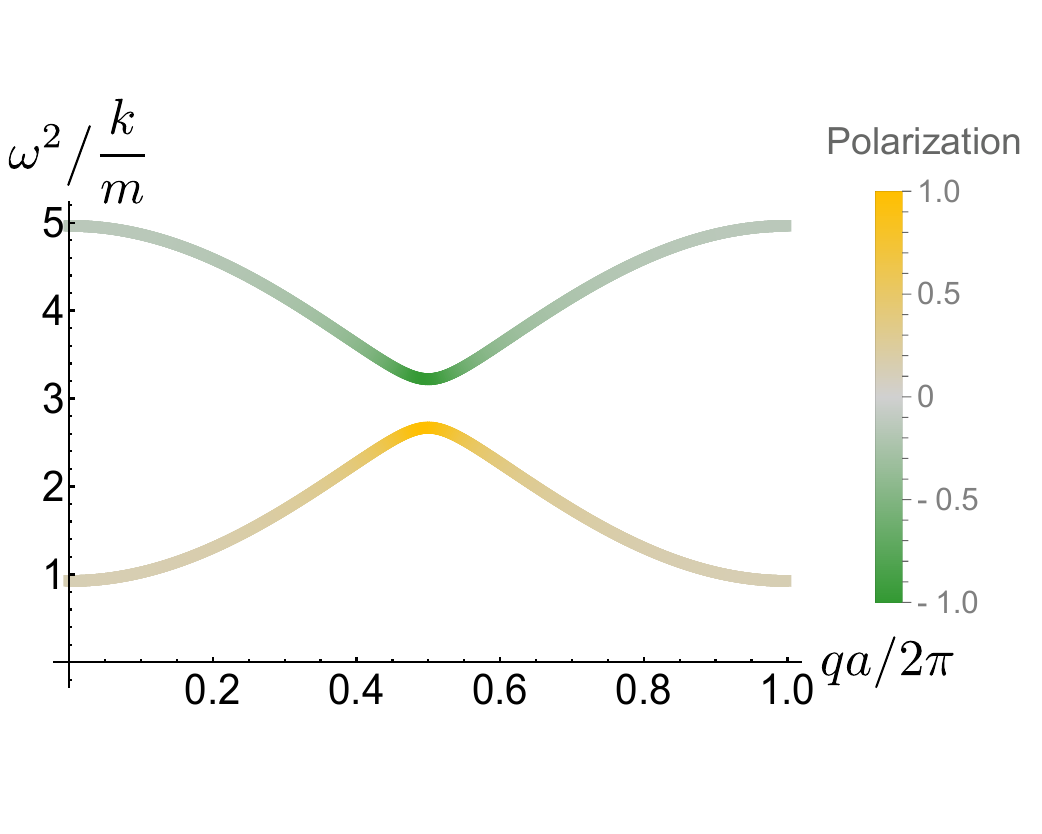}
    \caption{1D chain with staggered pinning potential band structure. The polarization is calculated by the expectation of the Pauli matrix $\sigma_z$. The spring constants are chosen as $g_A/k=0.67$ and $g_B/k=0.89$}
    \label{fig:si_1dband}
\end{figure}

At $q=\frac{\pi}{a}$, the eigenvalues are $2k+g_A$ and $2k+g_B$ with the eigenvectors 
$\begin{pmatrix}
    1\\
    0
\end{pmatrix}$ 
and 
$\begin{pmatrix}
    0\\
    1
\end{pmatrix}$.
One example of the band structure is shown in Fig. \ref{fig:si_1dband}.
Hence, the size of the band gap is determined by $|g_A-g_B|$ at $q = \frac{\pi}{a}$. The systems with $g_A > g_B$ and $g_A < g_B$ have different topology.
For $g_A\neq g_B$, the Zak phase of each band is quantized by
inversion symmetry \cite{Zak_1989}. Using the Fourier convention
in Eq.~\eqref{eq:si_sshzerodynamicalmatrix}, it is given by
\begin{equation}
    \phi=\lim_{N\to\infty}\arg\left[
    \prod_{i=0}^{N-1}
    \langle\psi(q_{i+1})|L|\psi(q_i)\rangle
    \right]\pmod{2\pi},
    \qquad
    L=
    \begin{pmatrix}
        1 & 0\\
        0 & e^{i\Delta q\,a/2}
    \end{pmatrix},
\end{equation}
where $|\psi(q)\rangle$ is the normalized eigenvector of the
band, $\Delta q=2\pi/(Na)$, $q_i=i\Delta q$, and
$|\psi(q_N)\rangle=|\psi(q_0)\rangle$.
The link matrix $L$ accounts for the intracell positions
$\tau_A=0$ and $\tau_B=a/2$ and is included in every overlap,
including the closing overlap.

With this choice of origin, the Zak phase takes the values
$0$ or $\pi$ modulo $2\pi$. For the lower band, the corresponding
topological index is
\begin{equation}
    C\equiv\frac{\phi}{2\pi}
    =
    \begin{cases}
        0 & \text{if } g_A<g_B,\\
        -\frac{1}{2} & \text{if } g_A>g_B,
    \end{cases}
    \label{eq:si_1dzakphase}
\end{equation}
where we choose the representative $\phi=0$ or $-\pi$.
For this model, the index is also related to the lower-band
sublattice polarization at $q=\pi/a$:
$\langle\sigma_z\rangle=1+4C$, where
$\langle\sigma_z\rangle=|\psi_A|^2-|\psi_B|^2$
for a normalized eigenmode.
Here $\langle\sigma_z\rangle=+1$ ($-1$) indicates that the
eigenmode has nonzero displacement only on the $A$ ($B$) sublattice.
At $g_A=g_B$, the band gap closes at $q=\pi/a$, and the
individual-band Zak phases are no longer well defined.

In our simulations, we obtain the effective dynamical matrix from time-averaged displacement correlations. In the infinite-time limit, these correlations recover the inversion symmetry of the system, so the lower-band Zak phase is quantized on either side of the topological transition and jumps by \(\pi\) as the gap closes and reopens. For a finite averaging time, statistical fluctuations leave a small inversion-symmetry-breaking component in the measured correlations. Near the transition, the small band gap amplifies its effect on the eigenvectors, rounding the jump in the measured Zak phase.


\subsection{Honeycomb Lattice in Lattice Model 2}
\begin{figure}[h]
    \centering
    \includegraphics[width=0.8\linewidth]{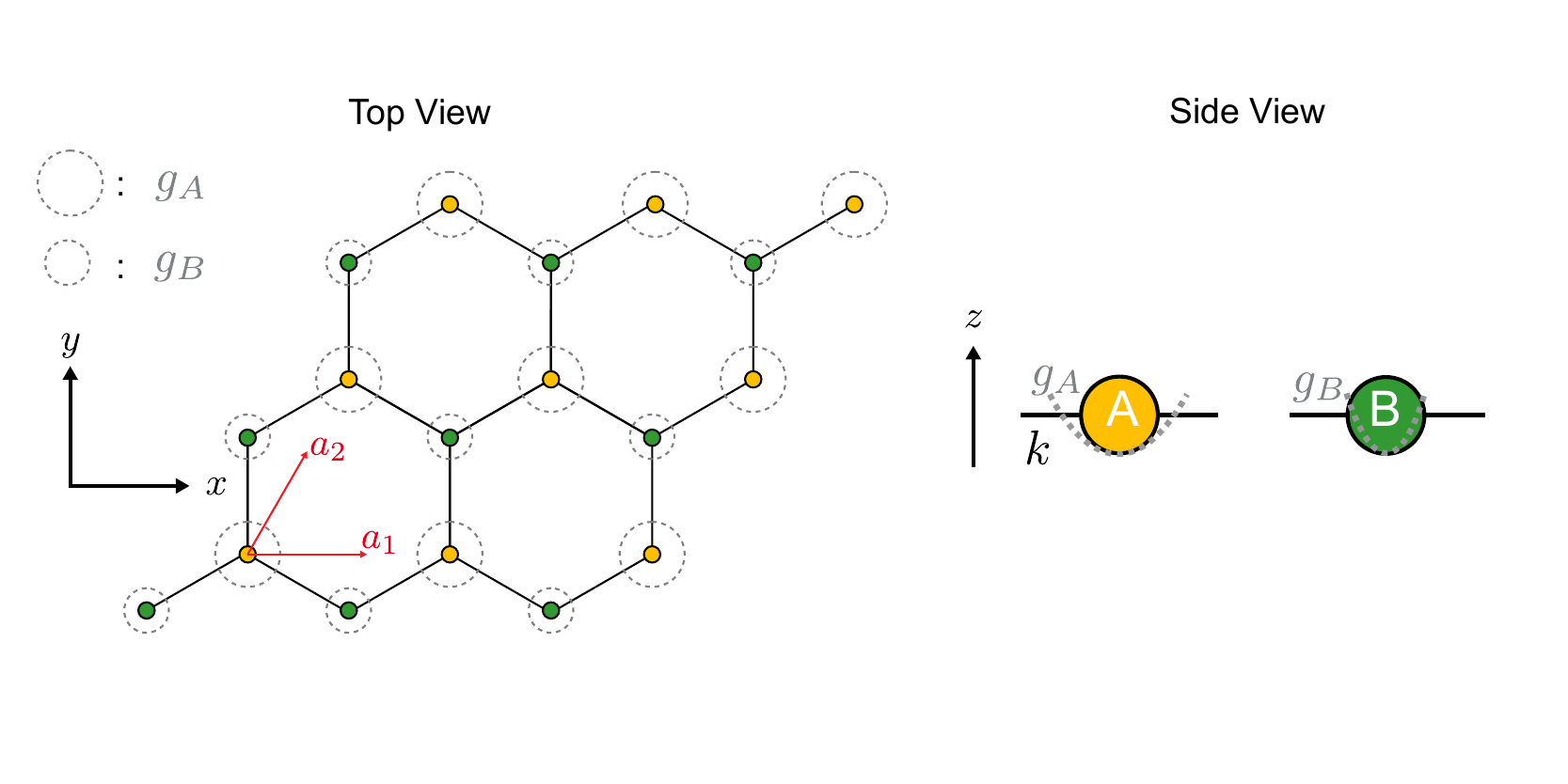}
    \caption{Honeycomb lattice with harmonic pinning}
    \label{fig:si_honeycomb}
\end{figure}

We take a honeycomb spring-mass network. Let sites A have a harmonic pinning potential $g_A$, and sites $B$ have a harmonic pinning potential $g_B$ (Fig. \ref{fig:si_honeycomb}). We only allow the lattice sites to move in the $x-y$ plane. 
With periodic boundary conditions, the dynamical matrix in momentum space is 
\begin{equation}
D(\boldsymbol{q})=
\begin{pmatrix}
	\left(g_A+\frac{3}{2}k\right) \boldsymbol{1} & -k \boldsymbol{K(q)} \\
	-k \boldsymbol{K^{\dagger}(q)} & \left(g_B+\frac{3}{2}k\right) \boldsymbol{1} 
\end{pmatrix}
\end{equation}
using the basis $\{u_{A,x}, u_{A,y}, u_{B,x}, u_{B,y} \}$ and lattice vectors $a_1=\{1,0\}a$ and $a_2 = \{1/2, \sqrt{3}/2\}a$. (We put sublattice A at the origin and B at $(0,a/\sqrt{3})$.) $\boldsymbol{1}$ is a 2 by 2 identity matrix, and $\boldsymbol{K(q)}$ takes the form
\begin{equation}
	\boldsymbol{K(q)} =
\begin{pmatrix}
\dfrac{3}{2}\cos\!\left(\dfrac{q_xa}{2}\right) e^{-i \frac{\sqrt{3}}{2}q_ya} &
-i\,\dfrac{\sqrt{3}}{2}\sin\!\left(\dfrac{q_xa}{2}\right) e^{-i \frac{\sqrt{3}}{2}q_ya} \\[12pt]
-i\,\dfrac{\sqrt{3}}{2}\sin\!\left(\dfrac{q_xa}{2}\right) e^{-i \frac{\sqrt{3}}{2}q_ya}  &
1+\dfrac{1}{2}\cos\!\left(\dfrac{q_xa}{2}\right) e^{-i \frac{\sqrt{3}}{2}q_ya}
\end{pmatrix}
\label{si_honeycombkmatrix}
\end{equation}
with $\mathbf{q}=(q_x,q_y)$.

\begin{figure}[h]
    \centering
    \includegraphics[width=0.8\linewidth]{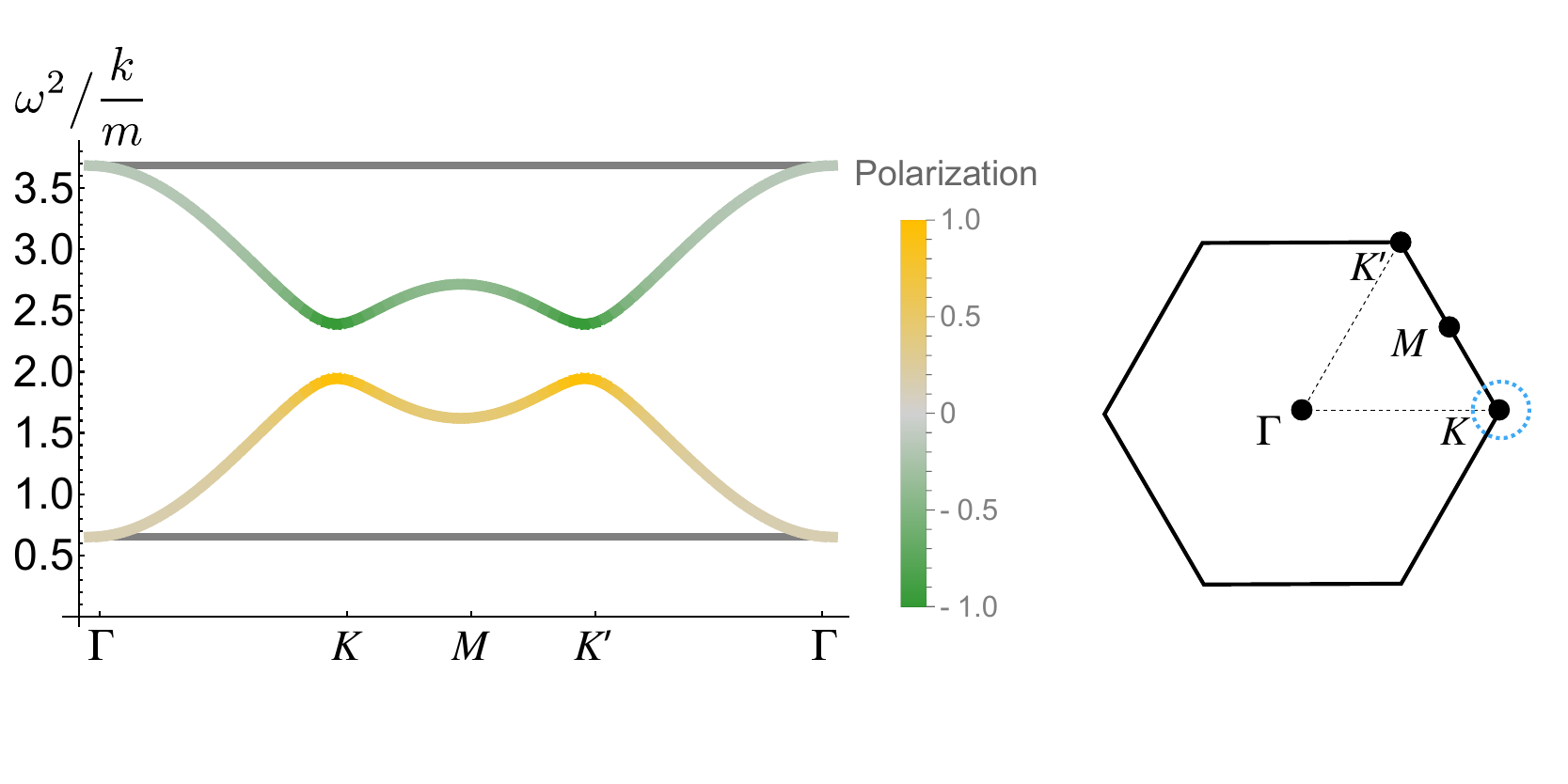}
    \caption{Left: Honeycomb lattice band structure. $g_A/k=4/9$. $g_B/k=8/9$. Polarization is calculated by $(|u_{A,x}|^2+|u_{A,y}|^2)-(|u_{B,x}|^2+|u_{B,y}|^2)$ using the eigenmodes from the two middle bands. Right: Honeycomb lattice reciprocal space. The black dashed line marks the path connecting the high symmetry points. The blue dashed line is the berry phase calculation path}
    \label{fig:si_honeycombband}
\end{figure}

The eigenvalues of $D(q)$ give four branches. Two branches are constant and the other two branches that depend on $q$ are 
\begin{equation}
	\omega^2_{2,3} = \frac{g_A+g_B}{2}+\frac{3}{2}k \pm \sqrt{\left(\frac{g_A-g_B}{2}\right)^2+\frac{k^2}{4}|f(q)|^2}
\end{equation}
with $|f(q)|^2=3+2\cos{q_x a}+4\cos{(\frac{q_xa}{2})}\cos{(\frac{\sqrt{3}q_y a}{2})}$. As a result, at K point ($q=(4\pi/3a,0 )$), $\omega^2_{2,3}=g_A+\frac{3}{2}k$ and $g_B+\frac{3}{2}k$. There exists a band gap of size $|g_A-g_B|$. One example of the band structure is shown in Fig. \ref{fig:si_honeycombband} Left.  Furthermore, as $|g_A-g_B| \to 0$, the berry phase $\phi$ calculated along a loop that includes the K point (Fig. \ref{fig:si_honeycombband} Right) is either $\pi$ or $-\pi$. The berry phase is calculated using the definition
\begin{equation}
    \phi = \lim_{N\to\infty}\arg\left[
    \prod_{i=0}^{N-1}
    \langle\psi(q_{i+1})|\psi(q_i)\rangle
    \right]\pmod{2\pi}
\end{equation}
where $|\psi(q)\rangle$ is the normalized eigenvector of $D(q)$ and $q_i$ is a list of momentum along a loop around the K point with $q_N=q_0$. This gives the valley Chern number which is the topological index related to the valley hall effect \cite{Xiao_Yao_Niu_2007}. For the lower band (clockwise loop), the valley Chern number computed from the berry phase around the $K$ point is 
\begin{equation}
\begin{aligned}
C_K&=\frac{\phi}{2\pi}\\
&=\begin{cases} 
0.5 & \text{if } g_A <g_B \\
-0.5  & \text{if } g_A >g_B 
\end{cases}
\end{aligned}
\label{eq:si_honeycombberryphase}
\end{equation}

\section{Finite Temperature Effective Band Structure and Topology of Lattice Model 1 and 2}\label{sec:level3}
\subsection{Lattice Model 1: 1D Chain with Staggered Vertical Springs}
\subsubsection{1D Chain with Staggered Vertical Springs Band Gap Closing and Topological Transition}\label{sec:si_sshpinband}

We introduce how the band gap and system topology are changed by thermal fluctuations in our 1D chain model. As discussed in Sec. \ref{sec:sshband}, the band gap and system topology of the zero temperature chain (Fig. \ref{fig:si_1dssh}) depend on the pinning potential $g_A$ and $g_B$. Therefore, if we replace the harmonic pinning potential $g_A$ and $g_B$ with some anharmonic potential such that under thermal fluctuations, their effective stiffness satisfies $g_{A,\text{eff}}(T=0)<g_{B,\text{eff}}(T=0)$ and $g_{A,\text{eff}}(T>T_c)<g_{B,\text{eff}}(T>T_c)$ for a finite $T_c$, the system topology will change as we increase temperature. Such kind of anharmonic potential can be realized by adding a pair of vertical pinning springs we introduced in Sec. \ref{sec:1d vertical theory} to the 1D chain in Sec. \ref{sec:sshband}.

We also notice that at $q = \frac{\pi}{a}$, the two eigenvectors of the classical 1D chain with staggered pinning potential dynamical matrix (Eq. \ref{eq:si_sshzerodynamicalmatrix}) are $\begin{pmatrix}
    1\\
    0
\end{pmatrix}$ 
and 
$\begin{pmatrix}
    0\\
    1
\end{pmatrix}$. This indicates that $u_A(q)$ and $u_B(q)$ decouple at $q = \frac{\pi}{a}$, so the eigenvalues of $D\left(\frac{\pi}{a}\right)$ can be estimated by looking at an isolated site A or B. 

\begin{figure}[h]
    \centering
    \includegraphics[width=0.75\linewidth]{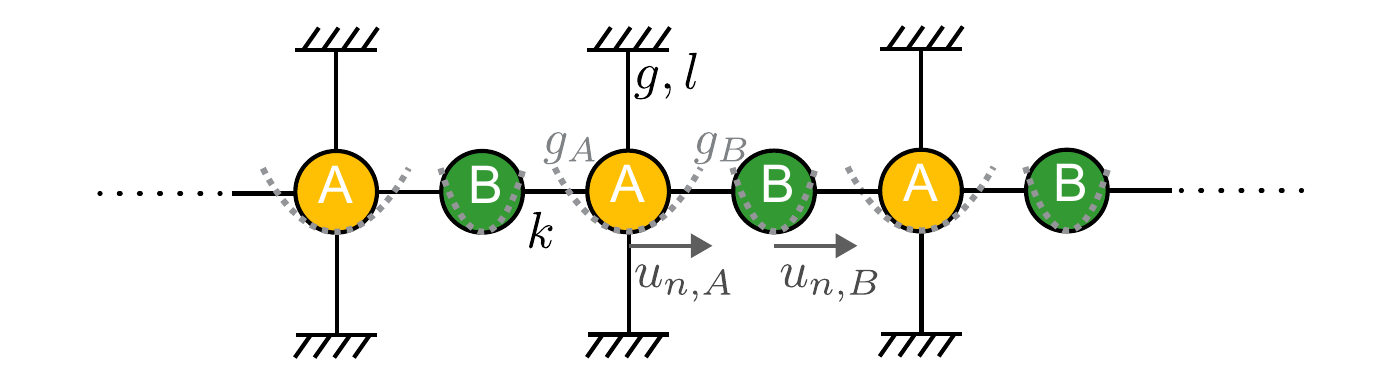}
    \caption{1D chain with staggered harmonic potential and vertical pinning}
    \label{fig:si_1dsshpin}
\end{figure}

If we add vertical pinning springs to site A (Fig. \ref{fig:si_1dsshpin}), our theory for an isolated site discussed in Section \ref{sec:1d vertical theory} can still be applied here. At $q = \frac{\pi}{a}$, 
\begin{equation}
	D(\frac{\pi}{a})=
	\begin{pmatrix}
    g_A+2k & 0\\
    0 & g_B+2k
\end{pmatrix}
\end{equation}
The harmonic term for site A in the Hamiltonian becomes
\begin{equation}
	H_{AA}(q) = \frac{1}{2}(2k+g_A)|u_A(q)|^2
\end{equation}
Comparing with the one particle configuration in Fig. \ref{fig:verticalspring}, the site A the  chain (Fig. \ref{fig:si_1dsshpin}) is connected to two neighboring harmonic spring with stiffness $k$. So, when we consider the site A as an isolated site and apply the theory for effective stiffness of one particle with vertical pinning (Eq. \ref{eq:si_1d_keff}), the two ends of the springs $k$ are fixed and the zero temperature limit of the effective stiffness of site A is $g_0 = g_A+2k$. At $T>0$, Eq. \ref{eq:si_1d_keff} gives
\begin{equation}
	g_{A,\text{eff}}(T)+2k=\frac{2g\cdot k_BT}{(2k+g_A)l^2}\left(\frac{K_{3/4}(\beta s)}{K_{1/4}(\beta s)}-1\right)^{-1}
	\label{eq:si_1dsshpingeff}
\end{equation}
with $s = \frac{(2k+g_A)^2l^2}{8g}$. The stiffness $k$ does not get any correction from thermal flucations so we write them outside $g_{A,\text{eff}}$ and group the corrections with $g_A$. We define $g_{A,\text{eff}}$ as the effective stiffness of $g_A$, and to the leading order in $T$,
\begin{equation}
    g_{A,\text{eff}}(T) \approx g_A+k_BT \cdot \frac{3g}{(2k+g_A)l^2}
\end{equation}
according to Eq. \ref{eq:si_1d_keff_approx}.

\begin{figure}[h]
    \centering
    \includegraphics[width=1.0\linewidth]{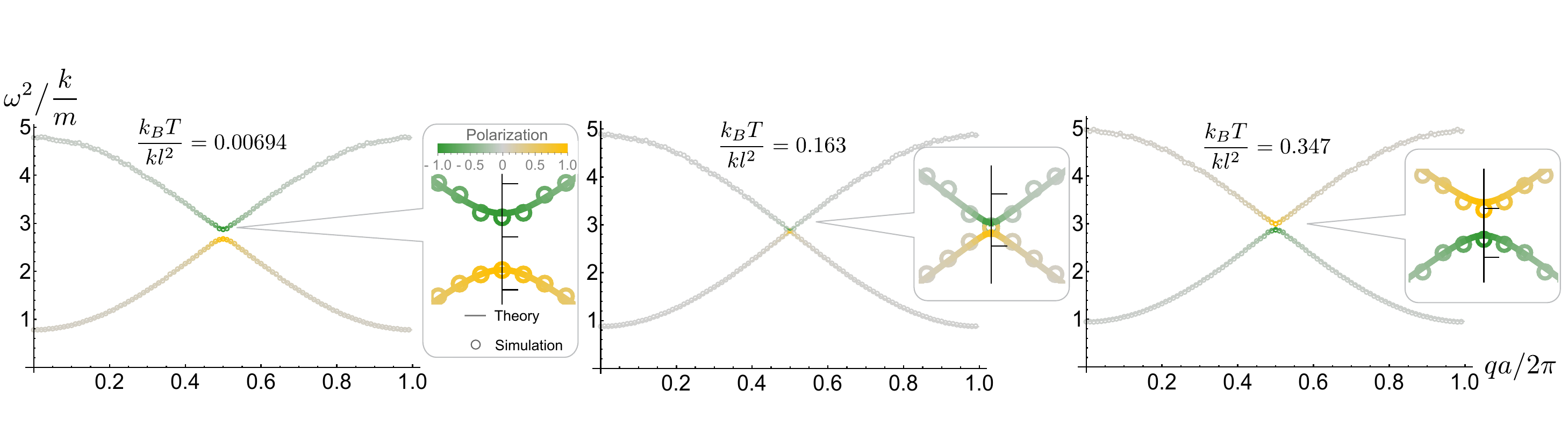}
    \caption{Band structure for 1D chain with vertical pinning. The spring constants are chosen as $g_A/k=6/9$, $g_B/k=8/9$, and $g/k=10/9$.}
    \label{fig:si_1dsshpinband}
\end{figure}

Our results from molecular dynamics simulation (Fig. \ref{fig:si_1dsshpinband}) confirm our theory which predict the band gap closing and topological transition in this 1D chain with staggered  pinning. The simulation uses the vertical pinning  chain shown in Fig. \ref{fig:si_1dsshpin} and periodic boundary conditions. The band structure is constructed from the measurement of the momentum space equal-time correlation function $\langle uu \rangle$ in the simulation (More details about the simulation are discussed in Sec. \ref{sec:level4}). We choose the harmonic pinning potential $g_A$ to be smaller than $g_B$. Since $g_{A,\text{eff}}$ increases monotonically with $T$ by Eq. \ref{eq:si_1dsshpingeff}, after some $T_c$, we will have $g_{A,\text{eff}}>g_B$ and the system topology will change. The simulation results show that the band gap closes at $k_BT_c/kl^2 \approx 0.163$ and reopens as temperature further increases.  

The polarization of each band flips sign after band reopening. The polarization is calculated as the expectation of Pauli matrix $\sigma_z$ for each eigenmode $v$ through
\begin{equation}
	\begin{aligned}
		[\sigma_z] &= v^{\dagger} \sigma_z v\\
		&=|v_A|^2-|v_B|^2
	\end{aligned}
\end{equation}
meaning that below $T_c$, the modes on the upper band are weighted more on site B and the lower band modes are more on site A. When $T > T_c$, the upper band modes have a larger site A component and the lower band modes have a larger site B component.

The simulation measurement also agrees well with the theoretical prediction of the band structure at each temperature. The theoretical prediction is constructed using $g_{A,\text{eff}}(T)$ from Eq. \ref{eq:si_1dsshpingeff}. We write the effective dynamic matrix at temperature $T$ as 
\begin{equation}
	D_{\text{eff}}(T)=
	\begin{pmatrix}
		g_{A,\text{eff}}(T)+2k & -k(1+e^{-iqa})\\
		-k(1+e^{iqa}) & g_B+2k
	\end{pmatrix}
\end{equation}

\begin{figure}[h]
    \centering
    \includegraphics[width=0.55\linewidth]{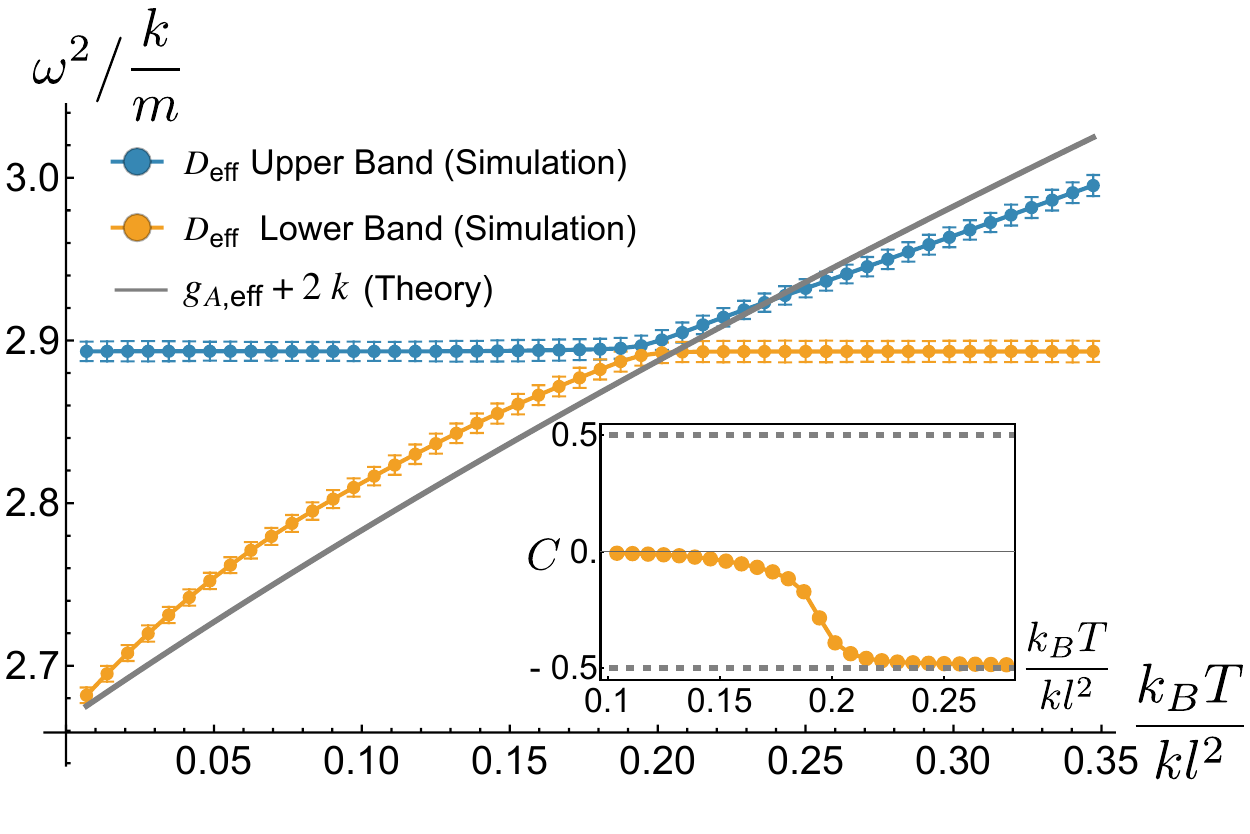}
    \caption{Band gap and zak phase evolution with $k_BT$ for 1D chain with staggered pinning.}
    \label{fig:si_1dsshpinbandgap}
\end{figure}

Fig. \ref{fig:si_1dsshpinbandgap} shows the simulation measurement of the band gap at $q = \pi/a$ across the $k_BT/kl^2$ in the range $0.007$ to $0.347$ and compares it with $g_{A,\text{eff}}(T)+2k$ from Eq. \ref{eq:si_1dsshpingeff}. Our theory can predict the value of $T_c$ that matches the simulation result within the statistical error. The theory line also gives a good prediction of the edge of the band gap at each temperature. 

The change of Zak phase measured in simulation agrees with our theory as well. The inset of Fig. \ref{fig:si_1dsshpinbandgap} computes the Zak phase of the lower band from simulation. Near $T_c$, the Zak phase ($\phi/2\pi$) changes from $0$ to $-0.5$ as temperature increases. The result agrees with the theory in Eq. \ref{eq:si_1dzakphase} indicating the change of system topology after $T_c$.

\subsubsection{1D Chain with Staggered Pinning Potentials Boundary Modes}\label{sec:sshchainedgemode}
\begin{figure}[h]
    \centering
    \includegraphics[width=0.55\linewidth]{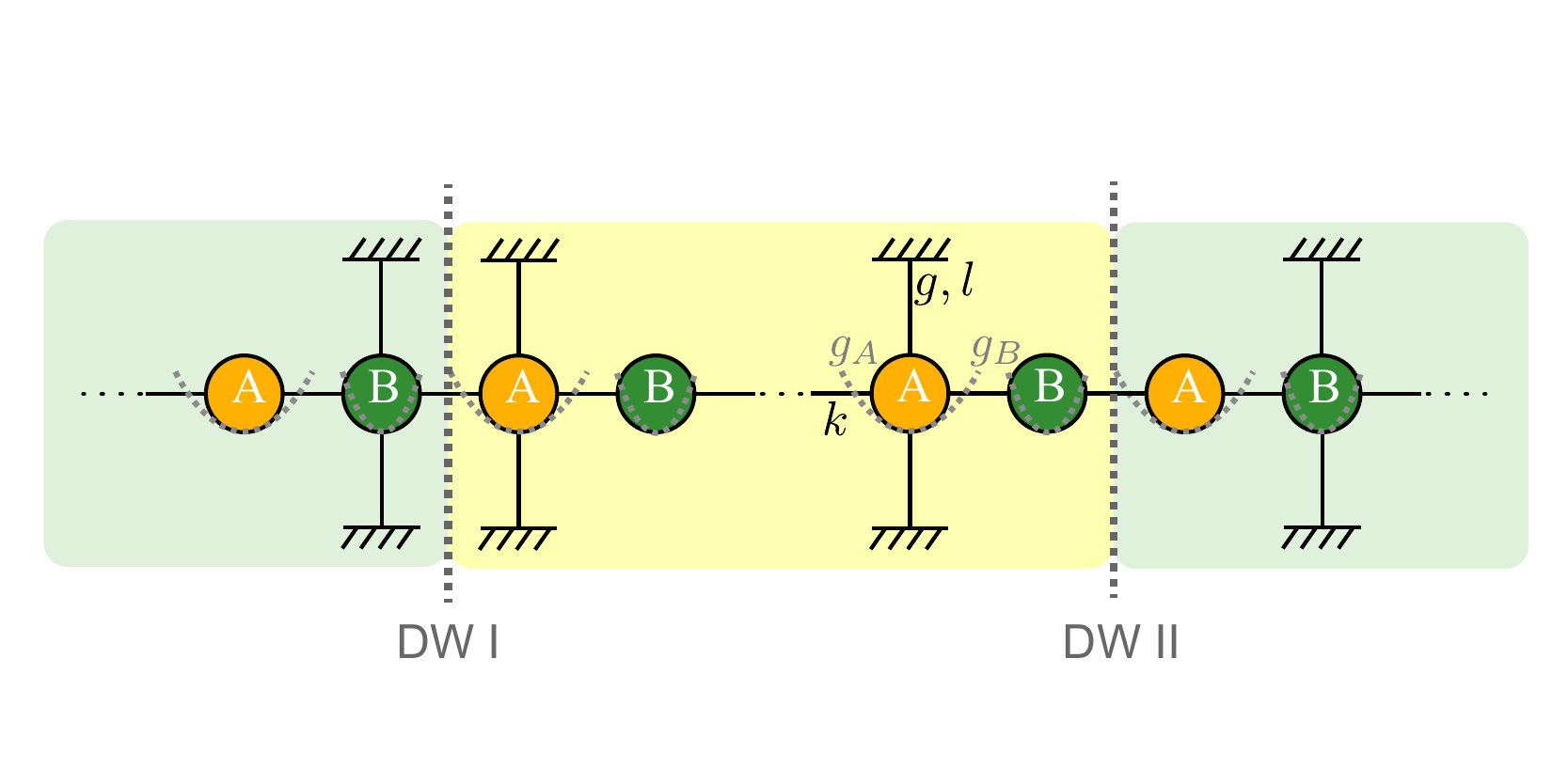}
    \caption{1D chain with staggered pinning with two domain walls.}
    \label{fig:si_1dsshdw}
\end{figure}

As a critical application of topological states, we make use of this 1D chain model to realize temperature-induced topological boundary modes. We connect two systems with distinct topology induced by thermal fluctuation. As a result, topologically protected boundary modes are observed on the domain walls when $T>T_c$. The way to set up the systems is shown in Fig. \ref{fig:si_1dsshdw}. We start from a diatomic 1D chain with local harmonic pinning $g_A$ and $g_B$. The mass of site A and site B is identical. They are connected by the springs with stiffness $k$ and have periodic boundary conditions. Then, in the yellow domain, we add vertical pinning springs to site A and in the green domain, we add vertical springs to site B.

\begin{figure}[h]
    \centering
    \includegraphics[width=0.67\linewidth]{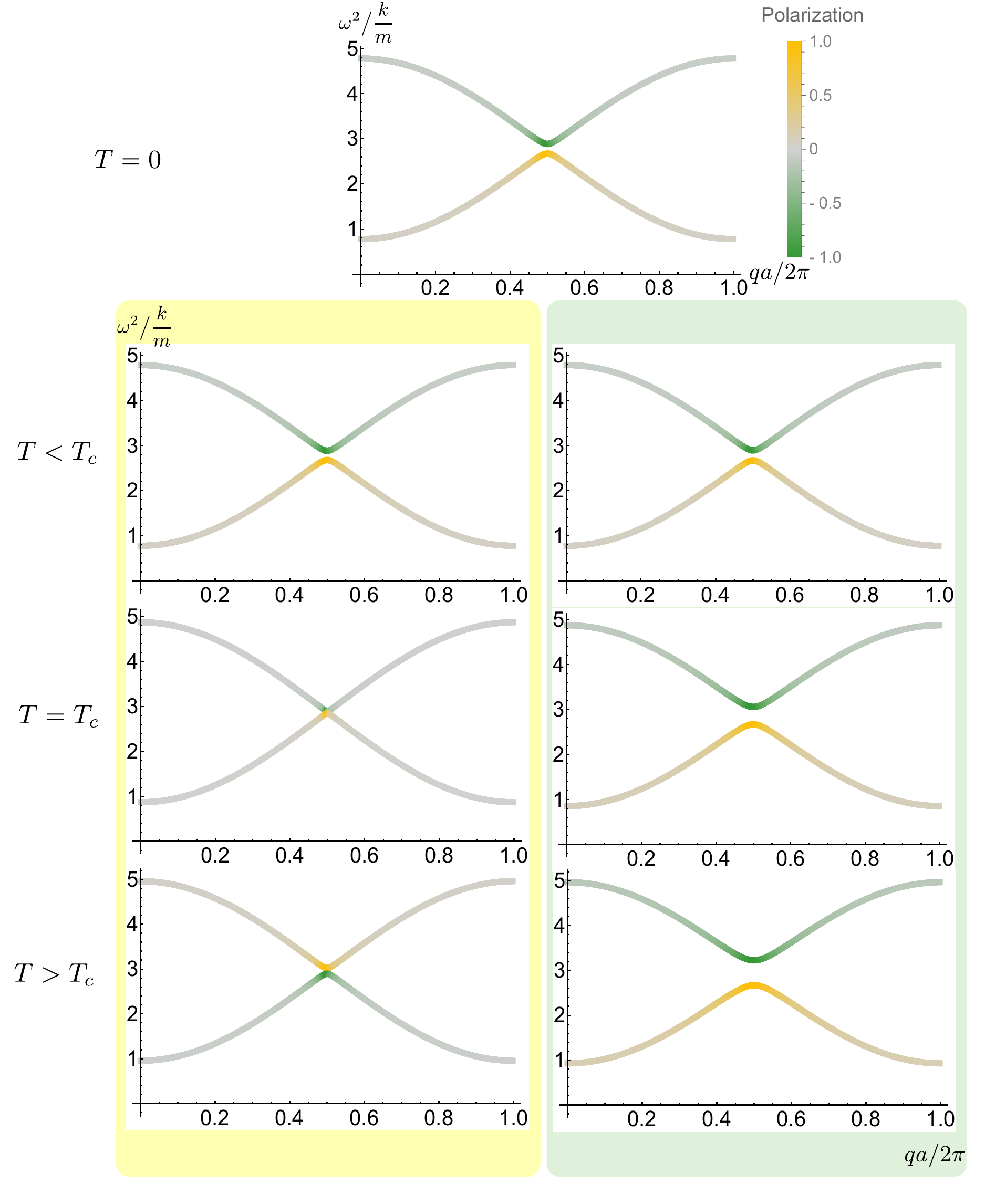}
    \caption{Theoretical bulk band structure of the two domains at $T<T_c$, $T=T_c$ and $T>T_c$}
    \label{fig:si_1dsshdwband}
\end{figure}

We choose $g_A < g_B$. As illustrated in Fig. \ref{fig:si_1dsshdwband}, at $T=0$, the vertical springs do not provide any correction to the effective stiffness of site A or B and the whole system is periodic with a band gap of size $g_B-g_A$. When $T > 0$, in the yellow domain, the vertical springs on site A make $g_{A,\text{eff}}(T)$ larger while $g_B$ stays the same according to the results discussed in Sec. \ref{sec:si_sshpinband}. In the bulk of the yellow domain, the band gap closes at $T_c$ and reopens with a different topology as temperature increases. However, in the green domain, the vertical springs on site B make $g_{B,\text{eff}}(T)$ increase with temperature. This leads to a larger band gap, and the topology does not change.

As a result, when $T$ is finite but $T < T_c$, the yellow and green domains have the same topology, so there is no boundary mode in the band gap. When $T > T_c$ and the topology of the yellow domain changes, the yellow and green domains have distinct topology, and localized boundary modes are expected in the band gap \cite{Su_Schrieffer_Heeger_1979}. (Since the band gap of the yellow domain is smaller and it stays inside the gap of the green domain, the band gap of the whole system is always the same as the band gap of the yellow domain). 

\begin{figure}[h]
    \centering
    \includegraphics[width=0.67\linewidth]{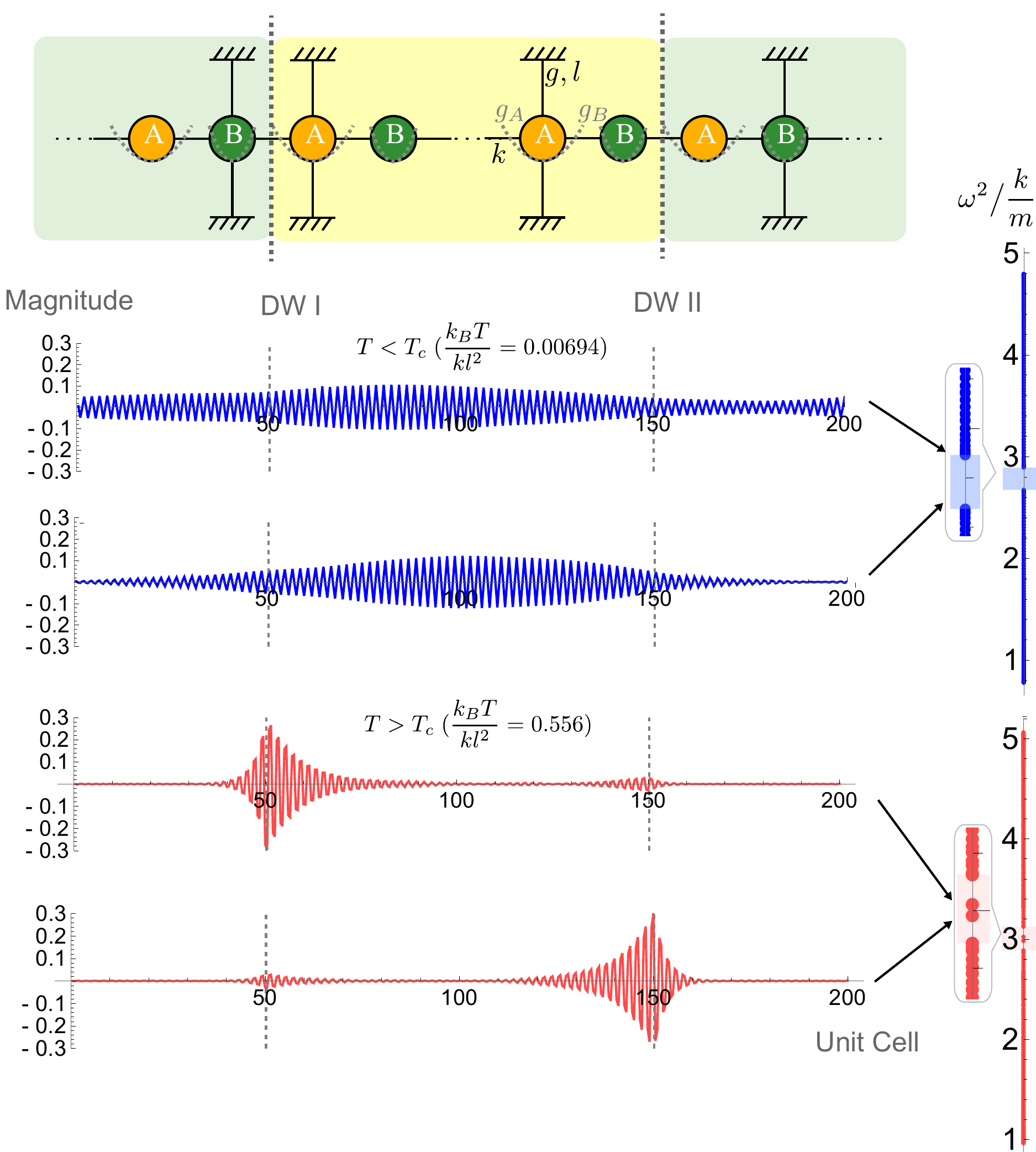}
    \caption{Eigen-energy and modes of two-domained 1D chain with staggered pinning. ($g_A/k=6/9$, $g_B/k=8/9$, $g/k=10/9$)}
    \label{fig:si_1dsshedgemode}
\end{figure}

Fig. \ref{fig:si_1dsshedgemode} shows the eigen-energy (down right, the shaded area highlights the band gap in this simulation measurement) and eigenmodes (down left) measured from MD simulation at $T<T_c$ and $T>T_c$. The results are computed by the $D_{\text{eff}}$ measured from the equal-time correlation $\langle uu \rangle$. Since we do not have the translation symmetry in this case,   $\langle uu \rangle$ is measured in real space. When $T>T_c$ (down red), there are two modes in the middle of the band gap, and those two modes are localized on the two domain walls. When $T<T_c$, there is no mode in the band gap, and no mode is localized.

For a clearer signal of the boundary modes at $T>T_c$, we measure the absorption power of these modes in MD simulation. We drive the system using an external force $f$ that has the shape of a localized boundary mode $u$ in Fig.  \ref{fig:si_1dsshedgemode} (down red). The force $f$ oscillates at frequency $\omega$ and takes the form

\begin{equation}
	f(t) = ue^{-(t-\mathcal{T}/2)^2/(2(\mathcal{T}/10)^2)}\sin{(\omega t)}
\end{equation} 
where $\mathcal{T}$ is the total simulation time.
The average absorption power is calculated by 
\begin{equation}
	\bar{P} = \frac{1}{\mathcal{T}}\sum_{t=0}^{\mathcal{T}} f(t) \cdot v
\end{equation}
and $v$ is the velocity of the lattice sites.

\begin{figure}[h]
    \centering
    \includegraphics[width=0.95\linewidth]{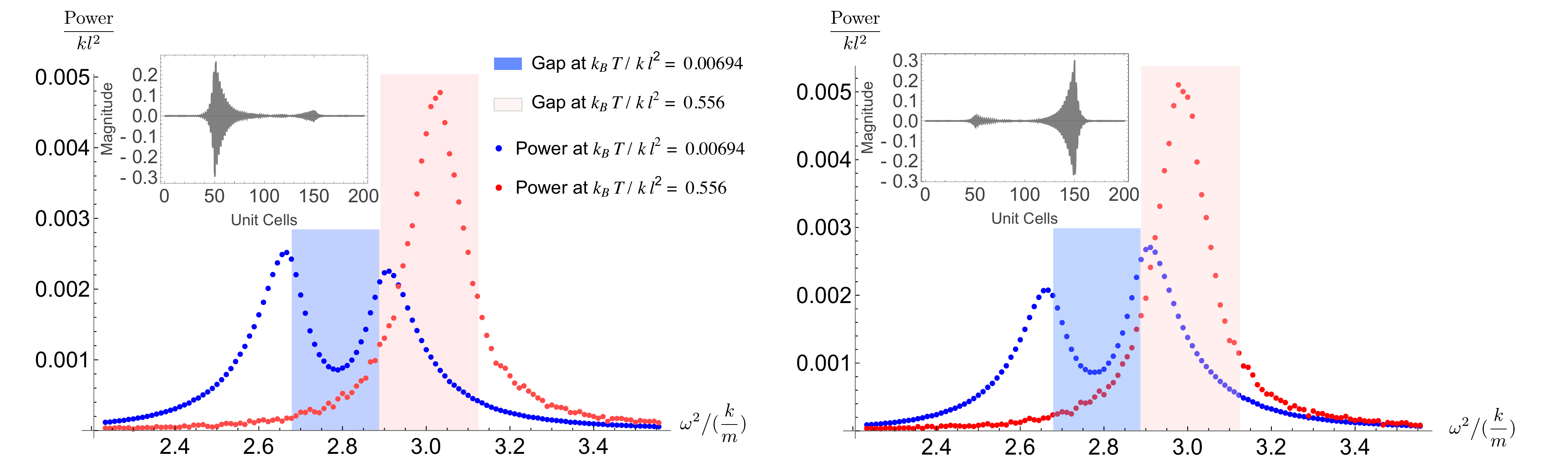}
    \caption{Absorption power of boundary at $T<T_c$ and $T>T_c$ across a range of driving force frequency. }
    \label{fig:si_1dsshabsorp}
\end{figure}

The external force scans a range of $\omega$ near the band gap frequency, and the absorption power is measured at $T<T_c$ and $T>T_c$. The absorption power of the two boundary modes is shown in Fig. \ref{fig:si_1dsshabsorp}. The inset is the mode shape $u$ used in the external driving force $f$. At $T>T_c$, there is a strong absorption peak at $\omega$ corresponding to the middle of the band gap, indicating strong resonance of the mode. When $T<T_c$, this absorption peak is absent in the band gap. Hence, we can conclude that there exist temperature-induced boundary modes in this system.

\subsection{Lattice Model 2: Honeycomb Lattice with Vertical Springs}
\subsubsection{Honeycomb Lattice Band Gap Closing and Topological Transition}
\begin{figure}[h]
    \centering
    \includegraphics[width=0.8\linewidth]{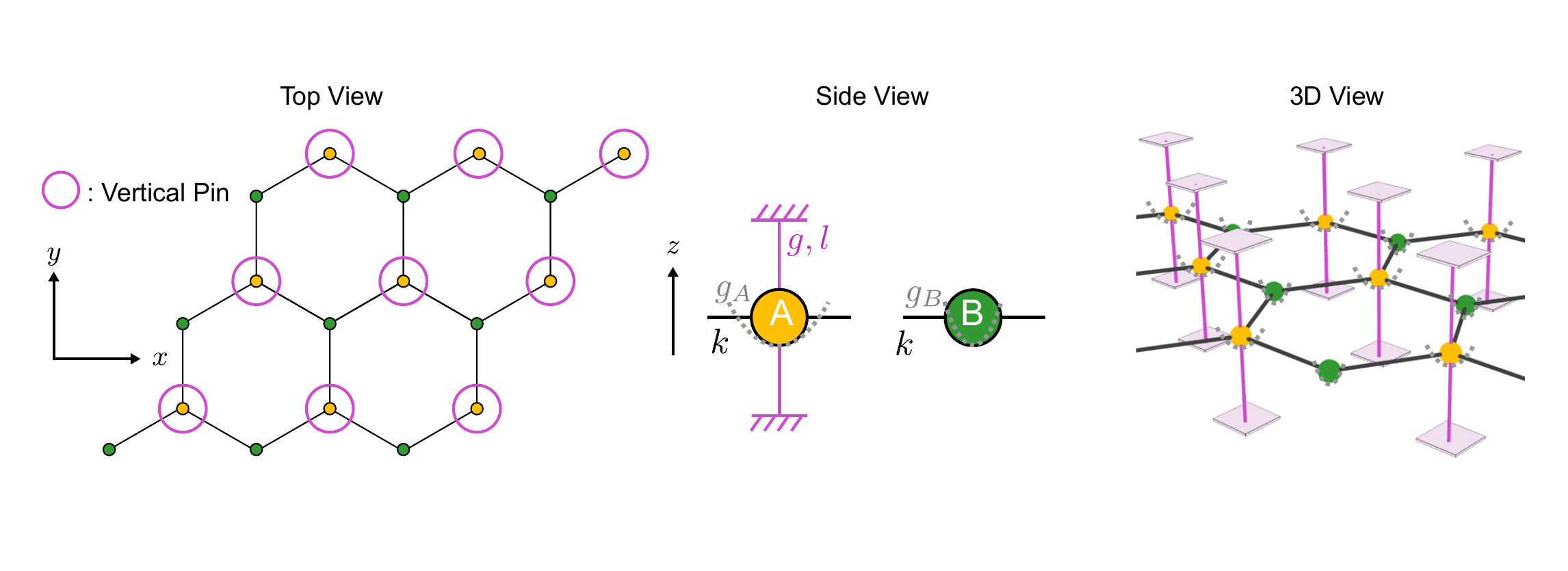}
    \caption{View from three perspectives of honeycomb lattice with harmonic potential and vertical pinning}
    \label{fig:si_honeycombpin}
\end{figure}

 To include anharmonic potential in honeycomb lattice, we add a pair of vertical springs to site A that are perpendicular to the plane of the honeycomb lattice (Fig. \ref{fig:si_honeycombpin}). Using the theory for the vertical pinning springs in 2D (Sec. \ref{sec:2d vertical theory}), the effective stiffness of site A can be written as 
\begin{equation}
g_{A,\text{eff}}(T) +\frac{3}{2}k =\frac{2g\cdot k_BT}{(g_A+\frac{3}{2}k)l^2}\left(\frac{\sqrt{\frac{1}{\beta s}}e^{-\beta s}}{\sqrt{\pi}\,\text{erfc}(\sqrt{\beta s})}-1 \right)^{-1}
\label{eq:si_honeycombkeff}
\end{equation}
with $s = \frac{(g_A+\frac{3}{2}k)^2l^2}{4g}$. To the leading order in $T$,
\begin{equation}
    g_{A,\text{eff}} \approx g_A+k_BT\cdot \frac{4g}{(g_A+\frac{3}{2}k)l^2}
\end{equation}
by Eq. \ref{eq:si_2d_keff_approx}.
We take $g_0 = g_A+\frac{3}{2}k$ based on $D(K)v_3 = (g_A+\frac{3}{2}k)v_3$.
Since the eigenvectors at the K point for the two bands in the middle are $v_2 = \{0,0,-i,1\}/\sqrt{2}$ and $v_3 = \{i,1,0,0\}/\sqrt{2}$. The motion of lattice sites A and B also decouples. When $T>0$, the eigenvalues of the middle two bands at the K point can be estimated by $g_{A,\text{eff}}(T)+\frac{3}{2}k$ and $g_B+\frac{3}{2}k$, and we can write the effective dynamical matrix of the system at $T$ as

\begin{equation}
D_{\text{eff}}(\boldsymbol{q})=
\begin{pmatrix}
	(g_{A,\text{eff}}(T)+\frac{3}{2}k) \boldsymbol{1} & -k \boldsymbol{K(q)} \\
	-k \boldsymbol{K^{\dagger}(q)} & (g_B+\frac{3}{2}k) \boldsymbol{1} 
\end{pmatrix}
\end{equation}
with the off-diagonal block being the same form as the one in the zero temperature limit (Eq. \ref{si_honeycombkmatrix}).

\begin{figure}[h]
    \centering
    \includegraphics[width=0.55\linewidth]{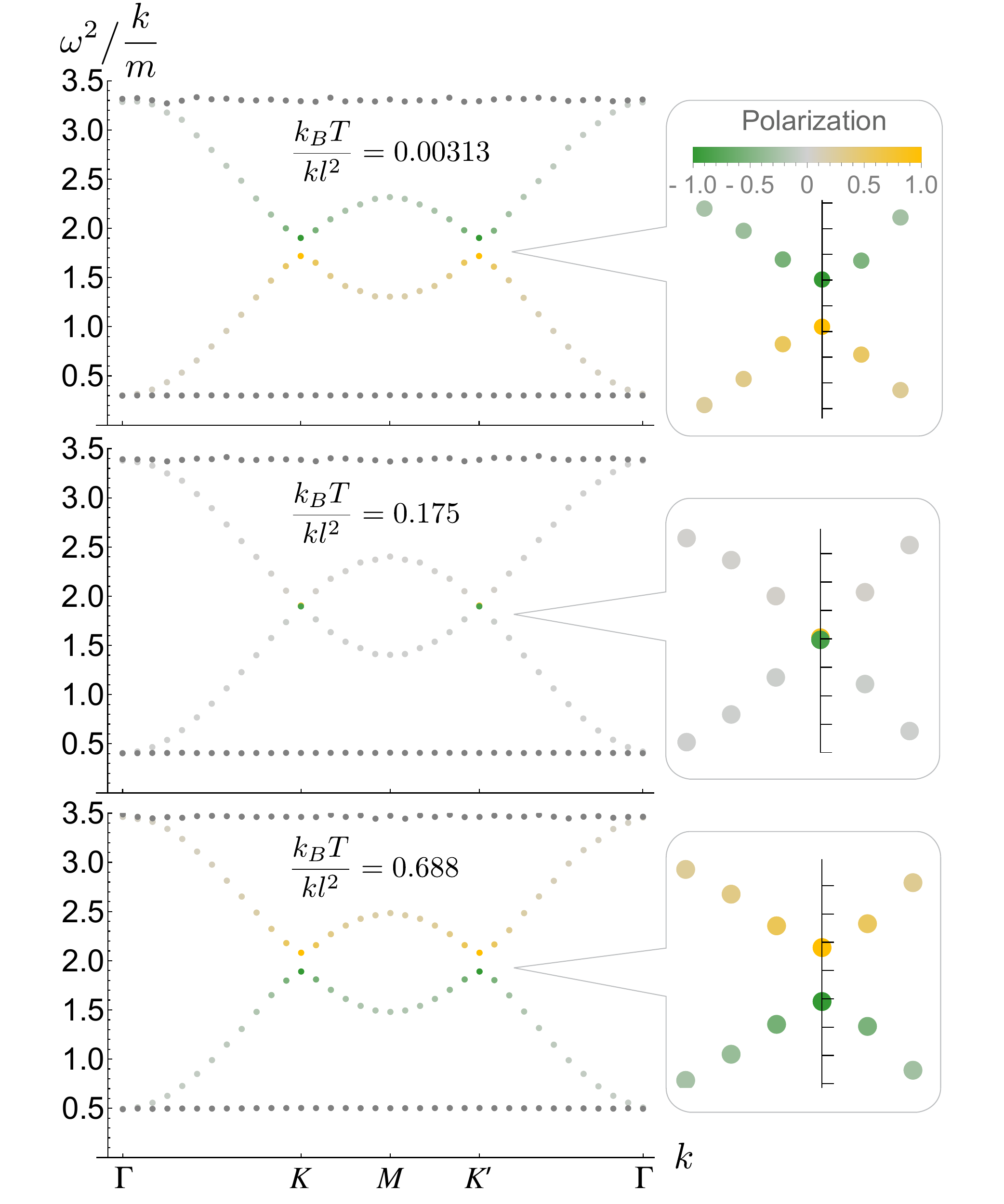}
    \caption{Band structure for honeycomb lattice with vertical pinning. ($g_A/k=4/9$, $g_B/k=8/9$, $g/k=1/2$)}
    \label{fig:si_honeycombpinband}
\end{figure}

Fig. \ref{fig:si_honeycombpinband} shows the band structure of the honeycomb lattice with vertical pinning springs measured from the equal-time correlation function in MD simulation. The results confirm our theoretical prediction that the band gap at the K point closes at some $T_c$ and reopens as temperature increases and $g_{A,\text{eff}}(T)$ gets larger. The polarization is calculated using $(|u_{A,x}|^2+|u_{A,y}|^2)-(|u_{B,x}|^2+|u_{B,y}|^2)$ from each eigenmode. We call the four bands Band 1,2,3 and 4 from top to bottom. At $k_BT/kl^2=0.00313\,(T<T_c)$, the modes in Band 2 have larger components on site B while the modes in Band 3 have larger components on site A. When $k_BT/kl^2=0.688\,(T>T_c)$, the polarization flips signs with larger site A components in Band 2 modes and larger site B components in Band 3 modes. 

\begin{figure}[h]
    \centering
    \includegraphics[width=0.55\linewidth]{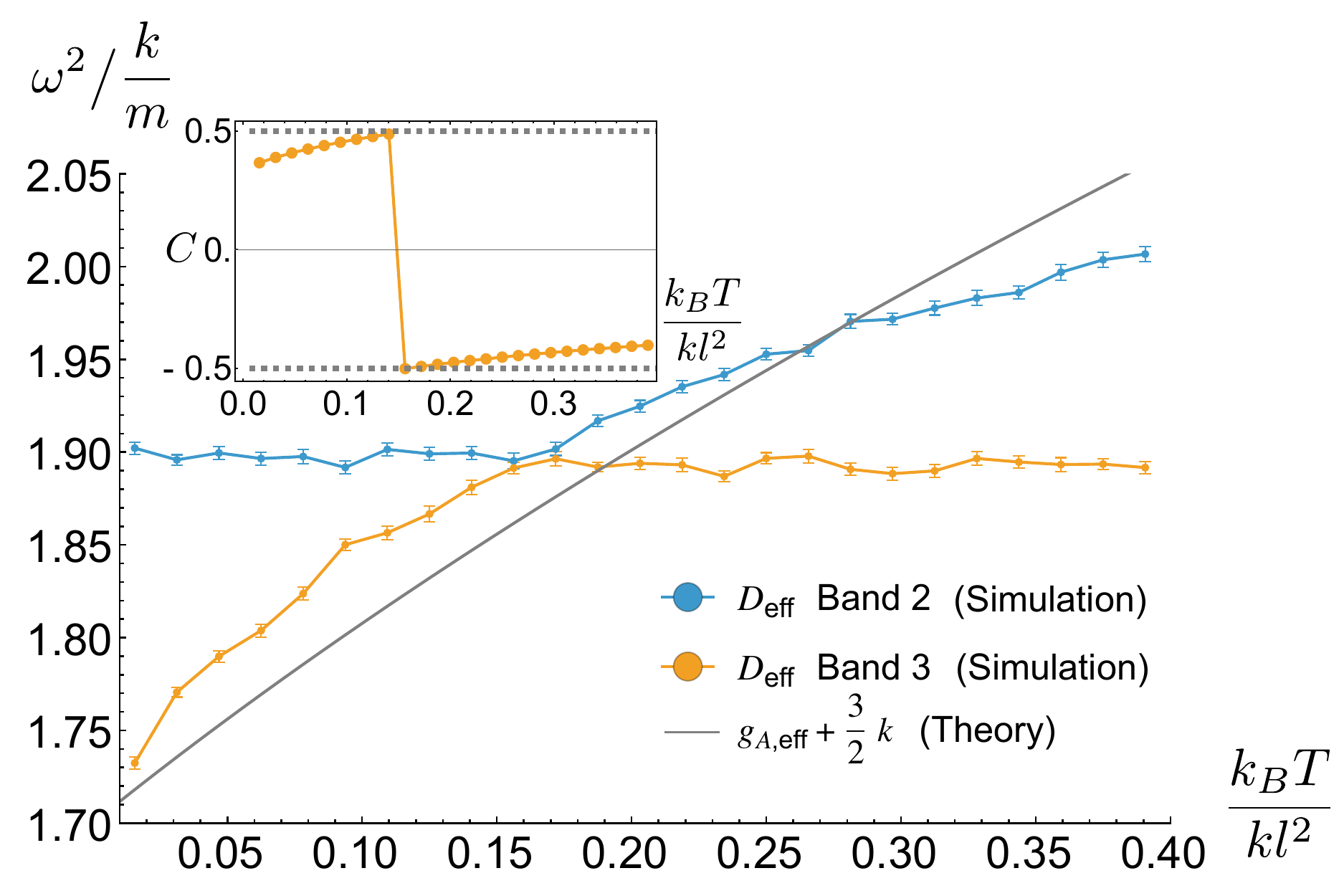}
    \caption{Band gap and chern number for honeycomb lattice with vertical pinning as a function of temperature.}
    \label{fig:si_honeycombbandgap}
\end{figure}

 Furthermore, based on Fig. \ref{fig:si_honeycombbandgap} which measures the upper and lower ends of the band gap across the temperature in the range of $k_BT/kl^2$ from $0.016$ to $0.391$, the rate of the change of the band gap as a function of temperature can be predicted by the theoretical equation Eq. \ref{eq:si_honeycombkeff}. The measurement of the Berry phase (Fig. \ref{fig:si_honeycombbandgap} inset) shows this topological index changes sign at $T_c$ which agrees with Eq. \ref{eq:si_honeycombberryphase} indicating the change of system topology.

\subsubsection{Honeycomb Lattice Boundary Modes}

\begin{figure}[h]
    \centering
    \includegraphics[width=0.65\linewidth]{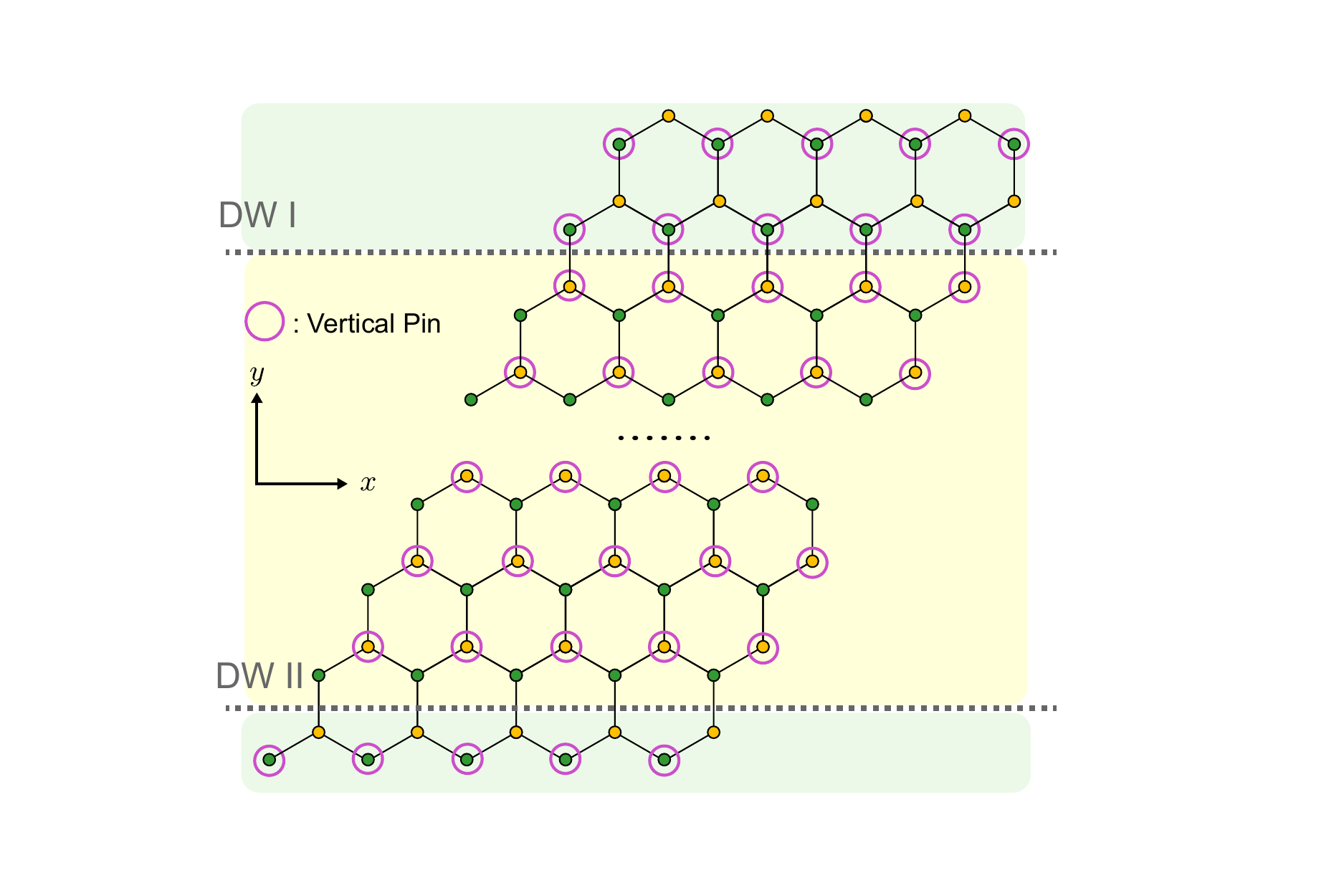}
    \caption{Vertical pinning honeycomb lattice with two domain walls}
    \label{fig:si_honeycombdw}
\end{figure}

We also make use of the temperature-induced topology to construct topologically protected boundary modes in honeycomb lattice. We start from a honeycomb lattice with identical masses and springs. Lattice site A is given a harmonic local pinning $g_A$, and site B has a harmonic local pinning $g_B$. The lattice is periodic in both the $x$ and $y$ directions. Then, as shown in Fig. \ref{fig:si_honeycombdw}, in the yellow domain, we add vertical pinning springs that are perpendicular to the $x-y$ plane to site A (yellow site). In the green domain, vertical pinning springs are added to site B (green site).

When we consider the effect of temperature on the band structure in the two domains, their behavior is similar to what is introduced in Sec. \ref{sec:sshchainedgemode} for the 1D chain. 

We choose $g_A < g_B$. When $T = 0$, the whole system is periodic with a band gap $g_B-g_A$ at the K point. When $T > 0$ but $T < T_c$, the band gap in the yellow domain gets smaller as $g_{A,\text{eff}}(T)$ becomes larger, and the band gap in the green domain gets larger due to a larger $g_{B,\text{eff}}(T)$. However, the temperature is not large enough to change the topology in the yellow domain, so the two domains have the same topology. As a result, there should be no boundary modes. When $T > T_c$, the band gap of the yellow domain closes and reopens, and the topology of the yellow domain changes. Hence, the topology of the yellow and green domains becomes distinct, and there should be boundary modes that appear in the middle of the whole system band gap \cite{Ma_Sun_Gonella_2019}. (The band gap of the yellow domain is always smaller than the gap of the green domain, and it always stays inside the gap of the green domain. So, the location of the whole system band gap is the same as the gap location of the yellow domain.) 

\begin{figure}[h]
    \centering
    \includegraphics[width=0.75\linewidth]{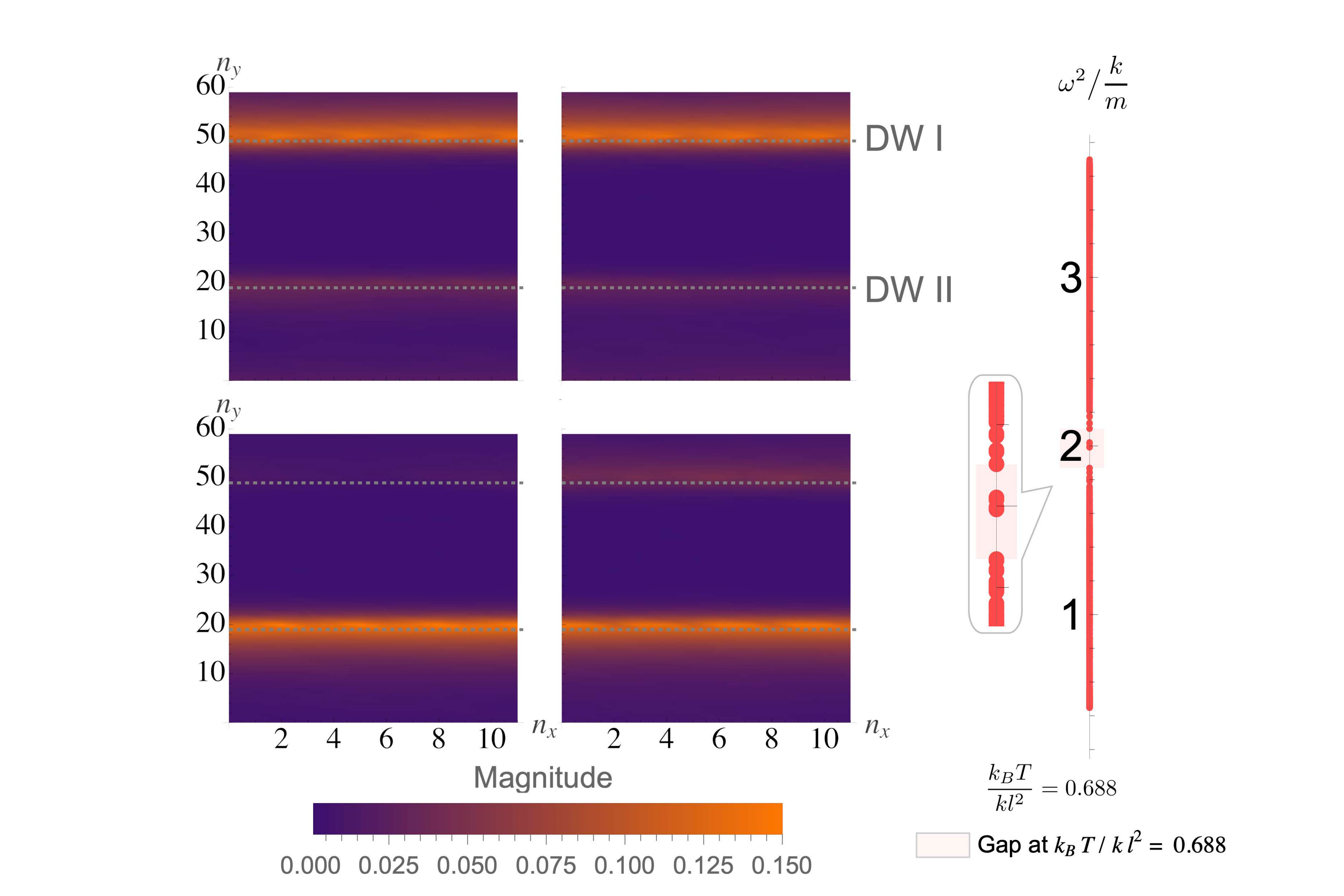}
    \caption{Vertical pinning honeycomb lattice boundary modes at $T>T_c$ ($g_A/k=4/9$, $g_B/k=8/9$, $g/k=1/2$)}
    \label{fig:si_honeycombedgemode1}
\end{figure}

Fig. \ref{fig:si_honeycombedgemode1} shows the measurement of the eigen-energy and boundary modes from MD simulation when $T>T_c$. The results are calculated from $D_{\text{eff}}$ measured on the real-space correlation function. As a result, all the boundary modes are measured in real space. There are four boundary modes in the middle of the band gap (Fig. \ref{fig:si_honeycombedgemode1}  Right). The shaded area marks the band gap in this measurement. The magnitude of those four modes is plotted in Fig. \ref{fig:si_honeycombedgemode1} Left as four separate panels. For each mode, we calculate $\sqrt{u_{A,x}^2+u_{A,y}^2+u_{B,x}^2+u_{B,y}^2}$ and put the color corresponding to this magnitude at the center of each unit cell in real space. It can be observed that the four boundary modes are localized on the two domain walls.

\begin{figure}[h]
    \centering
    \includegraphics[width=0.75\linewidth]{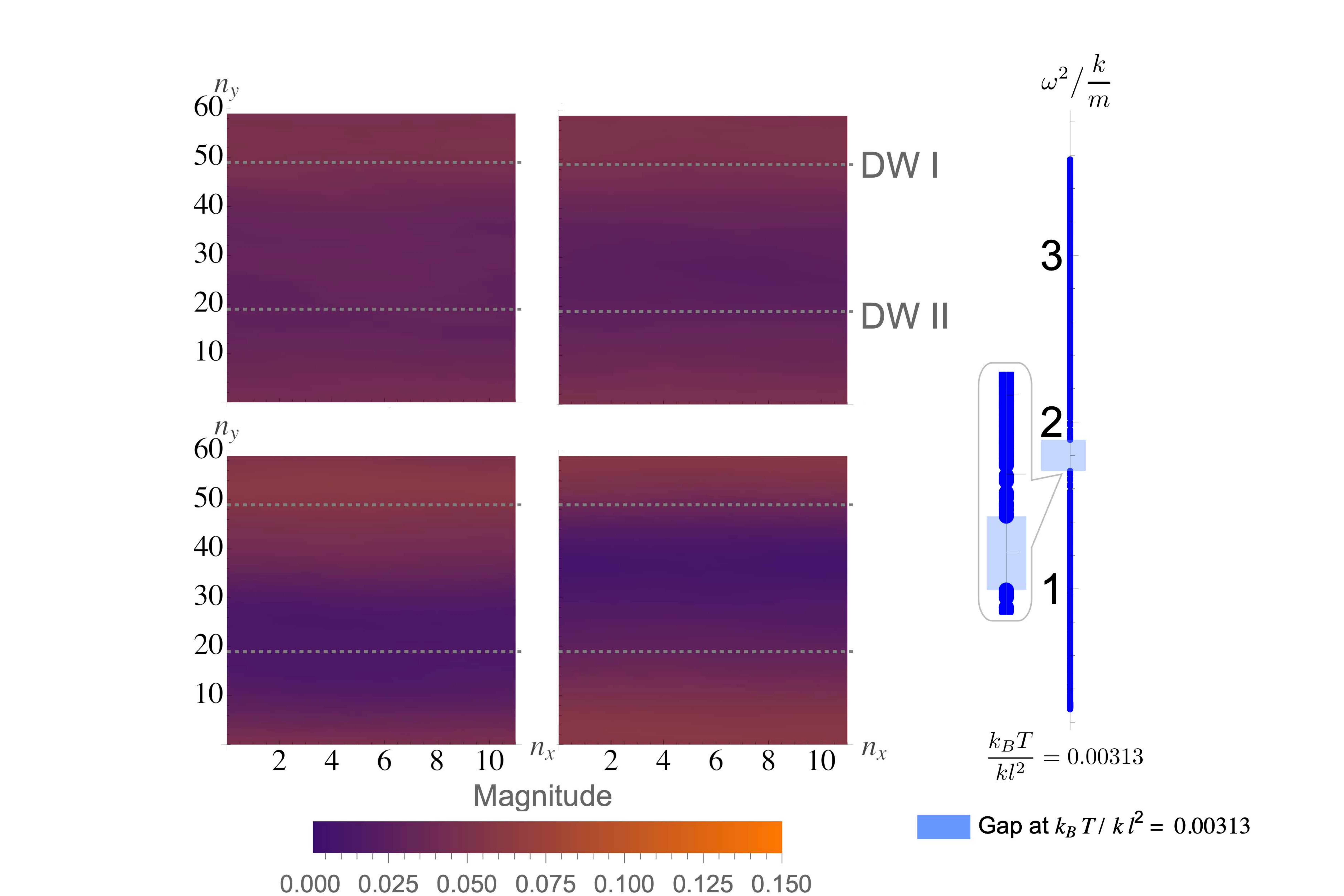}
    \caption{Vertical pinning honeycomb lattice boundary modes at $T<T_c$ ($g_A/k=4/9$, $g_B/k=8/9$, $g/k=1/2$)}
    \label{fig:si_honeycombedgemode2}
\end{figure}

Fig. \ref{fig:si_honeycombedgemode2} measures the eigenenergy and modes of the same system at $T<T_c$. There are no modes in the band gap. The left four panels, which plot the magnitude of the four modes in Fig. \ref{fig:si_honeycombedgemode1} indicate these modes are no longer localized. (Fig. \ref{fig:si_honeycombedgemode2} and Fig. \ref{fig:si_honeycombedgemode1} have the same system size, so we measured the same number of eigenmodes in both cases. We order these modes according to their eigen-energy. Fig. \ref{fig:si_honeycombedgemode2} and Fig. \ref{fig:si_honeycombedgemode1} are modes number 1439, 1440, 1441 and 1442 in our $n_x \times n_y = 12 \times 60$ system. In Fig. \ref{fig:si_honeycombedgemode2} we still plot modes number 1439, 1440, 1441 and 1442, but they are in the bulk band in this case.)

\section{Molecular Dynamics Simulation}\label{sec:level4}
\subsection{Simulation Method}
\subsubsection{Equation of Motion}
The equation of motion we used to simulate thermal fluctuation is Langevin equation with a Gaussian white noise damping term \cite{Uhlenbeck_Ornstein_1930}.
\begin{equation}
	\frac{d^2x}{dt^2}=-\frac{1}{m}\nabla U(x)-\frac{\gamma}{m}\frac{dx}{dt}+\frac{1}{m}\sqrt{2k_B T \gamma}R(t)
\end{equation}
$U(x)$ is the spring potential. $\gamma$ is the damping coefficient. $R(t)$ is a continuous-time Gaussian process with mean zero and the correlation function $\langle R(t)R(t') \rangle = \delta(t-t')$ so that the fluctuation-dissipation theorem is satisfied.

We discretize the differential equation, and the equation becomes
\begin{equation}
    m\frac{d^2 x_n}{d t_n^2} = -\nabla U(x_n) -\gamma\frac{dx_n}{d t_n} + \sqrt{2k_B T \gamma/dt} R_n. 
\end{equation}
The random force term becomes $\sqrt{2k_B T \gamma/dt} R_n$ where $R_nR_n' = \delta_{n,n'}$. One way to see this 
is to consider that the delta function $\delta(t-t')$ has the unit of $1/t$. When we discretize the time, $R_n$ is unitless. We have to multiply a factor $\sqrt{1/dt}$ to keep the unit consistent. In our convention, $\gamma$ only depends on the fluid viscosity and the particle geometry. It doesn't depend on the particle mass. 
\subsubsection{Numerical Integration}

The numerical integration is carried by the following scheme using the Gronbech-Jensen and Farago method \cite{Gronbech-Jensen_Farago_2013}.
\begin{equation}
	\begin{aligned}
		u_{k+1}&=u_k+bdt\left(v_k+\frac{dt}{2}\left(\frac{F_k}{m}+\frac{f_k}{m}\right)\right)\\
		v_{k+1}&=av_k+\frac{dt}{2}\left(a\frac{F_k}{m}+\frac{F_{k+1}}{m}\right)+b\frac{f_k}{m} dt
	\end{aligned}
\end{equation}
with $a$ and $b$ defined as
\begin{equation}
	\begin{aligned}
		a&=\frac{1-\frac{\gamma}{m}\frac{dt}{2}}{1+\frac{\gamma}{m}\frac{dt}{2}}\\
		b&=\frac{1}{1+\frac{\gamma}{m}\frac{dt}{2}}
	\end{aligned}
\end{equation}
$F_k$ is the spring force and $f_k$ represent the random force defined as 
\begin{equation}
	f_k=\sqrt{\frac{2k_BT\gamma}{m^2L^2dt}}N_{k}
\end{equation} 
$N_k$ is a random number sampled from a normal distribution with zero mean and unitary standard deviation. $L$ is a length scale we choose within each model to normalize the displacement $x$.
\subsection{Simulation Parameters}
The simulation parameters used in this work can be found in TABLE \ref{tab:si_sim}. We always use integration step size $\Delta t = 0.01$ and drag coefficient $\gamma/m = 0.1$. The drag coefficient does not significantly change the results as long as it is a small number to keep the system in underdamped condition. 

The equilibration time in TABLE \ref{tab:si_sim} is the number of steps we wait for the system to reach thermal equilibrium before we compute the equal-time correlation. If this number is 1, we use the data through the entire simulation as the simulation time is long enough and the time to reach thermal equilibrium is negligible. The sample interval is the number of steps in time between sampled data in the calculation of the equal-time correlation. If this number is 1, the whole dataset is used.  

\begin{table}[t]
\caption{\label{tab:si_sim}Simulation parameters in three lattice models}
\begin{tblr}{
  colspec = {X[1.5,l] X[0.7,c] X[0.7,c] X[0.7,c] X[0.7,c] X[0.7,c]},
  hline{1,2,Z} = {0.8pt},
}
\textbf{Simulation} & \textbf{Figure} & \textbf{System Size} $\mathbf{N}$& \textbf{Integration Steps} $\mathbf{T}$ & \textbf{Equilibration Time}& \textbf{Sample Interval}\\
Vertical Pinning 1D Chain Band Structure& Fig. \ref{fig:si_1dsshpinband} & 100 &$1\times 10^7 \times 10$ Parallel Processes & 1 & 100\\
Vertical Pinning 1D Chain Band Gap&Fig. \ref{fig:si_1dsshpinbandgap} & 100 &$7.5\times 10^6 \times 35$ Parallel Processes & 1 & 100\\
Vertical Pinning 1D Chain Boundary Modes & Fig. \ref{fig:si_1dsshedgemode} & 200 &$1\times 10^8 \times 10$ Parallel Processes & 1 & 10 \\
Vertical Pinning 1D Chain Boundary Modes Absorption& Fig. \ref{fig:si_1dsshabsorp} & 200 &$5\times 10^6 \times 10$ Parallel Processes & 1 & 1 \\
Vertical Pinning Honeycomb Band Structure& Fig. \ref{fig:si_honeycombpinband} & $36 \times 36$ &$2.5\times 10^6 \times 35$ Parallel Processes & $5\times 10^4$ & 10\\
Vertical Pinning Honeycomb Band Gap& Fig. \ref{fig:si_honeycombbandgap}& $12 \times 12$ &$3.75\times 10^6 \times 35$ Parallel Processes & $5\times 10^4$ & 10\\
Vertical Pinning Honeycomb Boundary Modes& Fig. \ref{fig:si_honeycombedgemode1} and \ref{fig:si_honeycombedgemode2} & $12 \times 12$ &$5\times 10^7 \times 10$ Parallel Processes & $5\times 10^4$ & 10\\
Zigzag SSH Chain Band Structure & Fig. \ref{fig:si_zigzagband} and \ref{fig:si_zigzagmdwinding} & 200 &$1\times 10^7 \times 10$ Parallel Processes & 1& 100\\
Zigzag SSH Chain Boundary Modes & Fig. \ref{fig:si_zigzagedgemode} & 200 &$1\times 10^7 \times 10$ Parallel Processes & 1& 100\\
\end{tblr}
\end{table}

\subsection{Error Analysis}
To control the error from random sampling, we run $N$ simulations in parallel with the same initial condition and different random seeds. Each parallel event $k$ has $T$ simulation steps, and the correlation function is estimated from equal-time correlation by
\begin{equation}
    \langle u_iu_j\rangle_k=\frac{1}{T}\sum_{n=1}^{T}u_i(n)u_j(n)
\end{equation}
Then, we take the average over $N$ parallel events.
\begin{equation}
    \langle uu\rangle=\frac{1}{N}\sum_{k=1}^N\langle uu\rangle_k
\end{equation}
The effective dynamical matrix is calculated from the measurement of the correlation function through
\begin{equation}
	D_{\text{eff}}(T) = nk_BT\langle uu\rangle^{-1}
\end{equation}
The error in the eigenvalues $\langle uu\rangle$ can be estimated using matrix perturbation theory. Write $\langle uu\rangle$ as $M+\delta M$ where $M$ is the true value of the correlation. To the first order, if there is a perturbation $\delta M$ to $M$, the $i$-th eigenvalue $\lambda_i$ becomes 
\begin{equation}
    \begin{aligned}
        \lambda_i&=\lambda_{i,0}+ v_i^{\dagger}\delta Mv_i
    \end{aligned}
\end{equation}
with $\lambda_{i,0}=v_i^{\dagger}Mv_i$ being the unperturbed eigenvalue, and $v_i$ being the eigenvector of $M$ corresponding to $\lambda_{i,0}$. As an estimation, we use the corresponding eigenvector for $\langle uu\rangle$ as $v_i$. This only introduces additional error of second order.
Take the variance of $\lambda_i$.
\begin{equation}
    \begin{aligned}
        \text{Var}(\lambda_i)&=\text{Var}(v_i^{\dagger}\delta Mv_i)\\
        &=\text{Var}(\sum_{m,n}v_i^*(m)v_i(n)\delta M_{mn})
    \end{aligned}
\end{equation}
Then, the statistical error in $\lambda_i$ can be estimated by the error of the mean
\begin{equation}
	\sigma_{\lambda_i} = \frac{\text{Var}(\lambda_i)}{N}
\end{equation}
The error in $\lambda_i$ is propagated to $\omega_i^2$ with is the eigenvalue of $D_{\text{eff}}$ by
\begin{equation}
	\sigma_{\omega_i^2} = \frac{nk_BT}{\lambda_i^2}\sigma_{\lambda_i}
\end{equation}

\section{Diagrammatic Expansion Method for General Anharmonic Lattices at Finite Temperature}\label{sec:level5}
The previous methods estimate the effective stiffness of an anharmonic potential at the $K$ point (or $\pi/a$ point) using an isolated lattice site model. While the result is useful in predicting changes in system topology under thermal fluctuations, when thermal fluctuations are significant, there could be strong mixing among the modes near the $K$ point, which could lead to large deviations from the isolated lattice site model. Additionally, such a method can only model one specific type of system where the motion of its lattice sites decouples at some points in the momentum space. 

We introduce a method that can keep track of the system topology at different temperatures in a more rigorous way and can be applied to any anharmonic Hamiltonian. This method is based on the perturbation theory and diagrammatic expansion which was first used in the context of quantum field theory \cite{Dyson_1949}. It was then developed in anharmonic phononic systems with the use of phonon thermodynamic Green's functions \cite{Cowley_1963}, which is adopted by this paper as well. 
\subsection{Theoretical Framework}\label{sec:diagramtheory}
\subsubsection{Partition Function}
To study the system under thermal fluctuation, we compute the partition function by diagrammatic expansion. Using the canonical ensemble, the partition function of the system can be calculated by 
\begin{equation}
\begin{aligned}
		Z&=\int du\,e^{-\beta E}\\
		&=\int du\,e^{-\beta H'}\,e^{-\beta H_0}\\
		&=Z_0\langle e^{-\beta H'}\rangle_0
\end{aligned}
\label{eq:si_partitionfunction}
\end{equation}
Here, $\langle \, \cdot \, \rangle_0 = (\int du\,(\cdot)\,e^{-\beta H_0})/Z_0$ is the Gaussian expectation value. $Z_0=\int du\,e^{-\beta H_0}$. $H_0$ is the harmonic term and $H' = H_3+H_4+\dots$ is the higher order term in the Hamiltonian.

The partition function can be defined in real space and momentum space. In momentum space, we use the partition function 
\begin{equation}
	\begin{aligned}
		Z_0 &= \int du \; e^{-\beta H_0}\\
		&=\int (\Pi_q\; du(q)) \; e^{-\beta \sum_{q'} H_0(q')}\\
		&= \Pi_q\left(\int du(q) \; e^{-\beta H_0(q)}\right)
	\end{aligned}
\end{equation}

\subsubsection{Correlation Function}
At any $q$, the effective dynamical matrix
\begin{equation}
D_{\text{eff}}(q)=Nk_BT\langle u(q)u(-q)\rangle^{-1}
\end{equation}
where $N$ is the total number of unit cells.

The correlation function $\langle u(q)u(-q)\rangle$ in the canonical ensemble is defined as the following. For its $(\alpha,\beta)$-th entry
\begin{equation}
	\langle u_\alpha u_\beta\rangle = \frac{1}{Z} \int du \; u_\alpha u_\beta e^{-\beta H}
\end{equation}
We can compute this quantity by 
\begin{equation}
	\begin{aligned}
		\langle u_{\alpha}u_{\beta}\rangle\frac{Z}{Z_0} &= \frac{1}{Z_0}\int du \; u_{\alpha}u_{\beta} e^{-\beta H'}e^{-\beta H_0}\\
		&=\langle u_{\alpha}u_{\beta} e^{-\beta H'}\rangle _0
	\end{aligned}
\end{equation}
Then, 
\begin{equation}
	\langle u_{\alpha}u_{\beta}\rangle = \langle u_{\alpha}u_{\beta} e^{-\beta H'}\rangle _0 \big/\frac{Z}{Z_0}
	\label{eq:si_corr}
\end{equation}

\subsubsection{Diagrammatic Expansion}\label{sec:si_diagramexpansion}

In order to compute the Gaussian expectation $\langle u_{\alpha}u_{\beta} e^{-\beta H'}\rangle _0$, consider the expansion in $\beta H'$
\begin{equation}
	\begin{aligned}
		\langle u_{\alpha}(q)u_{\beta}(-q)e^{-\beta H'} \rangle_0 &=\langle u_{\alpha}(q)u_{\beta}(-q)\rangle_0+\langle u_{\alpha}(q)u_{\beta}(-q)(-\beta H') \rangle_0\\
		&\qquad+\frac{1}{2}\langle u_{\alpha}(q)u_{\beta}(-q)(-\beta H')^2\rangle_0+\dots
	\end{aligned}
	\label{eq:si_gaussianexpectation}
\end{equation}

Using Gaussian integral, the first term is 
\begin{equation}
\langle u_{\alpha}(q)u_{\beta}(-q)\rangle_0 = \tilde{\Delta}_{\alpha,\beta}^{(0)}
\end{equation}
with $\tilde{\Delta}^{(0)} = (\frac{\beta}{N}D_0(q))^{-1}$ from $\beta H_0 = \frac{1}{2}\frac{\beta}{N}u(-q)D_0(q)u(q)$. Here, we adapt the Fourier convention $u_n = \frac{1}{N}\sum_{q}u(q)e^{iqna}$ with $q = 2\pi m/Na$ and $m = 0,1,2,\dots , N-1$.

Since $H'$ is a sum of terms of the form $(C u_a u_b u_c \dots)$ for some constant $C$, and $u_a$, $u_b$, $u_c$, $\dots$ are some components of $u$. The higher-order terms in the Gaussian expectation are a sum of terms of the form $C \langle u_a u_b u_c \dots \rangle_0$. This can be further computed using the Wick-Isserlis formula \cite{ISSERLIS_1918}. The high-order momentum $\langle u_a u_b u_c \dots \rangle_0$ is non-zero only when it is of the form $\langle u_{i_1} \bar{u}_{j_1} u_{i_2} \bar{u}_{j_2} \dots  u_{i_n} \bar{u}_{j_n} \rangle_0$. The number of variables must be the same as the number of the conjugate variables in $u$ and 
\begin{equation}
	\langle u_{i_1} \bar{u}_{j_1} u_{i_2} \bar{u}_{j_2} \dots  u_{i_n} \bar{u}_{j_n} \rangle_0 = \sum_{\sigma \in S_n} \tilde{\Delta}_{i_1,j_{\sigma(1)}}^{(0)}\tilde{\Delta}_{i_2,j_{\sigma(2)}}^{(0)} \dots \tilde{\Delta}_{i_n,j_{\sigma(n)}}^{(0)}
	\label{eq:si_wick}
\end{equation}
We are summing over all possible permutations of $\{j_1, j_2, \dots, j_n\}$, and $\tilde{\Delta}_{i,j}^{(0)}$ is the $(i,j)$-th entry of $\tilde{\Delta}^{(0)}$.

Assuming $H_3+H_4$ is enough to approximate $H'$, Eq. \ref{eq:si_gaussianexpectation} can be further expanded into
\begin{equation}
	\begin{aligned}
		\langle u_{\alpha}(q)u_{\beta}(-q)e^{-\beta H'} \rangle_0 &\approx \langle u_{\alpha}(q)u_{\beta}(-q)\rangle_0\\
		&\qquad +\langle u_{\alpha}(q)u_{\beta}(-q)(-\beta H_3) \rangle_0 + 	\langle u_{\alpha}(q)u_{\beta}(-q)(-\beta H_4) \rangle_0	\\
		&\qquad + \frac{1}{2}\big[\langle u_{\alpha}(q)u_{\beta}(-q)(-\beta H_3)^2 \rangle_0 + 2\langle u_{\alpha}(q)u_{\beta}(-q)(-\beta H_3)(-\beta H_4) \rangle_0 \\
		&\qquad \qquad + \langle u_{\alpha}(q)u_{\beta}(-q)(-\beta H_4)^2 \rangle_0 \big]\\
		&\qquad + \dots\\
		& = \langle u_{\alpha}(q)u_{\beta}(-q)\rangle_0\\
		&\qquad + 	\langle u_{\alpha}(q)u_{\beta}(-q)(-\beta H_4) \rangle_0	 + 	\frac{1}{2}\langle u_{\alpha}(q)u_{\beta}(-q)(-\beta H_4)^2 \rangle_0	 + \dots\\
		&\qquad + 	\frac{1}{2}\langle u_{\alpha}(q)u_{\beta}(-q)(-\beta H_3)^2 \rangle_0	 + 	\frac{1}{24}\langle u_{\alpha}(q)u_{\beta}(-q)(-\beta H_3)^4 \rangle_0	 + \dots\\
		&\qquad +\langle u_{\alpha}(q)u_{\beta}(-q)(-\beta H_4)(-\beta H_3)^2 \rangle_0	+\dots
	\end{aligned}
	\label{eq:si_gaussianexpectation2}
\end{equation}

After a Fourier expansion $u_n =\frac{1}{N}\sum_k u(k) e^{ikna} $, $H_3$ and $H_4$ become a sum over momentum $k$. For example, $H_4$ can be written as 
\begin{equation}
	H_4 = \sum_{k_1,k_2,k_3,k_4}\sum_{a,b,c,d}\delta_{k_1+k_2+k_3+k_4,0}T_{a,b,c,d}u_a(k_1) u_b(k_2) u_c(k_3)u_d(k_4)
	\label{eq:si_h4}
\end{equation}
The delta function is from the limit of large unit cell number $N$.
\begin{equation}
	\lim_{N\to \infty} \frac{1}{N}\sum_{n=1}^N e^{i(k_1+k_2+k_3+k_4)a} = \delta_{k_1+k_2+k_3+k_4,0}
    \label{eq:si_delta}
\end{equation}
And $\langle u_{\alpha}(q)u_{\beta}(-q)(-\beta H_4) \rangle_0$ can be written as 
\begin{equation}
	\langle u_{\alpha}(q)u_{\beta}(-q)(-\beta H_4) \rangle_0
		=-\beta\sum_{k_1,k_2,k_3,k_4}\sum_{a,b,c,d}\langle \delta_{k_1+k_2+k_3+k_4,0} T_{a,b,c,d} u_{\alpha}(q)u_{\beta}(-q)u_a(k_1) u_b(k_2) u_c(k_3)u_d(k_4) \rangle_0 
\end{equation}

To calculate the contribution from $(-\beta H_4)^n$, $(\beta H_3)^{2n}$, and $[(-\beta H_4)(\beta H_3)^{2}]^n$ ($n=1,2,\dots$) in the Gaussian expectation (Eq. \ref{eq:si_gaussianexpectation2}), we need to sum over the momentum of $u$. We follow the expansion that gives the Dyson series \cite{Dyson_1949} to carry out the summation and compute the Guassion expectation.

\begin{figure}[h]
    \centering
    \includegraphics[width=0.75\linewidth]{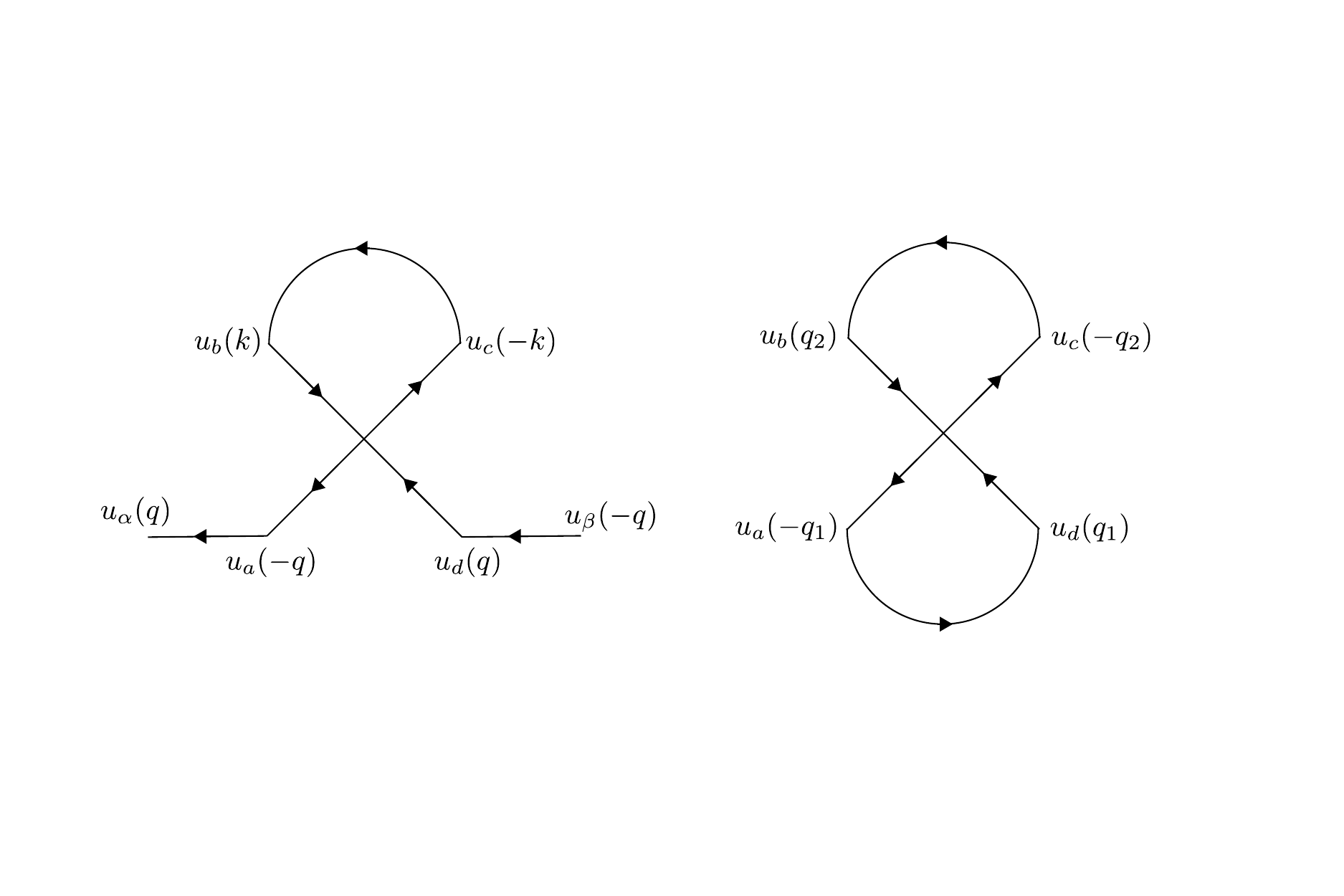}
    \caption{Left: A connected diagram in $\langle u_{\alpha}(q)u_{\beta}(-q)F \rangle_0^c$. Right: A vacuum bubble in $\langle F \rangle_0$. The arrows mark the direction of momentum flow.}
    \label{fig:si_diagram}
\end{figure}

Let $E=-\beta H_3$ and $F = -\beta H_4$. Consider the $n$-th order term $\langle u_{\alpha}(q)u_{\beta}(-q)E^{n_1}F^{n_2} \rangle_0$. (We always have $u(-q) = \bar{u}(q)$ because the displacement field $u_n$ is real.) This term can be written as a product of a component that is connected to the external field $u_{\alpha}(q)$ and $u_{\beta}(-q)$ and vacuum bubbles.
\begin{equation}
	\langle u_{\alpha}(q)u_{\beta}(-q)E^{n_1}F^{n_2} \rangle_0 = \sum_{m_1=0}^{n_1} \sum_{m_2=0}^{n_2}
	\begin{pmatrix}
		n_1\\
		m_1
	\end{pmatrix}
		\begin{pmatrix}
		n_2\\
		m_2
	\end{pmatrix}
	\langle u_{\alpha}(q)u_{\beta}(-q)E^{m_1}F^{m_2}) \rangle_0^c\langle E^{n_1-m_1}F^{n_2-m_2} \rangle_0
\end{equation}
$\langle u_{\alpha}(q)u_{\beta}(-q)E^{m_1}F^{m_2}) \rangle_0^c$ is defined by connected diagrams which are also connected to $u_{\alpha}(q)$ and $u_{\beta}(-q)$. For example, Fig. \ref{fig:si_diagram} (Left) is a connected diagram that belongs to $\langle u_{\alpha}(q)u_{\beta}(-q)F \rangle_0^c$. It contributes a term $T_{a,b,c,d}\tilde{\Delta}^{(0)}_{\alpha,a}(q) \tilde{\Delta}^{(0)}_{b,c}(k) \tilde{\Delta}^{(0)}_{d,\beta}(q)$ after the Gaussian expectation is calculated. Fig. \ref{fig:si_diagram} (Right) is a vacuum bubble in $\langle F \rangle_0$. It contribute a term $T_{a,b,c,d}\tilde{\Delta}^{(0)}_{a,b}(q_1)\tilde{\Delta}^{(0)}_{c,d}(q_2)$.

The combinatorial selects $m_1$ pieces of $E$ and $m_2$ pieces of $F$ to connect with $u_{\alpha}(q)$ and $u_{\beta}(-q)$. When $m_1$ is odd, $\langle u_{\alpha}(q)u_{\beta}(-q)E^{m_1}F^{m_2}) \rangle_0^c$ is set to be 0. When $m_1$ is even, since $E^2$ and $F$ have even number of legs, $u_{\alpha}(q)$ and $u_{\beta}(-q)$ must belong to the same connected diagram to pair all $u$'s. 

In Eq. \ref{eq:si_gaussianexpectation2}, each term of the form $\langle u_{\alpha}(q)u_{\beta}(-q)E^{n_1}F^{n_2} \rangle_0$ has a factor $\frac{1}{n_1!} \frac{1}{n_2!}$ considering the expansion of the exponential
\begin{equation}
	\begin{aligned}
		e^{E+F} &= e^{E}e^{F}\\
		&=\left(\sum_{n_1=0}^{\infty}\frac{1}{n_1!}E^{n_1}\right)\left(\sum_{n_2=0}^{\infty}\frac{1}{n_2!}F^{n_2}\right)\\
		&=\sum_{n_1=0}^{\infty}\sum_{n_2=0}^{\infty}\frac{1}{n_1!} \frac{1}{n_2!}E^{n_1}F^{n_2}
	\end{aligned}
\end{equation}
Collecting all of the terms in Eq. \ref{eq:si_gaussianexpectation2},
\begin{equation}
	\begin{aligned}
	\langle u_{\alpha}(q)u_{\beta}(-q)e^{-\beta H'} \rangle_0 &\approx
		\sum_{n_1,n_2=0}^{\infty}\frac{1}{n_1!} \frac{1}{n_2!} \langle u_{\alpha}(q)u_{\beta}(-q)E^{n_1}F^{n_2} \rangle_0\\
	 &= \sum_{n_1,n_2=0}^{\infty}\sum_{m_1=0}^{n_1}\sum_{m_2=0}^{n_2}\frac{1}{n_1!} \frac{1}{n_2!}
		\begin{pmatrix}
		n_1\\
		m_1
	\end{pmatrix}
	\begin{pmatrix}
		n_2\\
		m_2
	\end{pmatrix}\\
	&\qquad \times
	\langle u_{\alpha}(q)u_{\beta}(-q)E^{m_1}F^{m_2}) \rangle_0^c\langle E^{n_1-m_1}F^{n_2-m_2} \rangle_0\\
	&=\sum_{n_1,n_2=0}^{\infty}\sum_{m_1=0}^{n_1}\sum_{m_2=0}^{n_2}\frac{1}{n_1!} \frac{1}{n_2!}\frac{n_1!}{(n_1-m_1)!m_1!}\frac{n_2!}{(n_2-m_2)!m_2!}\\
	&\qquad \times \langle u_{\alpha}(q)u_{\beta}(-q)E^{m_1}F^{m_2}) \rangle_0^c\langle E^{n_1-m_1}F^{n_2-m_2} \rangle_0\\
	&=\sum_{n_1,n_2=0}^{\infty}\sum_{m_1=0}^{n_1}\sum_{m_2=0}^{n_2}\frac{1}{(n_1-m_1)!m_1!}\frac{1}{(n_2-m_2)!m_2!}\\
	&\qquad \times \langle u_{\alpha}(q)u_{\beta}(-q)E^{m_1}F^{m_2}) \rangle_0^c\langle E^{n_1-m_1}F^{n_2-m_2} \rangle_0\\
	&=\left[\sum_{m_1,m_2=0}^{\infty}\frac{1}{m_1!}\frac{1}{m_2!}\langle u_{\alpha}(q)u_{\beta}(-q)E^{m_1}F^{m_2}) \rangle_0^c\right] \left[ \sum_{l_1=1}^{\infty}\sum_{l_2=1}^{\infty}\frac{1}{l_1!}\frac{1}{l_2!}\langle E^{l_1}F^{l_2} \rangle_0\right]
	\end{aligned}
\end{equation}

By Eq. \ref{eq:si_partitionfunction}, we know the partition function can produce the vacuum bubble terms through
\begin{equation}
	\begin{aligned}
		\frac{Z}{Z_0} &= \langle e^{-\beta H'} \rangle_0\\
		&\approx \langle e^{-\beta (H_3+H_4)} \rangle_0\\
		&= \langle \left(\sum_{l_1=0}^{\infty}\frac{1}{l_1!}E^{l_1}\right)\left(\sum_{l_2=0}^{\infty}\frac{1}{l_2!}F^{l_2}\right)\rangle_0\\
		&=\langle \sum_{l_1,l_2}^{\infty}\frac{1}{l_1!} \frac{1}{l_2!} E^{l_1}F^{l_2}\rangle_0\\
		&=\sum_{l_1,l_2}^{\infty}\frac{1}{l_1!} \frac{1}{l_2!} \langle E^{l_1}F^{l_2}\rangle_0
	\end{aligned}
\end{equation}
Dividing  $\langle u_{\alpha}(q)u_{\beta}(-q)e^{-\beta H'}$ by $Z/Z_0$, we have the correlation function by Eq. \ref{eq:si_corr}
\begin{equation}
	\begin{aligned}
		\langle u_{\alpha}(q)u_{\beta}(-q) \rangle &\approx \sum_{m_1,m_2=0}^{\infty}\frac{1}{m_1!}\frac{1}{m_2!}\langle u_{\alpha}(q)u_{\beta}(-q)E^{m_1}F^{m_2}) \rangle_0^c\\
		&=\langle u_{\alpha}(q)u_{\beta}(-q) \rangle_0+ \sum_{(m_1,m_2)\neq 0}\frac{1}{m_1!}\frac{1}{m_2!}\langle u_{\alpha}(q)u_{\beta}(-q)E^{m_1}F^{m_2}) \rangle_0^c
	\end{aligned}
	\label{eq:si_corrconnect}
\end{equation}

\subsubsection{Connected Diagram and Self-Energy}
Eq. \ref{eq:si_corrconnect} shows that the correlation function depends on the connected diagram $\langle u_{\alpha}(q)u_{\beta}(-q)E^{m_1}F^{m_2}) \rangle_0^c$. For each connected diagram that links $u_{\alpha}(q)$ to $u_{\beta}(-q)$, it can be considered as a diagram of multiple blocks $\Pi$ each with two external vertices, and they are connected by line segments $\tilde{\Delta}^{(0)}$. If we remove a line segment between blocks $\Pi$ in the diagram, the connection from $u_{\alpha}(q)$ to $u_{\beta}(-q)$ will be broken, but we can still have the connection when we cut a line in a block. (A line in the diagram is defined as a $u\bar{u}$ pair.) Then, all of the connected diagrams can be written as a product with alternating $\Pi$ and $\tilde{\Delta}^{(0)}$.

\begin{equation}
	\langle u_{\alpha}(q)u_{\beta}(-q)E^{m_1}F^{m_2}) \rangle_0^c \ni \tilde{\Delta}^{(0)}_{\alpha,a}\Pi^{(1)}_{a,b}\tilde{\Delta}^{(0)}_{b,c}\Pi^{(2)}_{c,d}\dots \Pi^{(n)}_{x,y}\tilde{\Delta}^{(0)}_{y,\beta}
\end{equation}

\begin{figure}[h]
    \centering
    \includegraphics[width=0.75\linewidth]{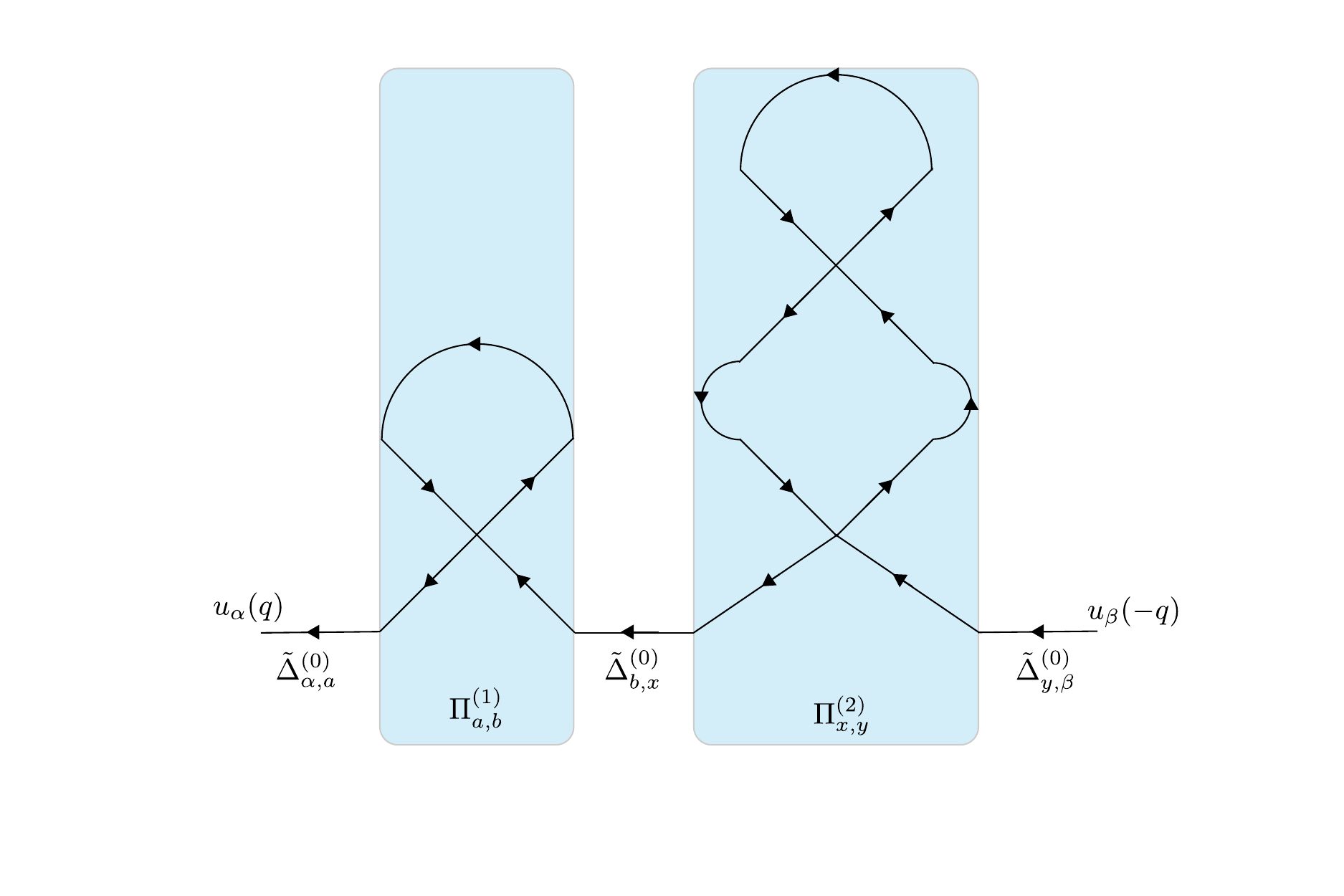}
    \caption{Example of decomposition of a connected diagram in $\langle u_{\alpha}(q)u_{\beta}(-q)F^{3})\rangle_0^c$}
    \label{fig:si_diagramblock}
\end{figure}

We define $\Pi^{(p_1,p_2)}$ to be a sum of all blocks that have $p_1$ copies of $E$ and $p_2$ copies of $F$. If we consider a set of connected diagrams with $k$ blocks $\Pi^{(p_1^{(1)},p_2^{(1)})}$, $\Pi^{(p_1^{(2)},p_2^{(2)})}$,$\dots$,$\Pi^{(p_1^{(k)},p_2^{(k)})}$ made by $m_1$ copies of $E$ and $m_2$ copies of $F$, we will have $\sum_i p_1^{(i)}=m_1$ and $\sum_i p_2^{(i)}=m_2$. To distribute $m_1$ copies of $E$ and $m_2$ copies of $F$ among the $k$ blocks, there are 
\begin{equation}
	N_b = \frac{m_1!}{p_1^{(1)}!p_1^{(2)}!\dots p_1^{(k)}!}\frac{m_2!}{p_2^{(1)}!p_2^{(2)}!\dots p_2^{(k)}!}
\end{equation}
possible ways.
Adding all of the connected diagram with $m_1$ copies of $E$ and $m_2$ copies of $F$ inside, we have
\begin{equation}
	\begin{aligned}
	\langle u_{\alpha}(q)u_{\beta}(-q)E^{m_1}F^{m_2}) \rangle_0^c = \sum_k \sum_{(p^{(1)},\dots,p^{(k)})}N_b \tilde{\Delta}^{(0)}_{\alpha,a}\Pi^{p^{(1)}}_{a,b}\tilde{\Delta}^{(0)}_{b,c}\Pi^{p^{(2)}}_{c,d}\dots \Pi^{p^{(k)}}_{x,y}\tilde{\Delta}^{(0)}_{y,\beta}
	\end{aligned}
\end{equation}
Here, we define $p^{(i)} = (p_1^{(i)},p_2^{(i)})$.

As a result, Eq. \ref{eq:si_corrconnect} becomes
\begin{equation}
	\begin{aligned}
	\langle u_{\alpha}(q)u_{\beta}(-q) \rangle &\approx \langle u_{\alpha}(q)u_{\beta}(-q) \rangle_0\\
	&\qquad + \sum_{(m_1,m_2)\neq 0}\sum_{k} \sum_{(p^{(1)},\dots,p^{(k)})}\frac{1}{p_1^{(1)}!p_1^{(2)}!\dots p_1^{(k)}!}\frac{1}{p_2^{(1)}!p_2^{(2)}!\dots p_2^{(k)}!}\tilde{\Delta}^{(0)}_{\alpha,a}\Pi^{p^{(1)}}_{a,b}\tilde{\Delta}^{(0)}_{b,c}\Pi^{p^{(2)}}_{c,d}\dots \Pi^{p^{(k)}}_{x,y}\tilde{\Delta}^{(0)}_{y,\beta}\\
	&=\tilde{\Delta}^{(0)}_{\alpha,\beta}\\
	&\qquad + \sum_{(m_1,m_2)\neq 0}\sum_{k} \sum_{(p^{(1)},\dots,p^{(k)})}\tilde{\Delta}^{(0)}_{\alpha,a}\left(\frac{1}{p_1^{(1)}!p_2^{(1)}!} \Pi^{p^{(1)}}_{a,b}\right) \tilde{\Delta}^{(0)}_{b,c}\left(\frac{1}{p_1^{(2)}!p_2^{(2)}!}\Pi^{p^{(2)}}_{c,d}\right) \dots \left(\frac{1}{p_1^{(k)}!p_2^{(k)}!} \Pi^{p^{(k)}}_{x,y}\right) \tilde{\Delta}^{(0)}_{y,\beta}
	\end{aligned}
\end{equation}
Then, we can define the self-energy 
\begin{equation}
	\Sigma = \sum_{\{\text{all possible blocks made by } E \,\text{and}\,F\}}\Pi^{(i)}
\end{equation}
The factor $\frac{1}{p_1^{(i)}!p_2^{(i)}!}$ removes identical copies in $\Pi^{p^{(i)}}$ due to having $p_1^{(i)}$ copies of $E$ and $p_2^{(i)}$ copies of $F$ in each block.
Switching the summation order between $k$ and $(m_1,m_2)$,
\begin{equation}
	\begin{aligned}
		\langle u_{\alpha}(q)u_{\beta}(-q) \rangle &\approx \langle u_{\alpha}(q)u_{\beta}(-q) \rangle_0\\
		&\qquad + \sum_{k} \tilde{\Delta}^{(0)}_{\alpha,a}\Sigma_{a,b}\tilde{\Delta}^{(0)}_{b,c}\Sigma_{c,d}\dots \Sigma_{x,y}\tilde{\Delta}^{(0)}_{y,\beta}\\
		&=\langle u_{\alpha}(q)u_{\beta}(-q) \rangle_0+\sum_k \left[\tilde{\Delta}^{(0)}(\Sigma \tilde{\Delta}^{(0)})^k\right]_{\alpha,\beta}
	\end{aligned}
\end{equation}
We define $\tilde{\Delta}_{\alpha,\beta} = \langle u_{\alpha}(q)u_{\beta}(-q)\rangle$.
\begin{equation}
	\begin{aligned}
	 \tilde{\Delta} &=  \tilde{\Delta}^{(0)}+\tilde{\Delta}^{(0)}\Sigma(\tilde{\Delta}^{(0)}+\tilde{\Delta}^{(0)}\Sigma\tilde{\Delta}^{(0)}+\dots)\\
	 &=\tilde{\Delta}^{(0)}+\tilde{\Delta}^{(0)}\Sigma \tilde{\Delta} 
	\end{aligned}
\end{equation}
This gives us
\begin{equation}
\tilde{\Delta} ^{-1} =( \tilde{\Delta}^{(0)})^{-1}-\Sigma
\end{equation}
$D_{\text{eff}}$ can be calculated as a correction to $D_0$ by 
\begin{equation}
\begin{aligned}
	D_{\text{eff}}(q) &=Nk_BT( \tilde{\Delta})^{-1}\\
	&= D_0(q)-Nk_BT\Sigma
\end{aligned}
\label{eq:si_dynamicalmatrixcorrection}
\end{equation}

\begin{figure}[h]
    \centering
    \includegraphics[width=0.75\linewidth]{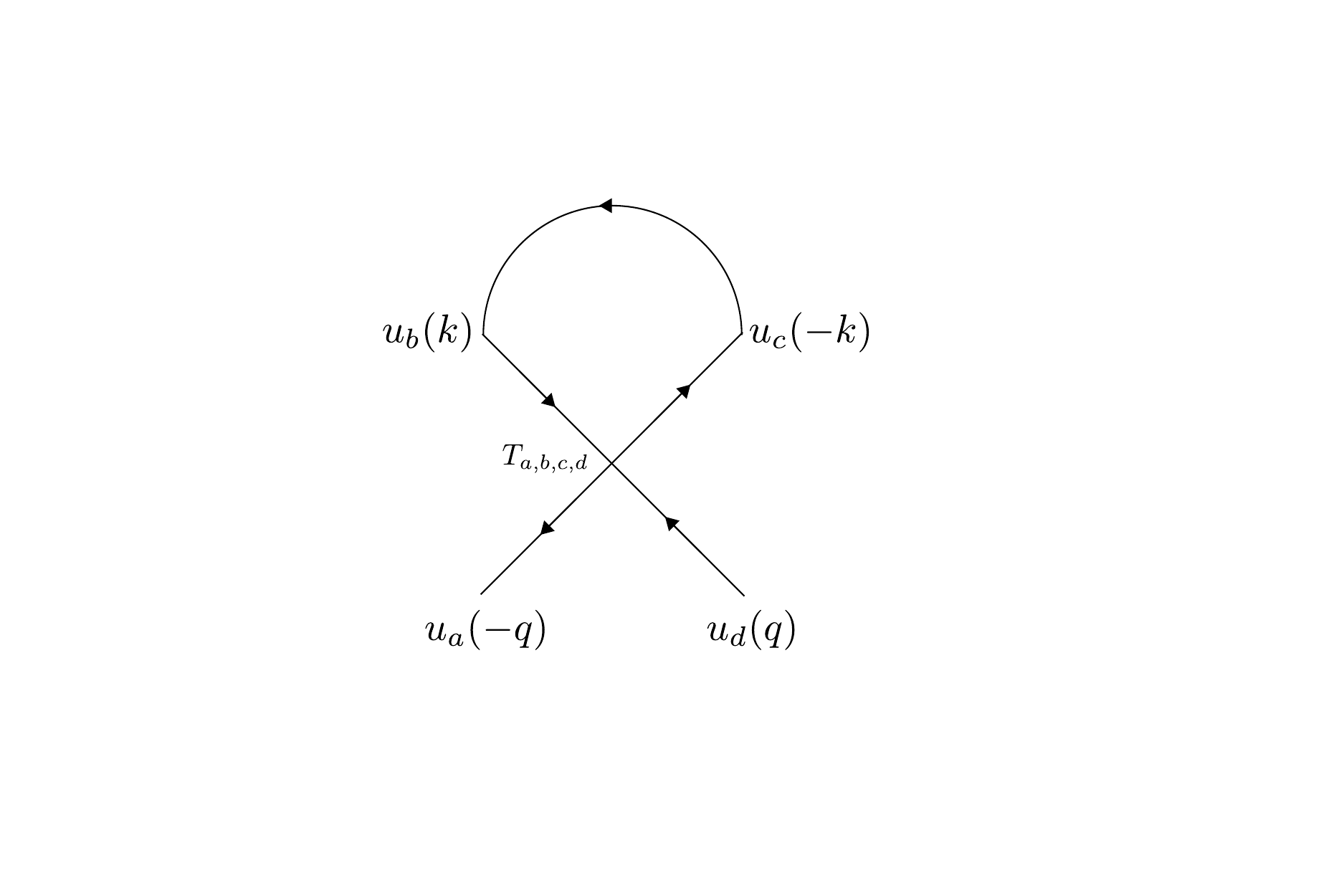}
    \caption{Momentum pairing of $\Sigma^{(4)}$}
    \label{fig:si_sigma4}
\end{figure}

To compute the correction term, we only need to know the self-energy $\Sigma$. Since $\Sigma$ is a sum of infinitely many diagrams, we can make a leading order approximation and keep the lowest order one-phonon self-energy diagrams \cite{Cowley_1963}.
\begin{equation}
	\Sigma=\Sigma^{(4)}+\Sigma^{(3sq)}
\end{equation}
$\Sigma^{(4)}$ corresponds to the $\phi^4$ one-loop diagram
$\hbox{\begin{tikzpicture} 
\draw[thick](-1,0) circle (0.25);
\draw (-1.5,-0.25) -- (-0.5,-0.25);
\end{tikzpicture}}$.
Using the form of $H_4$ in Eq. \ref{eq:si_h4}, the momentum in $\Sigma^{(4)}$ is paired in the way shown in Fig. \ref{fig:si_sigma4}.

This gives us the form of $\Sigma^{(4)}$ as
\begin{equation}
\Sigma^{(4)}_{a,b}=12\sum_{k}T_{a,b,c,d} \tilde{\Delta}^{(0)}_{c,d}(k)
\end{equation}
The repeated subindices are being summed over. The factor $12$ is from $12$ different ways for momentum assignment. As show in Fig. \ref{fig:si_sigma4}, for each term $T_{a,b,c,d}u_a(k_1)u_b(k_2)u_c(k_3)u_d(k_4)$ in $H_4$, we first choose one $u$ to have momentum $q$ and choose another $u$ to have momentum $-q$. The rest two terms will connect themselves, and since $k$ is being summed from $0$ to $2\pi$, it does not matter which $u$ gets $k$ or $-k$. This gives us $4\times 3 = 12$ choices.

With $k=\frac{2\pi}{Na}m$ and $m=1,2,\dots,N-1$, we can turn the sum over $k$ into an integral. Let $\tilde{k} = \frac{2\pi}{N}m$. Under the limit $N \to \infty$,
 \begin{equation}
 	\sum_{k=2\pi/Na}^{2\pi/a} = \frac{N}{2\pi} \int_0^{2\pi}d \tilde{k}
 \end{equation}
 Then, we can write $\Sigma^{(4)}$ as
 \begin{equation}
\Sigma^{(4)}_{a,b}=12 \left( \frac{N}{2\pi} \right) \int_0^{2\pi}d \tilde{k}\; T_{a,b,c,d} \tilde{\Delta}^{(0)}_{c,d}(k)
\label{eq:si_sigma4_int}
\end{equation}
Due to our Fourier convention, $T_{a,b,c,d}$ has a factor $1/N^3$ ($1/N^4$ from four $u$ in Fourier expansion $u_n =\frac{1}{N}\sum_k u(k) e^{ikna} $ and a factor of $N$ from adding up the exponentials according to Eq. \ref{eq:si_delta}). $\tilde{\Delta}^{(0)}$ has a factor of $N$ so $\Sigma^{(4)}_{a,b}$ has a factor $1/N$. However, this will make the correction term $Nk_BT\Sigma$ in Eq. \ref{eq:si_dynamicalmatrixcorrection} independent of $N$.

 $\tilde{\Delta}^{(0)}$ includes a factor $1/\beta$ and we use $F = -\beta H_4$ so $T_{a,b,c,d}$ has a factor $\beta$. $\Sigma^{(4)}$ does not depends on $\beta$ and $Nk_BT\Sigma^{(4)}$ is a correction term that is linear in $k_BT$.

The contribution $\Sigma^{(3sq)}$ from $H_3^{2}$ includes two one-loop diagrams
$\hbox{\begin{tikzpicture} 
\draw[thick](-1,0) circle (0.25);
\draw (-1.5,0) -- (-1.25,0);
\draw (-0.75,0) -- (-0.5,0);
\end{tikzpicture}} $ 
and 
$\hbox{\begin{tikzpicture} 
\draw[thick](-1,0) circle (0.25);
\draw (-1,-0.25) -- (-1,-0.5);
\draw (-1.25,-0.5) -- (-0.75,-0.5);
\end{tikzpicture}}$.

\begin{figure}[h]
    \centering
    \includegraphics[width=0.75\linewidth]{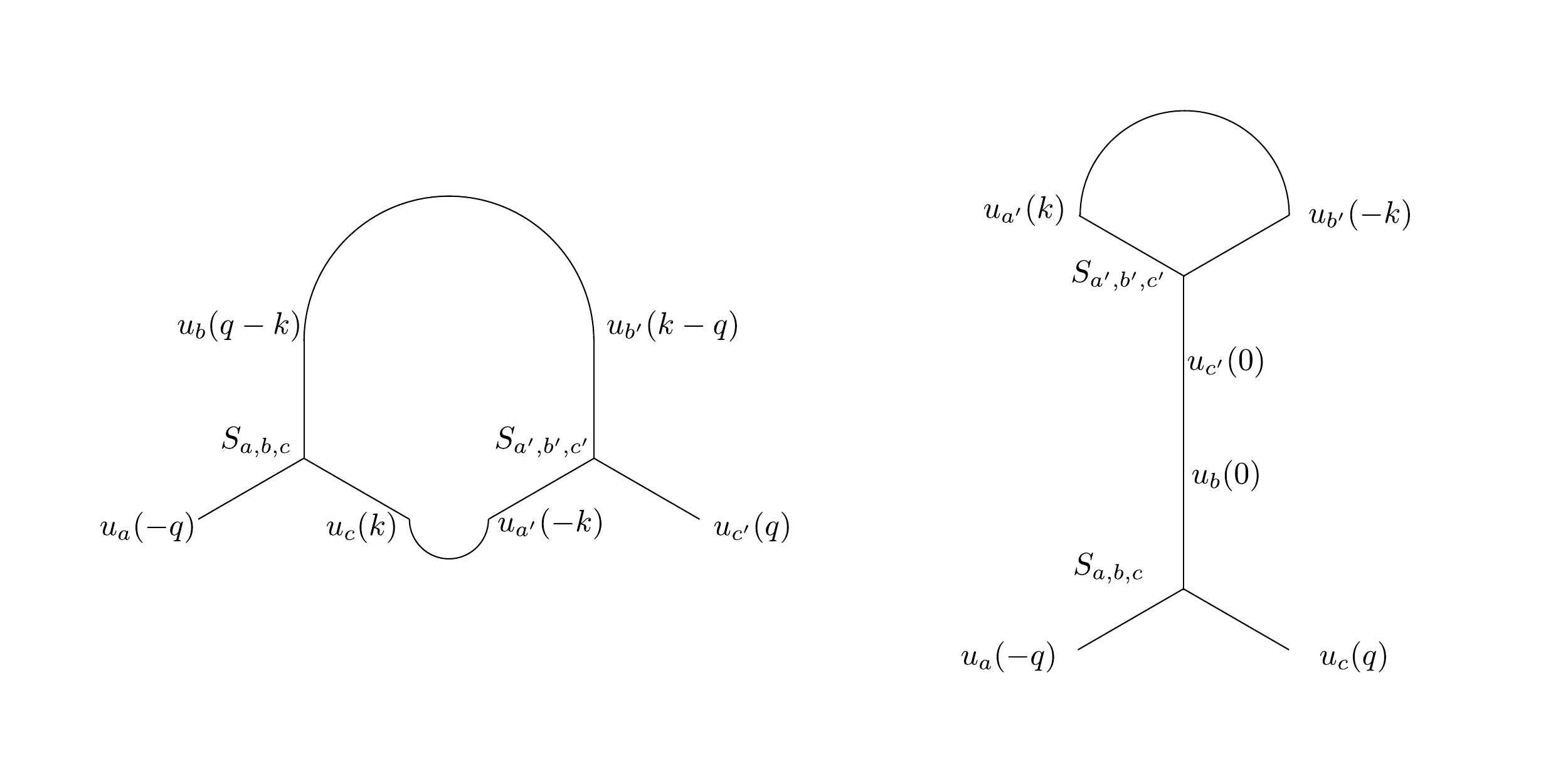}
    \caption{Momentum pairing of $\Sigma^{(3sq)}$}
    \label{fig:si_sigma3sq}
\end{figure}

For $H_3^2$ of the form 
\begin{equation}
H_3^2=\sum_{k_1,k_2,k_3,k'_1,k'_2,k'_3}\delta_{k_1+k_2+k_3,0}\delta_{k'_1+k'_2+k'_3,0}S_{a,b,c}S_{a',b',c'}u_a(k_1)u_b(k_2)u_c(k_3)u_{a'}(k'_1)u_{b'}(k'_2)u_{c'}(k'_3)
\end{equation}
its momentum is paired by Fig. \ref{fig:si_sigma3sq}.
This gives us $\Sigma^{(3sq)}$ as
\begin{equation}
	\Sigma^{(3sq)}_{a,c'} = 36\sum_k S_{a,b,c}S_{a',b',c'}\tilde{\Delta}^{(0)}_{b,b'}(q-k)\tilde{\Delta}^{(0)}_{c,a'}(k) + 18 \sum_k S_{a,b,c}S_{a',b',c'}\tilde{\Delta}^{(0)}_{b,c'}(0)\tilde{\Delta}^{(0)}_{a',b'}(k)
\end{equation}
The first term corresponds to the diagram in Fig. \ref{fig:si_sigma3sq} Left. The factor $36$ is from assigning momentum $-q$, $q-k$, $k$ to the three vertices in one copy of $H_3$ and assigning $-k$, $k-q$ and $q$ to the other copy of $H_3$. That is $6\times 6 =36$ choices. The second term calculates the diagram in Fig. \ref{fig:si_sigma3sq} Right. The factor $18$ is also from assigning the momentum to two copies of $H_3$. However, we only need to assign $-q$, $q$ and $0$ to $u_a(k_1)$,$u_b(k_2)$ and $u_c(k_3)$. For the other copy of $H_3$, we only need to pick one $u$ to get $0$ as $k$ is being summed from $0$ to $2\pi$ for the rest of the two $u$'s. This gives us $6\times 3 =18$ choices.

We can also write the summation over $k$ as an integral similar to the method in Eq. \ref{eq:si_sigma4_int}. 
\begin{equation}
	\Sigma^{(3sq)}_{a,c'} = 36\left( \frac{N}{2\pi} \right) \int_0^{2\pi}d \tilde{k}\; S_{a,b,c}S_{a',b',c'}\tilde{\Delta}^{(0)}_{b,b'}(q-k)\tilde{\Delta}^{(0)}_{c,a'}(k) + 18 \left( \frac{N}{2\pi} \right) \int_0^{2\pi}d \tilde{k}\; S_{a,b,c}S_{a',b',c'}\tilde{\Delta}^{(0)}_{b,c'}(0)\tilde{\Delta}^{(0)}_{a',b'}(k)
\end{equation}
$\Sigma^{(3sq)}$ also has factor $1/N$ so $Nk_BT\Sigma^{(3sq)}$ is independent of $N$.

$S$ has a factor $\beta$ and $\tilde{\Delta}^{(0)}$ has a factor $1/\beta$ so $\Sigma^{(3sq)}$ also does not depend on $\beta$ and $Nk_BT\Sigma^{(3sq)}$ gives a correction term that is linear in $k_BT$. Therefore, one loop approximation $\Sigma^{(4)}+\Sigma^{(3sq)}$ for $\Sigma$ is an leading order approximation that is linear in  $k_BT$. 
\subsection{Lattice Model 3: Zigzag SSH Chain}\label{sec:zigzag}
\subsubsection{Zigzag Chain Band Structure}
\begin{figure}[h]
    \centering
    \includegraphics[width=0.75\linewidth]{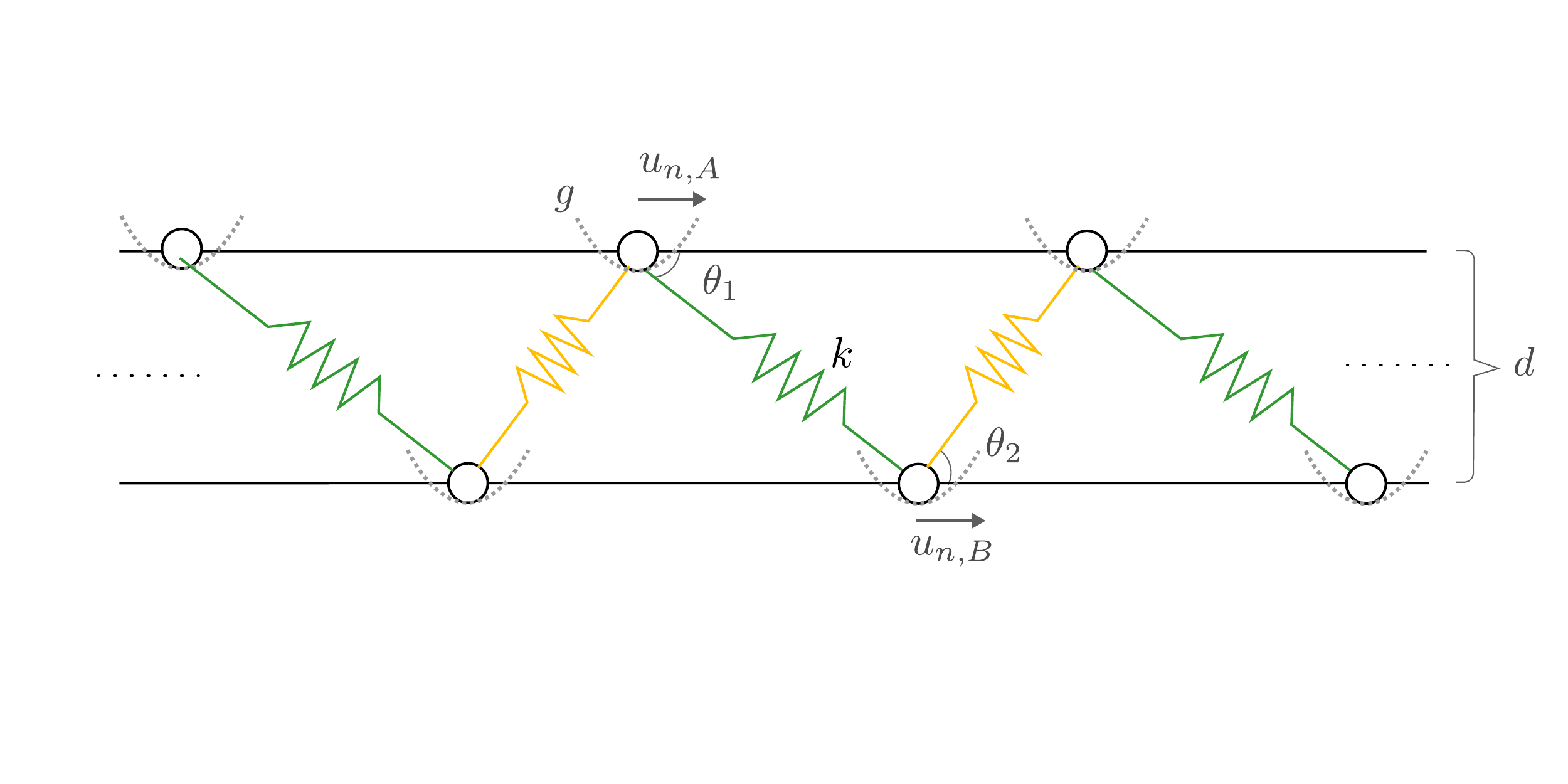}
    \caption{Illustration of zigzag SSH chain with harmonic potential}
    \label{fig:si_zigzagchain}
\end{figure}

We apply the diagram method to the following anharmonic system under thermal fluctuation. As shown in Fig. \ref{fig:si_zigzagchain}, we have a 1D spring-mass chain. All of the sites have identical mass and are connected by identical springs with stiffness $k$. In addition, we only allow the mass points to move along two horizontal bars with distance $d$. The two angles $\theta_1$ and $\theta_2$ are between the horizontal bars and the springs when the temperature is zero and the springs are at their rest length. There is also a local pinning potential $g$ at each lattice site.

The zigzag layout of the springs gives anharmonicity to the Hamiltonian of the system. With $u$ being the displacement of each lattice along the bar, the length change of each spring can be written as 

	\begin{equation}
	\begin{aligned}
		  \Delta l_A&=\sqrt{\left(\frac{d}{\tan{\theta_1}}+u_B-u_A\right)^2+d^2}-\frac{d}{\sin{\theta_1}}\\
		  &\approx\cos{\theta_1}(u_B-u_A)+\frac{\sin^3{\theta_1}}{2d}(u_B-u_A)^2-\frac{\sin^4{\theta_1}\cos{\theta_1}}{2d^2}(u_B-u_A)^3
	\end{aligned}
	\end{equation}	
Hence, the potential energy is 
	\begin{equation}
	\begin{aligned}
		  E&=\sum_n \frac{1}{2}(k\Delta l_{n,A}^2+k\Delta l_{n,B}^2) + \sum_n \frac{1}{2}g(u_{A,n}^2+u_{B,n}^2)\\
		  &\approx\sum_n \left[\frac{1}{2}k \cos^2{\theta_1}(u_{B,n}-u_{A,n})^2+\frac{1}{2}k\frac{\sin^3{\theta_1}\cos{\theta_1}}{d}(u_{B,n}-u_{A,n})^3 \right. \\
		  &\qquad \left. +\frac{1}{2}k \left(-\frac{\sin^4{\theta_1}\cos^2{\theta_1}}{d^2}+\frac{\sin^6{\theta_1}}{4d^2}\right)(u_{B,n}-u_{A,n})^4 \right]\\
		  &\qquad + \sum_n \left[\frac{1}{2}k \cos^2{\theta_2}(u_{A,n+1}-u_{B,n})^2+\frac{1}{2}k\frac{\sin^3{\theta_2}\cos{\theta_2}}{d}(u_{A,n+1}-u_{B,n})^3 \right. \\
		  &\qquad \left.+\frac{1}{2}k\left(-\frac{\sin^4{\theta_2}\cos^2{\theta_2}}{d^2}+\frac{\sin^6{\theta_2}}{4d^2}\right)(u_{A,n+1}-u_{B,n})^4\right]\\
		  &\qquad + \sum_n \frac{1}{2}g(u_{A,n}^2+u_{B,n}^2)
	\end{aligned}
	\end{equation}
	
Define $K_i = k \cos^2{\theta_i}$, $S_i = \frac{1}{2}k\frac{\sin^3{\theta_i}\cos{\theta_i}}{d}$ and $T_i = \frac{1}{2}k \left(-\frac{\sin^4{\theta_i}\cos^2{\theta_i}}{d^2}+\frac{\sin^6{\theta_i}}{4d^2}\right)$ with $i = 1,2$. $E$ becomes 

	\begin{equation}
	\begin{aligned}
		  E&=\sum_n [\frac{1}{2}K_1(u_{B,n}-u_{A,n})^2+S_1(u_{B,n}-u_{A,n})^3+T_1(u_{B,n}-u_{A,n})^4]\\
		  &+ \sum_n [\frac{1}{2}K_2(u_{A,n+1}-u_{B,n})^2+S_2(u_{A,n+1}-u_{B,n})^3+T_2(u_{A,n+1}-u_{B,n})^4]\\
		  &+ \sum_n \frac{1}{2}g(u_{A,n}^2+u_{B,n}^2)
	\end{aligned}
	\end{equation} 

With a periodic boundary condition, let $u_{\gamma,n} = \frac{1}{N}\sum_q u_{\gamma}(q)e^{iqna}$. $q = \frac{2\pi}{Na}m$ and $m$ takes integer value from $1$ to $N$. $N$ is the number of unit cells and $a$ is the length of one unit cell. The index $\gamma= A,B$. With the geometry given above, $a$ is determined by

\begin{equation}
	a= \frac{d}{\tan{\theta_1}}+\frac{d}{\tan{\theta_2}}
\end{equation}

We write $E$ using $u(q)$, 

\begin{equation}
	\begin{aligned}
		E&=H_2+H_3+H_4 \; \text{with}\\
		H_2&=\sum_q \frac{1}{2}\frac{1}{N}\left[(K_1+K_2+g)u_A(q)u_A(-q) \right.\\
        &\qquad-\left(K_1+K_2 e^{-iqa}\right)u_A(-q)u_B(-q)\\
		&\qquad-\left(K_1+K_2 e^{iqa}\right)u_A(q)u_B(-q)\\
		&\qquad+ (K_1+K_2+g)u_B(q)u_B(-q)]\\
		H_3&=\sum_{q_1,q_2,q_3} \delta_{q_1+q_2+q_3,0}\frac{1}{N^2}[(S_1-S_2)u_B(q_1)u_B(q_2)u_B(q_3)\\
		&\qquad-3\left(S_1-S_2e^{-i(q_1+q_2)a}\right)u_B(q_1)u_B(q_2)u_A(q_3)\\
		&\qquad+3\left(S_1-S_2e^{i(q_1+q_2)a}\right)u_A(q_1)u_A(q_2)u_B(q_3)\\
		&\qquad-(S_1-S_2)u_A(q_1)u_A(q_2)u_A(q_3)]\\
		H_4&=\sum_{q_1,q_2,q_3,q_4} \delta_{q_1+q_2+q_3+q_4,0}\frac{1}{N^3}[(T_1+T_2) u_B(q_1)u_B(q_2)u_B(q_3)u_B(q_4)\\
		&\qquad-4\left(T_1+T_2e^{-i(q_1+q_2+q_3)a}\right) u_B(q_1)u_B(q_2)u_B(q_3)u_A(q_4)\\
		&\qquad+6\left(T_1+T_2e^{i(q_1+q_2)a}\right) u_A(q_1)u_A(q_2)u_B(q_3)u_B(q_4)\\
		&\qquad-4\left(T_1+T_2e^{i(q_1+q_2+q_3)a}\right) u_A(q_1)u_A(q_2)u_A(q_3)u_B(q_4)\\
		&\qquad+(T_1+T_2) u_A(q_1)u_A(q_2)u_A(q_3)u_A(q_4)]\\
	\end{aligned}
	\label{eq:si_zigzagham}
\end{equation}

\begin{figure}[h]
    \centering
    \includegraphics[width=0.7\linewidth]{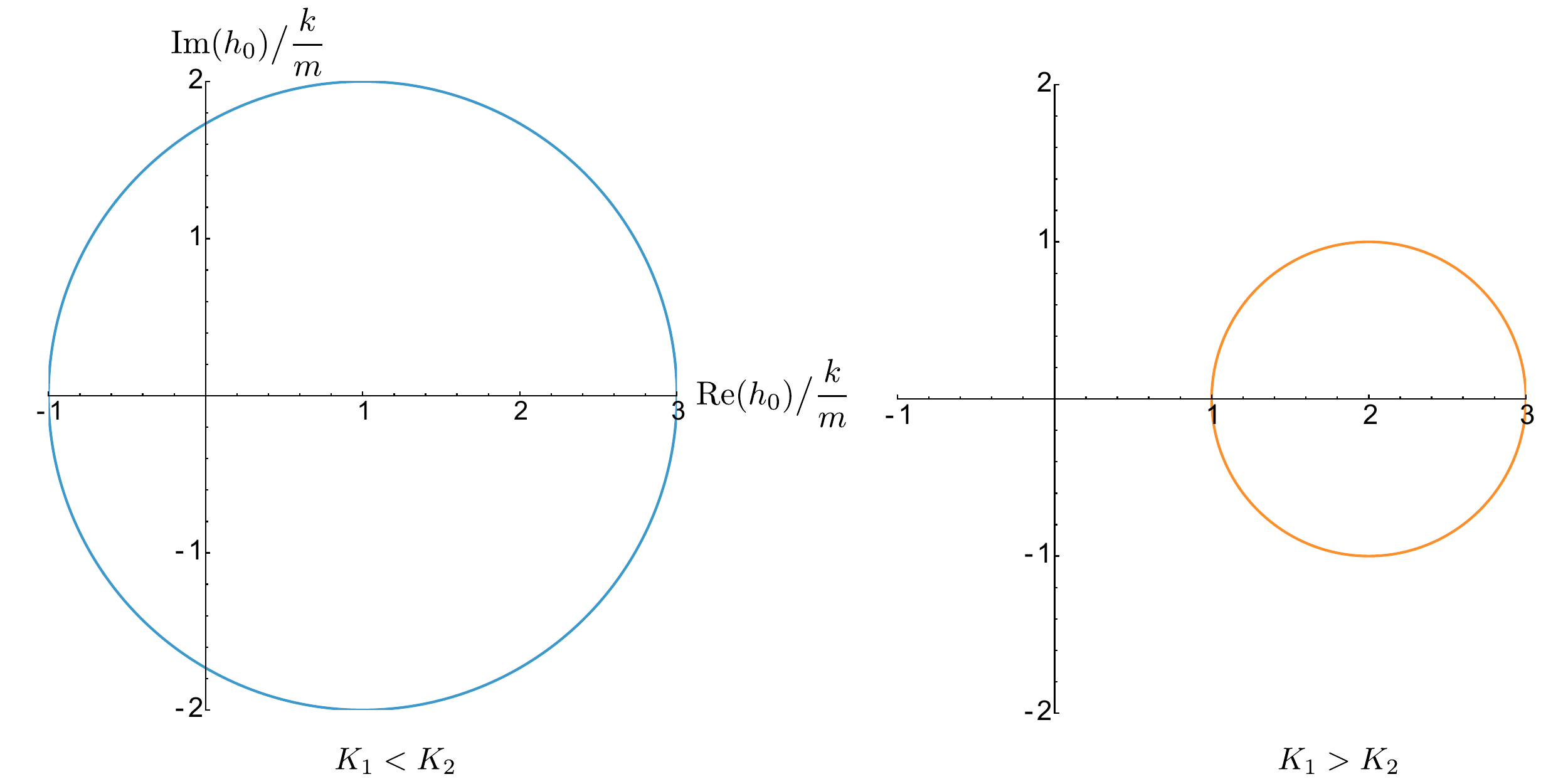}
    \caption{Off-diagonal entry $h_0(q) = K_1+K_2e^{-iqa}$ for $K_1<K_2$ and $K_1>K_2$}
    \label{fig:si_winding}
\end{figure}

The zero temperature dynamical matrix can be written as
\begin{equation}
D_0(q)=
	\left(
\begin{array}{cc}
 K_1+K_2+g & -(K_1+K_2e^{-iqa}) \\
 -(K_1+K_2e^{iqa})  & K_1+K_2+g
\end{array}
\right)
\label{eq:si_zigzagdynamiczero}
\end{equation}
Then, $H_2$ is computed by $H_2=\sum_q\frac{1}{2}\frac{1}{N}u(-q)^T D_0(q) u(q)$. It represents an SSH chain. There are two bands with a band gap $|K_1-K_2|$ at $q=\pi/a$, and the systems with $K_1<K_2$ and $K_1>K_2$ have different topology. It has a topological index called the winding number defined using the off-diagonal entry of $D_0(q)$. We write $D_0(q)$ as 
\begin{equation}
D_0(q)= (K_1+K_2+g)\mathbf{1}- 
	\left(
\begin{array}{cc}
 0 & h_0(q) \\
 h_0^*(q) & 0
\end{array}
\right)
\end{equation}
with $h_0(q) = K_1+K_2e^{-iqa}$. The winding number is calculated by 
\begin{equation}
	n_C=\frac{1}{2\pi i}\int_{0}^{2\pi/a} dq \; \frac{d}{dq}\log{h_0(q)}
\end{equation}
It gives an integer which is the number of times $h_0(q)$ winds around $0$ when $q$ goes from $0$ to $2\pi$. As shown in Fig. \ref{fig:si_winding}, when $K_1>K_2$, $h_0(q)$ does not wind around $0$ and $n_C = 0$. When $K_1<K_2$, $h_0(q)$ winds around $0$ and $n_C =-1$ (The minus sign is due to the loop direction being clockwise.).

\begin{figure}[h]
    \centering
    \includegraphics[width=0.35\linewidth]{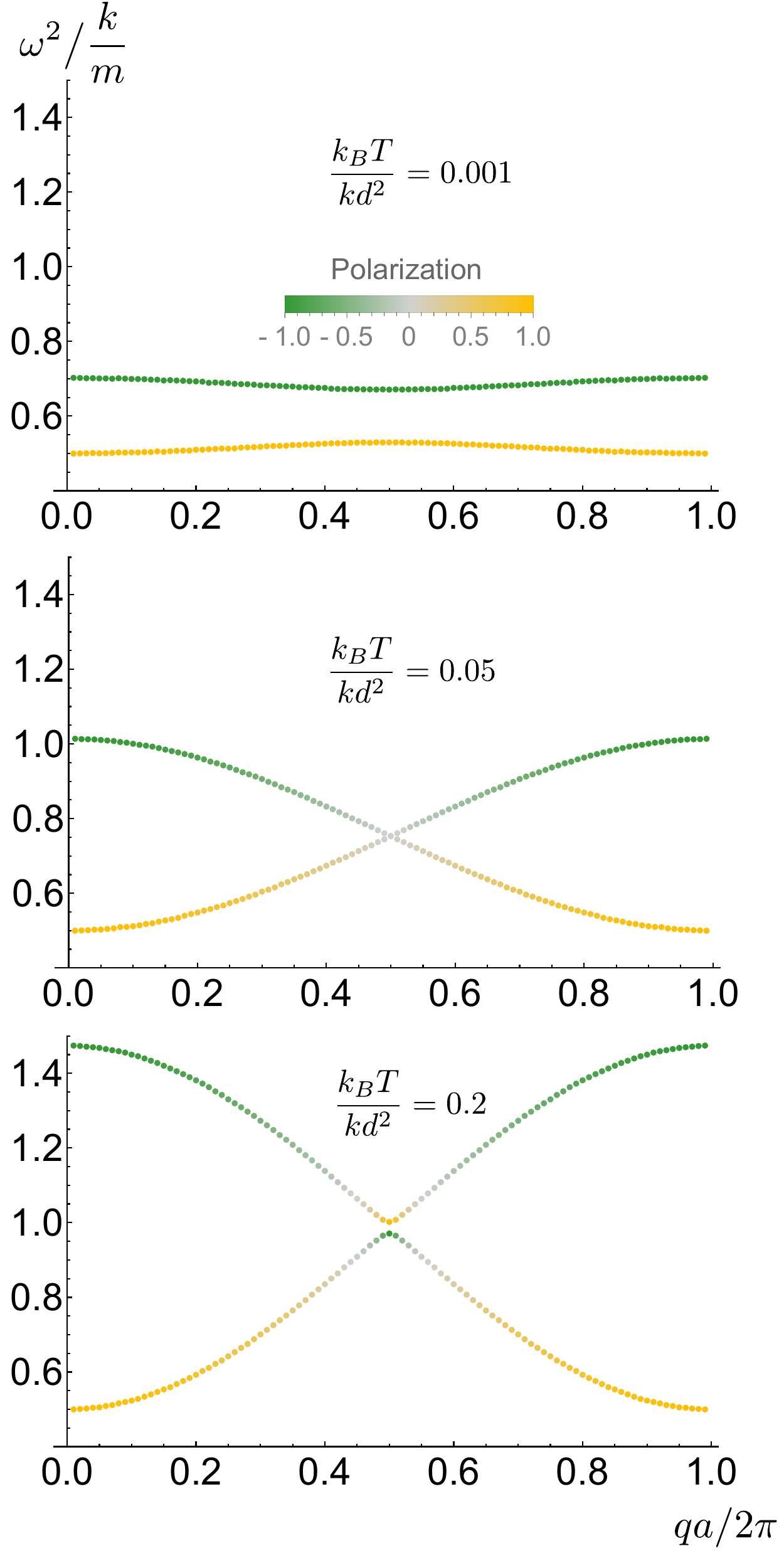}
    \caption{Band structure of zigzag SSH chain at different temperature}
    \label{fig:si_zigzagband}
\end{figure}

When $T>0$, due to the higher-order terms in $H$, there will be a correction to $D_0(q)$. We define the off-diagonal term in $D_{\text{eff}}(q)$ as $h(q)$ and the off-diagonal term in the self-energy $\Sigma(q)$ as $\Sigma_{1,2}(q)$. They are related by
\begin{equation}
    h(q)= h_0(q)+Nk_BT\Sigma_{1,2}(q)
\end{equation}
according to Eq. \ref{eq:si_dynamicalmatrixcorrection}.

The diagrammatic expansion method discussed in Sec. \ref{sec:diagramtheory} allows us to compute the self-energy and effective dynamical matrix using the Hamiltonian in Eq. \ref{eq:si_zigzagham}. We still keep $H$ until $H_4$ and only include one-loop diagrams in the self-energy as an approximation.

\begin{figure}[h]
    \centering
    \includegraphics[width=0.5\linewidth]{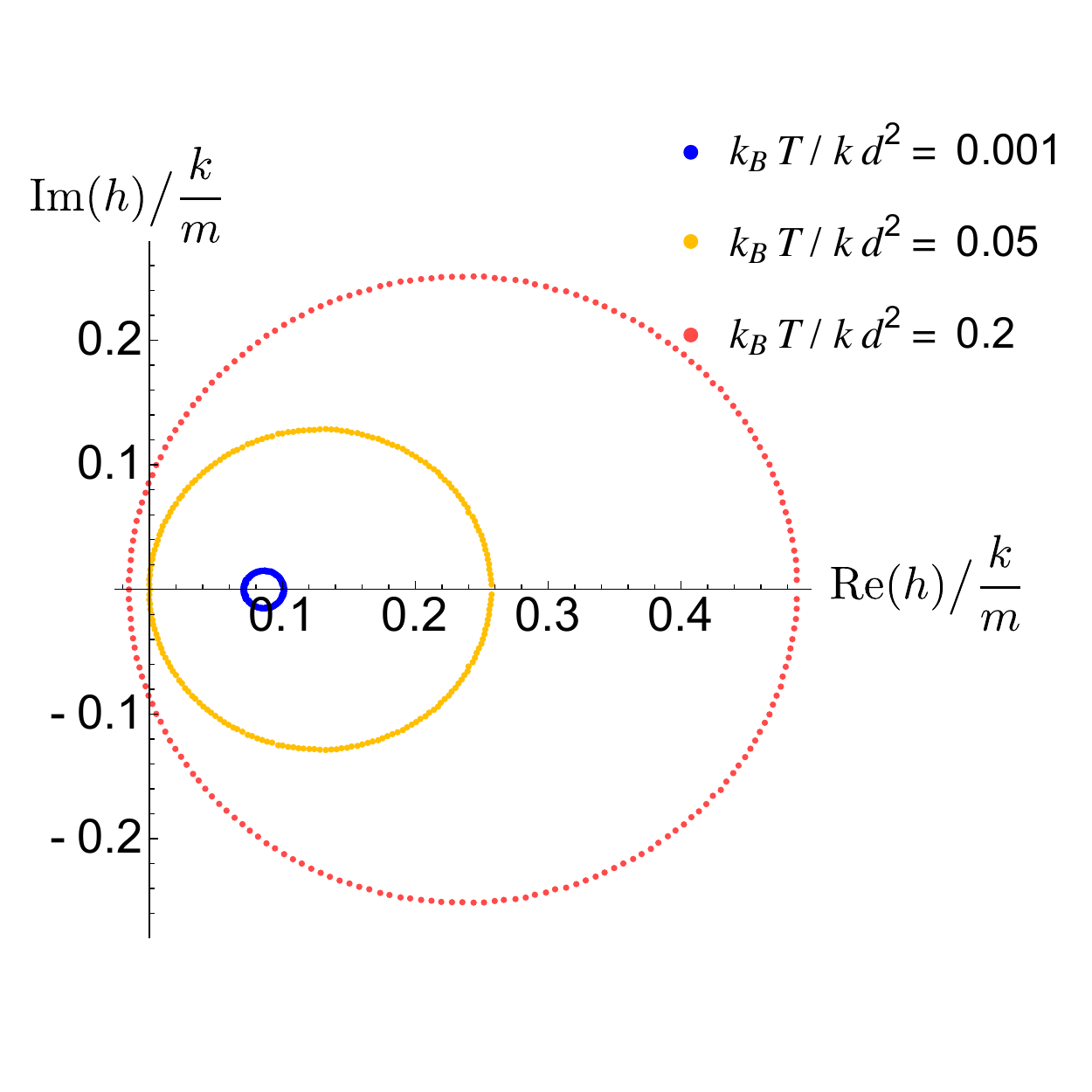}
    \caption{$h(q)$ of zigzag SSH chain at different temperature}
    \label{fig:si_zigzagmdwinding}
\end{figure}

This allows us to find parameters for the zigzag SSH chain so that it can go through a change of system topology as temperature increases. An example of the band structure of such a system below and above the transition is shown in Fig. \ref{fig:si_zigzagband}. We start with a set of $\theta_1$ and $\theta_2$ with $\theta_1<\theta_2$ so $K_1>K_2$. The band structure is measured from the correlation function in MD simulation. The result shows that the band gap at $q=\pi/a$ closes at $k_BT_c/kd^2\approx 0.05$ and reopens. The polarization is measured by the expectation of the Pauli matrix $\sigma_x$ for each eigenmode. $\langle \sigma_x \rangle$ shows a change after $T_c$ as well, verifying the band inversion. The value of the off-diagonal entry of $D_{\text{eff}}(q)$ (Fig. \ref{fig:si_zigzagmdwinding}) from MD simulation shows that $h(q)$ does not wind around $0$ from $q=0$ to $q=2\pi/a$ when $T<T_c$ but as temperature increases, $h(q)$ winds around $0$ when $T>T_c$. Hence, the topological index indeed changed for our system.

\begin{figure}[h]
    \centering
    \includegraphics[width=1.0\linewidth]{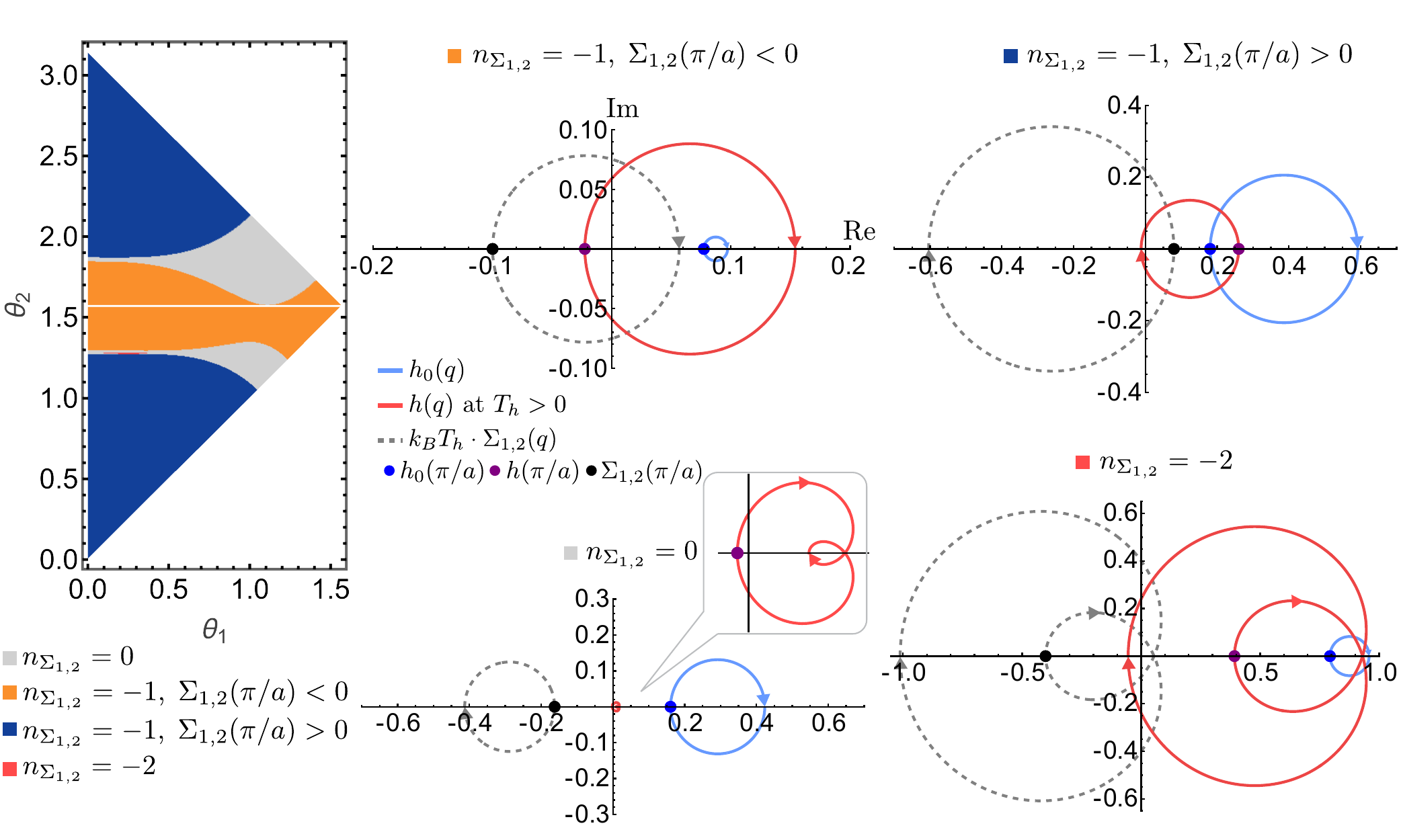}
    \caption{Left: Parameter choice diagram. The four colored regions are defined by the correction term winding number $n_{\Sigma_{1,2}}$ and $\Sigma_{1,2}(\pi/a)$. Only the system with $(\theta_1,\theta_2)$ from the orange region have observable temperature-induced topological transition. Right: Examples of the off-diagonal term $h_0$ in $D_0$, $h$ in $D_{\text{eff}}$ and the off-diagonal correction term $\Sigma_{1,2}$ from the four colored regions in the left figure plotted on the complex plane. The arrows indicate the direction of looping as $q$ goes from $0$ to $2\pi$. The plots show how many times $h_0$ windings around $0$ and as $T$ increases, how this can be changed by the correction term $\Sigma_{1,2}$ which can have different winding. }
    \label{fig:si_zigzagphase}
\end{figure}

With the diagram calculation, we can find which set of $\theta_1$ and $\theta_2$ can have temperature-induced topology change. This allows us to make Fig. \ref{fig:si_zigzagphase}.

The self-energy $\Sigma(q)$ is periodic in $q$ and $\Sigma(q) = \Sigma(q+2\pi)$ as all of its terms in $q$ come from a Fourier exponent of the form $e^{\pm iqa}$ based on the Hamiltonian of the zigzag SSH chain (Eq. \ref{eq:si_zigzagham}). Therefore, the off-diagonal term of $\Sigma$ is a closed loop on the complex plane when $q$ goes from $0$ to $2\pi$. We know the off-diagonal term $h_0(q)$ in $D_0(q)$ is a circle (Eq. \ref{eq:si_zigzagdynamiczero}). Assuming $\theta_1<\theta_2$, we have $K_1>K_2$, and $h_0(q)$ is a circle that does not wind around 0. If the off-diagonal term in the correction $\Sigma_{1,2}(q)$ is also a circle and it winds around 0, the sum $h(q)$ will be a circle that includes zero when $T$ is greater than a finite $T_c$, and the system topology changes. $\Sigma_{1,2}(q)$ meets this condition when the winding number of it $n_{\Sigma_{1,2}}=-1$. We also want $\Sigma_{1,2}(q) >0$ so that $h(q)$ can be shifted to the left in a continuous way.

In the colored region where $\theta_1<\theta_2$, we have $K_1>K_2$. This region is sufficient to cover all scenarios. Other regions are equivalent upon a unit cell definition. At  $T=0$, $h_0(q)$ does not wind around zero. In Fig. \ref{fig:si_zigzagphase} (Left), there are four regions in this phase diagram. They are defined according to the winding number of $\Sigma_{1,2}(q)$ and its value at $q=\pi/a$. Topological transition can always be observed in the orange region where the correction term winding number $n_{\Sigma_{1,2}}=-1$ and $\Sigma_{1,2}(\pi/a)<0$. In Fig. \ref{fig:si_zigzagphase} (Right), $h(q)$ and $\Sigma_{1,2}$ of the systems in the four regions are shown on the complex plane. ($h(q)$ and $\Sigma_{1,2}$ are scaled by $k/m$ in the plots.) 

$n_{\Sigma_{1,2}}=-1$, $\Sigma_{1,2}(\pi/a)<0$ Panel ($\theta_1=1.2708,\,\theta_2=1.4708,\,k_BT_h/kd^2=0.015$): $h(q)$ is shifted to the left by $\Sigma_{1,2}(q)$ as $T$ increases. The band gap at $q=\pi/a$ closes and reopens as the size of the band gap is determined by $\sqrt{h(\pi/a)h^*(\pi/a)}$. The winding number from $h(q)$ changes from 0 to -1. The system goes through topological transition. 

$n_{\Sigma_{1,2}}=-1$, $\Sigma_{1,2}(\pi/a)>0$ Panel ($\theta_1=0.9,\,\theta_2=1.1,\,k_BT_h/kd^2=0.24$): $|h(\pi/a)|$ increases as the temperature gets larger. So does the band gap at $q=\pi/a$. It is only possible to have band gap closing at $q=0$, which does not correspond to any topological states we utilize in the SSH chain model. 

$n_{\Sigma_{1,2}}=0$ Panel ($\theta_1=1.0,\,\theta_2=1.2,\,k_BT_h/kd^2=0.21$): $h(q)$ is shifted to the left as $T$ increases. $n_C$ changes from 0 to -1 and the band gap at $q=\pi/a$ closes and reopens. However, $|h(q)|$ becomes very small near $T_h$. This indicates our linear theory $h(q)=h_0(q)+Nk_BT\Sigma_{1,2}$ is unreliable and the higher order terms will dominate $h(q)$. Hence, this solution is unphysical. 

$n_{\Sigma_{1,2}}=-2$ Panel ($\theta_1=0.36,\,\theta_2=1.28,\,k_BT_h/kd^2=4.5$): $h(q)$ is turned into a double-loop contour and shifted to the left. This make $n_C$ takes the value 0, -1 and -2 consecutively. Such a system cannot be mapped to any classical SSH chain as well. 

Additionally, for the later three panels, since $h(q)$ is changed more significantly (flipped,deformed and then shifted), the temperature ($T_h$) needed to achieve this is much higher. The change of topological index cannot be measured in our simulation as the temperature exceeds the low temperature limit in our theory. Therefore, the band closing predicted here is unphysical. 

\subsubsection{Zigzag Chain Boundary Modes}
\begin{figure}[h]
    \centering
    \includegraphics[width=0.7\linewidth]{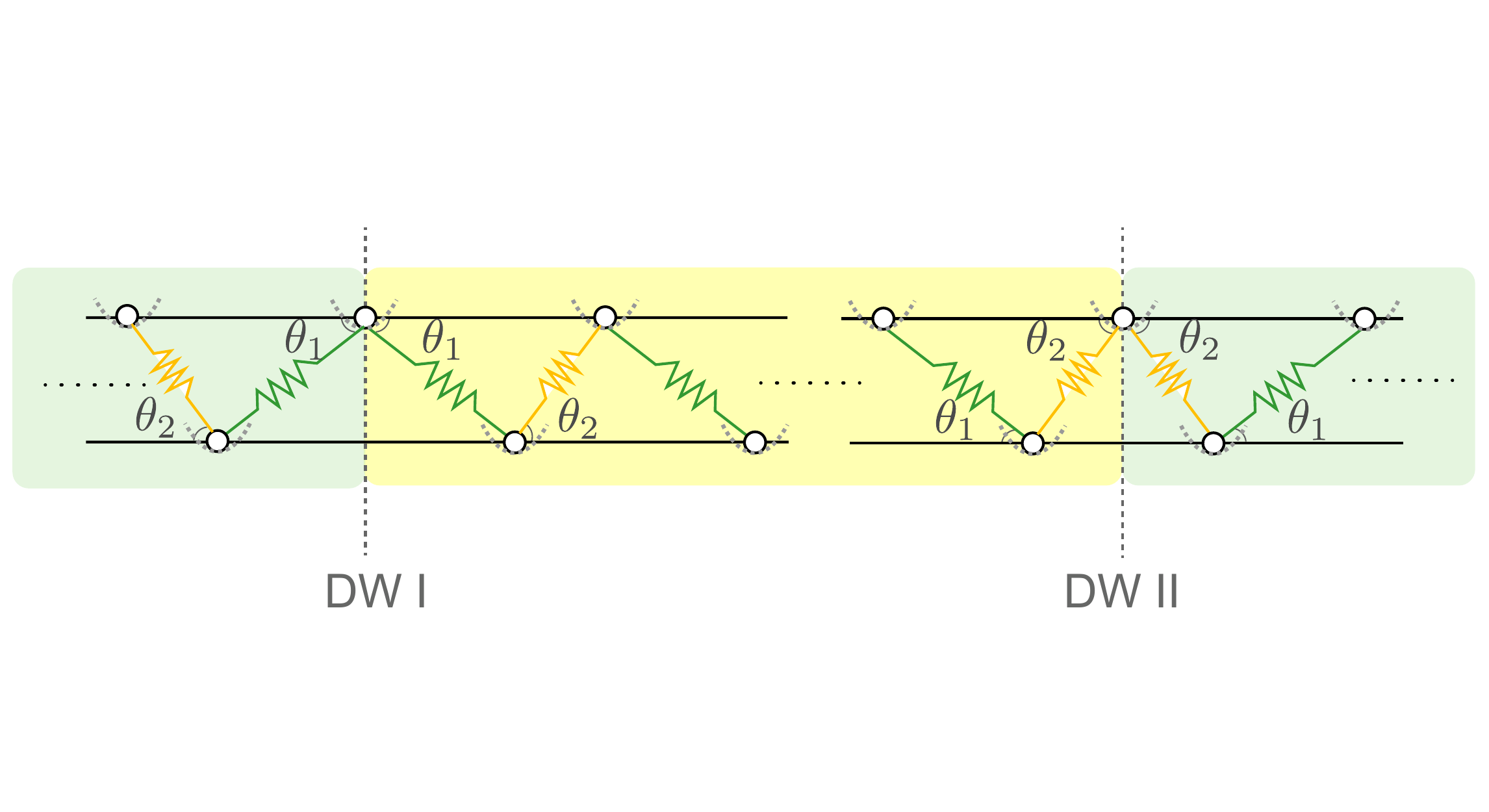}
    \caption{Illustration for the two domain walls in zigzag chain}
    \label{fig:si_zigzagdw}
\end{figure}

The temperature induced topology change affects the topologically protected boundary modes in the system. We show the behavior of the boundary modes by connecting two zigzag chains and constructing two domain walls (Fig. \ref{fig:si_zigzagdw}). We use periodic boundary conditions but the order of the springs is reversed at each domain wall so the site at DW I is connected by two springs with angle $\theta_1$ and the site at DW II is connected by two springs with angle $\theta_2$. The local pinning for the site at DW I is modified to be $g+K_2-K_1$ and the local pinning on DW II is $g+K_1-K_2$. This guarantees that all sites have the same total spring stiffness at $T=0$ and the diagonal entries of the real space dynamical matrix are the same. This modification meets requirement for the chiral symmetry in classical SSH model which leads to topologically protected boundary modes.

\begin{figure}[h]
    \centering
    \includegraphics[width=0.7\linewidth]{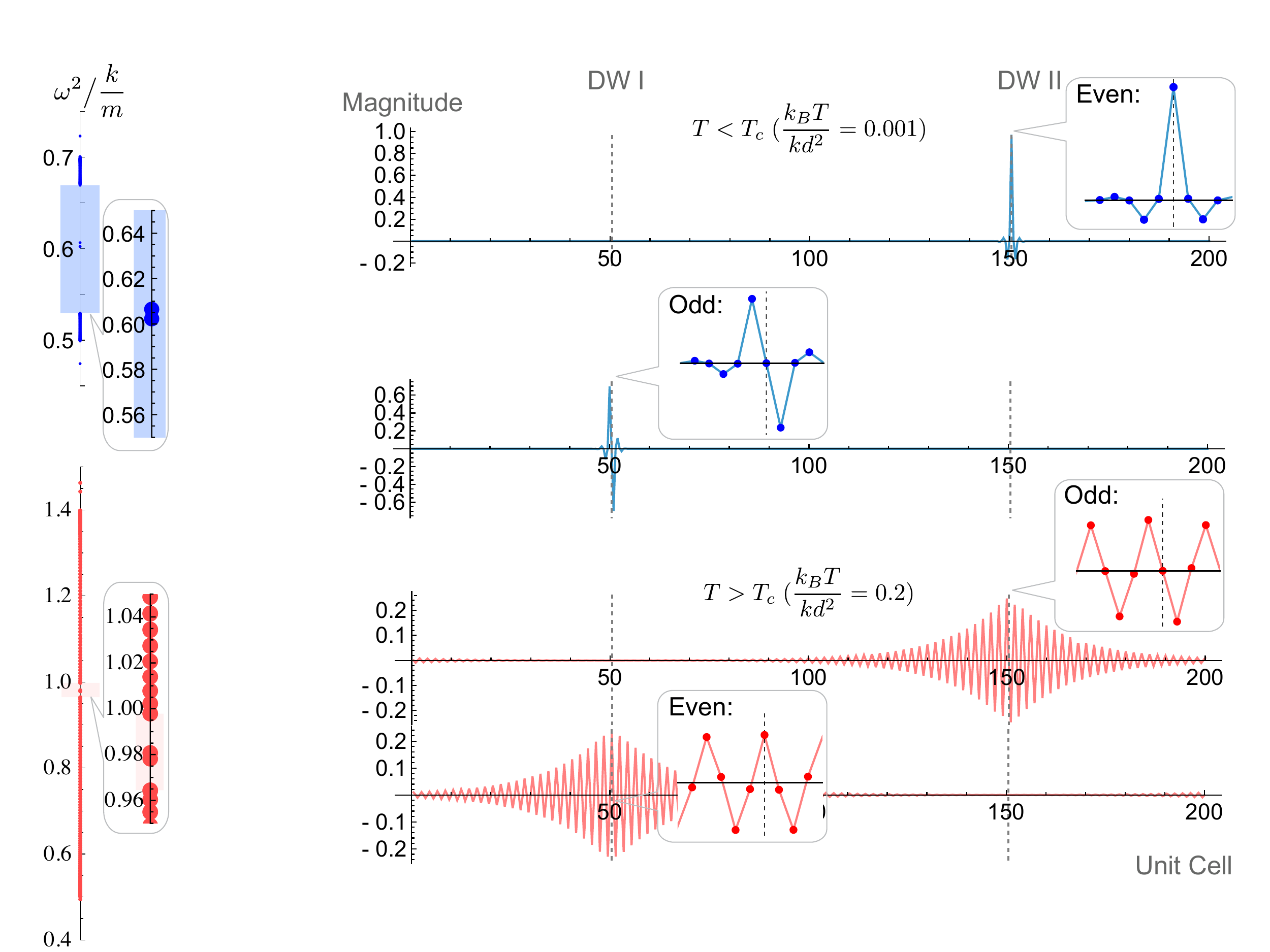}
    \caption{Left: Eigen-energy of the zigzag chain with two domain walls at $T<T_c$ and $T>T_c$. The zoomed-in image shows eigen-energy of the boundary modes in the band gap. Right: Boundary modes of the system. The inset shows the parity of the boundary modes at the domain walls. }
    \label{fig:si_zigzagedgemode}
\end{figure}

At $T=0$, the two domains (yellow and green) already have different topology due to reversed spring order and there are two boundary modes in the band gap. The two boundary modes are localized  at the two domain walls respectively. In addition, the boundary mode at DW I is odd and the mode at DW II is even. This is also what we measured in MD simulation (Fig. \ref{fig:si_zigzagedgemode}) when $T<T_c$ and the topology in the two domains has not changed. 

However, when $T>T_c$, both domains have a change in system topology. This flips the domain wall property between DW I and DW II. We confirmed this in our simulation measurement. As shown in Fig. \ref{fig:si_zigzagedgemode}, there are still two boundary modes with eigen-energy in the band gap. However, the boundary mode at DW I becomes even and the mode at DW II becomes odd. 

\bibliographystyle{unsrt}
\bibliography{si}